\pdfoutput=1

\documentclass[11pt,a4paper]{amsart}

\usepackage{amssymb}
\usepackage{times}
\usepackage{fullpage}
\usepackage{needspace}
\usepackage[hidelinks]{hyperref}
\usepackage[nameinlink,capitalize]{cleveref}

\allowdisplaybreaks
\makeatletter
\def\section{\@startsection{section}{1}\z@{-.7\linespacing\@plus-\linespacing}{.5\linespacing}{\normalfont\scshape\centering}}
\makeatother
\newtheorem{theorem}{Theorem}[section]
\newtheorem{proposition}[theorem]{Proposition}
\newtheorem{lemma}[theorem]{Lemma}
\newtheorem{corollary}[theorem]{Corollary}
\newtheorem*{restatement}{Restatement}
\theoremstyle{definition}
\newtheorem{definition}[theorem]{Definition}

\newtheorem{example}[theorem]{Example}
\newtheorem{openproblem}{Open Problem}
\AddToHook{env/theorem/before}{\Needspace{4\baselineskip}}
\AddToHook{env/corollary/before}{\Needspace{4\baselineskip}}
\AddToHook{env/proposition/before}{\Needspace{4\baselineskip}}
\AddToHook{env/lemma/before}{\Needspace{4\baselineskip}}
\AddToHook{env/definition/before}{\Needspace{4\baselineskip}}
\AddToHook{env/example/before}{\Needspace{4\baselineskip}}
\AddToHook{env/openproblem/before}{\Needspace{4\baselineskip}}
\crefname{openproblem}{open problem}{open problems}
\Crefname{openproblem}{Open Problem}{Open Problems}

\newcommand{\R}{\mathbb{R}}
\newcommand{\Q}{\mathbb{Q}}
\newcommand{\relu}{\sigma}
\newcommand{\NP}{\mathsf{NP}}
\newcommand{\coNP}{\mathsf{coNP}}
\newcommand{\Wone}{\mathsf{W}[1]}

\title{\textbf{The Complexity of ReLU Network Surjectivity}}

\author[Dimitrios Myrisiotis]{Dimitrios Myrisiotis\\
Great Bay University\\
China}
\hypersetup{pdfauthor={Dimitrios Myrisiotis},pdftitle={The Complexity of ReLU Network Surjectivity}}

\begin{document}

\begin{abstract}
A ReLU network is surjective if it attains every real vector in its output space.
We prove that deciding surjectivity for a ReLU network with rational weights and biases, one hidden layer, an affine output layer, and equal, variable input and output dimension is $\Pi_2^{\mathsf P}$-complete.
This confirms, for growing output dimension, the suggestion of Froese, Grillo, and Skutella (COLT 2025, full version) that surjectivity with multiple outputs is $\Pi_2^{\mathsf P}$-complete, whereas they proved $\mathsf{NP}$-completeness for one output.
\end{abstract}

\maketitle

\AddToHookNext{build/column/before}{\raggedbottom}

\begingroup
\makeatletter
\def\@pnumwidth{2.5em}
\def\@tocrmarg{3.5em}
\def\@dotsep{4.5}
\def\l@section#1#2{%
\@dottedtocline{1}{0pt}{2.8em}{\bfseries\numberline{}#1}{#2}}
\def\l@subsection#1#2{%
\@dottedtocline{2}{2.8em}{3.3em}{\numberline{}#1}{#2}}
\renewcommand{\tocsection}[3]{%
\@ifnotempty{#2}{\llap{\hb@xt@\@tempdima{#2.\hfil}}}#3}
\let\tocsubsection\tocsection
\makeatother
\tableofcontents
\endgroup

\section{Introduction}\label{sec:intro}

A network with rectified linear units (ReLUs) is surjective if every target in its output space is attained at some input.
We study the complexity of deciding surjectivity from the network's rational weights and biases.
Each hidden layer applies an affine map followed by the coordinatewise function $\relu(t)=\max(0,t)$, and the output layer is affine.
The inputs and targets range over their full real spaces.
Invertible architectures such as normalizing flows and invertible residual networks require bijective maps between spaces of equal dimension \cite{PapamakariosNRMBL21,BehrmannGCDJ19}.
For a square ReLU network, meaning one with equal input and output dimensions, injectivity already implies surjectivity \cite[Propositions~3.8 and~3.6]{Radons19}, so bijectivity reduces to injectivity; surjectivity alone instead asks whether every desired target can be elicited by some input \cite{JiangH25}.
Because a ReLU network with more outputs than inputs maps into finitely many lower-dimensional affine subspaces and cannot be surjective, equal input and output dimensions form the largest output-dimension regime in which surjectivity can hold.

With one output coordinate, the image is an interval because the network is continuous and its input space is connected.
It therefore covers the real line exactly when it is unbounded both above and below.
Froese, Grillo, and Skutella \cite[Corollary~17]{FroeseGS25} proved that deciding surjectivity is $\NP$-complete already with one hidden layer and one output coordinate.
With several outputs, even if every coordinate separately attains every real value, the coordinates of a given target must all be attained at the same input.
Froese, Grillo, and Skutella asked about surjectivity with two or more outputs and suggested completeness for $\Pi_2^{\mathsf P}$, the universal--existential class at the second level of the polynomial hierarchy \cite[Section~5.3, footnote~3, and Section~6]{FroeseGS25}.
Grillo \cite[Section~6.4.3, footnote~2]{Grillo26} likewise suggested $\Pi_2^{\mathsf P}$-hardness in that setting.

To isolate what makes multi-output surjectivity hard, we also study single-block residual networks $f(x)=x+g(x)$ on $\R^d$, where the branch $g\colon\R^d\to\R^d$ is a ReLU network as above with final weight matrix $W$ and bias $b$, and we call the rank of $W$ the branch rank.
Unlike an ordinary square network on $\R^d$, whose image lies in a proper affine subspace whenever its final weight matrix has rank below $d$, a residual network can remain surjective at any branch rank, for example whenever $g$ is a contraction \cite{BehrmannGCDJ19}.
Every branch output lies in $b+\operatorname{im}W$, where $\operatorname{im}W$ is the column space of $W$.
If $f(x)=y$, then $x=y-g(x)$ lies in the affine subspace $y-b+\operatorname{im}W$, whose dimension equals the branch rank.
Bounding the branch rank confines the preimage search for each target to a low-dimensional affine subspace, while the hidden depth of $g$ governs how complex the piecewise-affine map on each subspace can be.

Before this work, the complexity of multi-output ReLU surjectivity was unresolved: it was open whether surjectivity is already $\Pi_2^{\mathsf P}$-complete for one-hidden-layer square networks of growing dimension, and how branch rank and hidden depth govern the complexity of single-block residual networks.

\subsection{Our Results}\label{sec:results}

We measure time in the number $N$ of bits of the rational network encoding.
We write $d$ for the dimension of the input and output of a square network and $r$ for the rank of the final weight matrix in a residual branch.
The class $\Pi_2^{\mathsf P}$ contains the decision problems expressible by a universal polynomial-length bit string followed by an existential one and a polynomial-time predicate.
The class $\coNP$ contains the decision problems whose no-instances have polynomial-length certificates checkable in polynomial time.

\paragraph{\emph{Square Networks with One Hidden Layer.}}
Fixing which hidden units are active turns the preimage constraints for a given target into a linear feasibility problem.
An incomplete image always misses a rational target with polynomially many bits.
These facts let us use finite target and preimage certificates, placing surjectivity in $\Pi_2^{\mathsf P}$.

To rule out trivial topological obstructions to non-surjectivity, we also track the topological degree, since nonzero degree forces a proper map to be surjective.
A proper map has compact preimages of compact sets.
For a proper map computed by a square ReLU network, almost every target has finitely many preimages, each at a point where the map is locally affine with nonsingular linear part.
Call such a target regular.
The degree is the sum of the local determinant signs over its preimages and is independent of the choice of regular target.
A proper map of nonzero degree is surjective.

\begin{theorem}[Informal version of \Cref{thm:surj}]\label{ithm:surj}
Deciding surjectivity of a square rational ReLU network with one hidden layer and variable common dimension is $\Pi_2^{\mathsf P}$-complete.
This holds even for bias-free networks computing proper maps of degree zero.
\end{theorem}

The degree-zero promise in our main result, \Cref{ithm:surj}, allows both surjective and nonsurjective instances.
The reduction uses one target coordinate per universal variable, leaving open the case of one hidden layer with exactly two outputs and variable input dimension (\Cref{op:twooutputs}).

Wurm \cite[Problem~7.5 and Proposition~7.6]{Wurm26} proved a $\Pi_2^{\mathsf P}$ upper bound for \emph{output indistinguishability} that applies to ReLU networks.
Given two input sets for one network, the test asks whether each output on either set has a match on the other within a tolerance $\delta$.
The square result gives a matching lower bound under Wurm's convention of applying ReLU also at the output.

\begin{corollary}[Informal version of \Cref{cor:outind}]\label[corollary]{icor:outind}
Consider a bias-free rational network with one hidden layer and two complementary coordinate subspaces as input sets.
For either the $\ell_1$ or the $\ell_\infty$ norm and each fixed rational $\delta\ge0$, deciding output indistinguishability is $\Pi_2^{\mathsf P}$-complete.
\end{corollary}

One subspace encodes all potential targets of the square network, and the other encodes exactly those it attains.

\paragraph{\emph{Rank and Depth of a Residual Branch.}}
Choose coordinates so that the image of the final branch weight matrix is spanned by the last $r$ coordinate directions.
The translated map $x\mapsto f(x)-b$, where $b$ is the branch output bias, preserves the first $d-r$ coordinates.
Fixing these coordinates gives an $r$-dimensional affine subspace, called a fiber, that the translated map sends into itself.
Froese et al.\ \cite[Theorem~3.6]{FroeseGHS26} decide surjectivity in polynomial time for one real input and one real output.
At rank one we must decide whether the translated map covers each of its one-dimensional fibers.

\begin{theorem}[Informal version of \Cref{thm:surjrank}]\label{ithm:surjrank}
Surjectivity of a rational residual network is decidable in polynomial time at branch rank at most one, at any depth.
For a fixed positive hidden depth and a fixed bound on branch rank, the problem is in $\coNP$.
With ambient dimension part of the input and branch rank two, the problem is $\coNP$-complete at each fixed positive hidden depth.
When depth is part of the input, it is $\Pi_2^{\mathsf P}$-complete at branch rank two even in dimension three.
Both hardness results hold for bias-free networks computing proper maps of degree zero.
\end{theorem}

The variable-depth residual lower bound in \Cref{app:rank} uses the planar case of the following result for ordinary square networks.

\begin{proposition}[Informal version of \Cref{thm:deepd2}]\label[proposition]{iprop:deepd2}
For ordinary square rational ReLU networks of variable depth, surjectivity is $\Pi_2^{\mathsf P}$-complete in every fixed dimension $d\ge2$.
For each such $d$, hardness persists for networks computing proper maps of degree zero that all give the same surjection when their biases are set to zero.
\end{proposition}

The bias-free residual construction lifts the planar network by carrying a third coordinate unchanged.
On each positive slice of that coordinate, its first two outputs are given by a rescaled copy of the source planar network.
On each nonpositive slice, those outputs are given by the common surjection.

\paragraph{\emph{The Exponent for Shallow Residual Networks.}}
At fixed branch rank and depth, we can decide whether a rational target has a preimage in time polynomial in the combined encoding lengths of the residual network and the target.
For a branch with one hidden layer, organizing the activation regions across fibers gives a finite family of test targets and an $N^{O((r+1)d)}$ surjectivity algorithm.
To obtain a matching conditional lower bound on the exponent, we reduce from Multicolored Clique, which asks whether a vertex-colored graph has a clique containing one vertex of every color.
Our packed reduction stores vertex choices using one carried coordinate per block of colors, contributing to the dimension $d$.
A preimage can certify a missing edge by decoding at most two blocks, contributing to the branch rank $r$.
Larger blocks reduce the number of carried coordinates needed to store the choices, but require more decoding coordinates in the branch, trading off $d$ and $r$ to match the $O((r+1)d)$ exponent.

\begin{theorem}[Informal version of \Cref{thm:surjranktime,thm:surjrankpacked}]\label{ithm:surjranktime}
For a rational residual network with one hidden layer in its branch, surjectivity can be decided in time $N^{O((r+1)d)}$.
For any integers $m,h\ge1$, the reduction can pack $k$ colors into $m$ blocks of capacity $h$ whenever $2\le k\le mh$.
It reduces Multicolored Clique to non-surjectivity in dimension $d=m+2h+4$ at branch rank $r=2h+3$, in time polynomial in the graph encoding length and $mh$.
One can also prescribe any $d\ge10$ and $2\le r\le d$.
For some $k=\Theta(rd)$, Multicolored Clique with $k$ colors then reduces in polynomial time to non-surjectivity in exactly that dimension and rank.
The constructed networks have one hidden layer in the branch, have no biases, and compute proper maps of degree zero.
\end{theorem}

For each fixed rational $0\le\theta\le1$, the reduction gives a family with $r=\Theta(d^\theta)$ and $rd=\Theta(k)$.
Here $o(rd)$ means an exponent whose ratio to $rd$ tends to zero as $rd$ grows along the family.
A surjectivity algorithm running in time $\rho(d,r)N^{o(rd)}$ on such a family would decide Multicolored Clique on $n$ vertices with $k$ colors in time $\rho'(k)n^{o(k)}$, with $\rho'$ computable whenever $\rho$ is computable.
\Cref{sec:clique-transfer} derives these parameter bounds.

Because the packed construction uses branch rank $r=2h+3\ge5$, the rank-two case is handled by a separate fixed-depth reduction in \Cref{thm:surjrank}, which sends a graph with $k$ colors to a bias-free, proper residual network of degree zero in dimension $d=k+3$, with one hidden layer and branch rank exactly two.
The graph has a multicolored clique exactly when this network misses a target.
Every problem in the parameterized class $\mathsf W[1]$ reduces to Multicolored Clique in time polynomial in the input length times a computable function of its parameter, with the number of colors bounded by a computable function of that parameter (see \Cref{def:multiclique} and the discussion following it).
Since $d=k+3$, composing the two reductions gives the same guarantees for non-surjectivity with parameter $d$.
This is what $\Wone$-hardness in $d$ means.
A time $\rho(d)N^{o(d)}$ surjectivity test on these rank-two instances would decide Multicolored Clique in time $\rho'(k)n^{o(k)}$, with $\rho'$ computable whenever $\rho$ is computable.

For one hidden layer with $d$ inputs and one output, Froese et al.\ \cite[Theorem~3.2]{FroeseGHS26} test surjectivity in time $N^{O(d)}$.
For ordinary square networks at the same depth, a residual representation with branch rank $r\le d$ gives the bound $N^{O(d^2)}$.
By the full-rank construction in \Cref{sec:clique-transfer}, a time $\rho(d)N^{o(d^2)}$ algorithm for these networks would decide Multicolored Clique in time $\rho'(k)n^{o(k)}$, with $\rho'$ computable whenever $\rho$ is computable.

\subsection{Our Techniques}\label{sec:techniques}

We next outline the main proof ideas: finite witnesses and closedness (\Cref{lem:smalltargets}), the shallow square reduction and output indistinguishability (\Cref{thm:surj,cor:outind}), the residual rank and depth classification (\Cref{thm:surjrank,thm:deepd2}), and the shallow algorithm with its packed Clique transfer (\Cref{thm:surjranktime,thm:surjrankpacked}).

\paragraph{\emph{Short Witnesses for Missed Targets.}}
An activation pattern chooses the identity or zero branch of every hidden ReLU, with either choice allowed at zero.
For a specified target, fixing a pattern gives one linear feasibility test, checkable in polynomial time by rational linear programming (\Cref{prop:lp}).
Wurm \cite[Lemma~3.2]{Wurm26} encodes network evaluation across all patterns as a quantifier-free formula of rational linear comparisons in the inputs and node values.
Applied to the quantified surjectivity sentence formed from that formula, Sontag's bounds for quantified linear real arithmetic \cite[Section~3]{Sontag85} give both the general $\Pi_2^{\mathsf P}$ upper bound and a polynomial-bit target witnessing failure of surjectivity.

To establish that the network image is closed (a fact we use repeatedly to restrict coverage checks to dense sets of targets), while also giving a self-contained proof of the polynomial-bit missed-target bound and $\Pi_2^{\mathsf P}$ membership, we analyze the regions directly.
For each feasible pattern, lifting the region to all preactivation variables gives a rational polyhedron with polynomial-bit inequalities; converting to generators via Schrijver's bounds \cite[Theorem~10.2]{Schrijver86}, mapping those generators affinely to output space, and converting back yields polynomial-bit defining inequalities for that pattern's image.
Each pattern therefore contributes a closed polyhedron, so their finite union, the network image, is closed.

If a target is missed, choose one inequality it violates from each nonempty polyhedron.
Any point that violates all the chosen inequalities is also missed.
Require a candidate target $y$ to violate every chosen inequality by at least a margin $\epsilon\in[0,1]$.
Since finitely many inequalities are violated by the original target, this system admits a solution with positive margin.
Each solution is a convex combination of point generators plus a nonnegative combination of directions along which the system stays feasible.
No such direction can increase a bounded margin.
Some point generator must therefore have positive margin, and the same polyhedral bounds give it polynomial bit length independently of the number of inequalities.
Thus \Cref{lem:smalltargets} replaces the quantifier over real targets by one over polynomial-length encodings.

\paragraph{\emph{A Quantified Formula in the Last Output.}}
In the shallow square reduction of \Cref{thm:surj}, we start from a quantified Boolean formula in conjunctive normal form (\Cref{thm:aesat}) and encode universal choices in target signs and existential choices in input signs.
The construction uses a real input $p$ as a scale, existential inputs $\eta_j$, universal inputs $u_i$, existential outputs $|\eta_j|-p$, universal outputs $S(u_i,p)$, and a scalar clause-test output $B$.
To prove coverage when the formula is true, we fix all non-final (``first'') outputs and build two continuous curves in that level set that meet at one input, flip one existential input sign between them, and send the last output $B$ to $-\infty$ and $+\infty$, respectively.
Without modification, flipping a single existential variable in a satisfying assignment could leave all clauses true; we therefore duplicate each existential variable and add two equality clauses requiring the copies to agree, so flipping one existential input always falsifies a clause.

To ensure that a nonzero universal target $Z_i$ fixes the sign of $u_i$ while allowing $|u_i|$ to grow with $p$ (and keeping $S(\cdot,p)$ invertible for $p\le0$), we use a five-piece scalar map $S(\cdot,p)$.
For $p\le0$, $S(\cdot,p)$ is strictly increasing and onto, and the unique input attaining $Z_i$ varies continuously with $p$, equaling $Z_i$ at $p=0$.
For $p>0$, $S(\cdot,p)$ has successive slopes $1,-1,1,-1,1$ and vanishes at $-p,0,p$, keeping the sign of its input wherever it is nonzero.
The outer solution $Z_i+\operatorname{sgn}(Z_i)p$ continues our choice continuously from $p=0$, and every solution lies within $|Z_i|$ of zero or $\operatorname{sgn}(Z_i)p$.
Each universal output uses only its own input coordinate and $p$, so these choices work simultaneously for any existential inputs.

At scale $p$, prescribing the existential outputs $Y_j$ fixes the corresponding input magnitudes at $|\eta_j|=p+Y_j$.
The smallest feasible scale is therefore $-\min_j Y_j$, where at least one existential input coordinate vanishes.
With the existential signs fixed, increasing $p$ from this minimum traces a continuous input curve along which only the last output $B$ varies.
For large $p$ this curve follows a ray in the chosen sign direction up to a fixed translation.
Along the untranslated ray, each literal with corresponding input coordinate $q$ (one of the $\eta_j$ or $u_i$) contributes $(p+q)/2$ if positive and $(p-q)/2$ if negative (giving $p$ when true and $0$ when false), and each clause contributes the positive shortfall $\max(0,p-s)$ of its literal sum $s$ from $p$.
For $p\ge2|Z_i|$, however, $S(u_i,p)=Z_i$ also has an inner root $u_i=Z_i$ with $|u_i|/p\to0$ as $p\to\infty$, which lets a false literal's contribution $(p\pm u_i)/2$ approach $p/2$.
To block this inner root, $B$ adds a one-hidden-layer ReLU penalty equaling $\max(0,p-2|u_i|)$ for $p\ge0$: it vanishes whenever $|u_i|\ge p/2$ (in particular at $|u_i|=p$ along the untranslated ray) and charges the full scale $p$ at $u_i=0$.
Subtracting $p/2$ from the positively homogeneous clause and penalty sums shifts the slope along the untranslated ray to the number of false clauses minus $1/2$, negative when all clauses hold and positive otherwise.
The translation changes $B$ by only a bounded amount by Lipschitz continuity, so the eventual affine slope is unchanged.

If the formula is true, start with a satisfying completion.
Changing the sign choice for an existential input that vanishes at the minimum scale gives a second curve that meets the first there.
At large scale the copies disagree on the second curve, so one equality clause fails and the last output has positive slope there and negative slope on the first curve.
The last output is continuous on their connected union and is unbounded in both directions, so it attains every real value.
This covers every target whose universal coordinates are nonzero.
These targets are dense, and closedness of the image (\Cref{lem:smalltargets}) gives coverage of the remaining targets.

If some universal assignment has no satisfying completion, fix the existential target coordinates at zero and the universal targets at the corresponding signs.
Here every existential input magnitude equals $p$, so this fiber forces $p\ge0$.
By the scalar solution bound, we can move each universal input by at most one to zero or to its prescribed sign times the scale.
If every replacement is nonzero, the signs encode the chosen assignment and a false clause contributes the scale.
If some replacement is zero, its penalty $\max(0,p-2|u_i|)$ charges the full scale.
Because all clause and penalty terms are nonnegative for $p\ge0$, subtracting half the scale leaves a value of at least half the scale at the replacement input.
The Lipschitz bound on the last output gives a uniform lower bound on the original fiber, so sufficiently negative last targets are missed.

The constructed map is positively homogeneous, meaning that scaling an input by a nonnegative factor scales its output by the same factor.
If the first outputs vanish, then $p\ge0$, and at positive scale each universal input is zero or $\pm p$.
A zero incurs the penalty, and otherwise the clause sum is an integer multiple of $p$, so in either case the last output cannot vanish.
At scale zero the first outputs already force the input to be zero.
Thus the output norm has a positive minimum on the unit sphere.
Scaling this bound along each ray gives properness.
Because this main factor need not already have degree zero, we take its direct product with a bias-free, one-hidden-layer, proper planar surjection (\Cref{ex:shallowdegreezero}) that is invariant under reflection of one input.
Reflection reverses orientation, so the degree of this planar map equals its own negative and is zero.
Taking the direct product with this map preserves the network hypotheses and the coverage decision while forcing the product degree to be zero.

For \Cref{cor:outind}, take the bias-free hard instance $f$ of \Cref{thm:surj}.
To retain signs after the output ReLU, we encode $u+f(v)$ by its positive and negative parts.
Setting $v=0$ gives every encoded target, while setting $u=0$ gives exactly the encoded image of $f$.
If $f$ is onto, the two sets coincide.
Otherwise some encoded target has positive distance from the second set because that set is closed.
Scaling the target by $t>0$ multiplies this distance by $t$ since both sets are closed under positive scaling.
Thus even a fixed positive tolerance cannot hide a missed target (\Cref{sec:outind}).

\paragraph{\emph{Surjectivity within Residual Fibers.}}
To prove the rank and depth classification of \Cref{thm:surjrank}, we subtract the branch output bias so that the residual map copies the carried coordinates $z$ in the basis of \Cref{lem:quotient}.
We call $z$ the quotient coordinates because two inputs have the same $z$ exactly when their difference belongs to the image of the final branch matrix.
Fixing them leaves a map on a fiber of dimension equal to the branch rank.
Van den Berg et al.\ \cite[Section~3.1, proof of Theorem~2]{BergHTW18} choose a subspace containing every residual update in their smooth Sylvester flows.
The map on that subspace is independent of the coordinates in its orthogonal complement, a fact they use to give sufficient conditions for invertibility.
For a general ReLU branch, the map on the rank-dimensional fiber may depend on the carried coordinates.

At rank zero the branch is constant, so the network is a translation.
At rank one, the fiber map has two affine tails.
It covers the line exactly when the tail slopes have the same nonzero sign, so the two tails tend to opposite infinities.
Hertrich et al.\ \cite[proof of Proposition~2.3]{HertrichBDS23} show that erasing the biases changes a network's output by a uniformly bounded amount.
Froese, Grillo, and Skutella \cite[Lemma~14(b)]{FroeseGS25} use this bound to show that erasing the biases preserves surjectivity for scalar outputs.
For a single input and a single output, Froese et al.\ \cite[Theorem~3.6]{FroeseGHS26} test the two tails in polynomial time at arbitrary depth.

To test all fibers at rank one, write the translated branch as $ah$ for a fixed nonzero vector $a$ and a scalar function $h$.
On the line $x_0+ta$ the residual map sends $t$ to $t+h(x_0+ta)$.
By \Cref{lem:recession} and Lipschitz continuity, replacing $h(x_0+ta)$ by its bias-free counterpart $h^0(ta)$ changes the value by a bounded amount for each fixed $x_0$.
The right and left slopes are therefore $1+h^0(a)$ and $1-h^0(-a)$ on every fiber, so two evaluations suffice.

At fixed rank and depth, each layer cuts every existing fiber region into only polynomially many pieces by \Cref{lem:enumeration}.
A specified target fixes the fiber, so we can test all its pieces in polynomial time (\Cref{sec:fixed-rank-upper}).
A short missed target then certifies non-surjectivity in polynomial time.

For the matching fixed-depth hardness reduction at branch rank two, we start from the planar map of \Cref{ex:shallowdegreezero}.
Its first output is $|p|-|q|$.
Fixing this output at $Y>0$ forces $|q|=|p|-Y$, so the possible values of $p$ form two rays, $p\le-Y$ and $p\ge Y$.
The second output depends on $q$ only through its absolute value.
It therefore varies continuously with $p$ on each ray.

On the left ray the second output starts at $-Y$ when $p=-Y$ and tends to $-\infty$ as $p$ decreases.
On the right ray it dips to $-2Y$ at $p=2Y$ before rising to $+\infty$.
The two ranges overlap by at least $Y$.
We can preserve coverage by keeping the right comparison value at most the left one.

To make coverage depend on a graph, we add the tent $\max(0,1-|p-2|)$ and a bounded score $H(p,x)$ depending on the carried vertex labels $x$.
At $Y=1$ the tent alone raises the right comparison value until the two values agree.
At this level, moving distance $s$ from the comparison point along the right ray raises the sum of the fold and tent by at least $s$, and moving that far on the left lowers it by at least $s$ (\Cref{lem:planar-overlap}).
Let $L$ bound the Lipschitz constant of $H$ in $p$ uniformly in $x$.
Scaling the second output of the fold and the tent together by $\lambda>3L$ makes these changes exceed the possible score change $Ls$ for $s>0$.
The right minimum and left maximum therefore stay attained at $2$ and $-1$, so a positive difference $H(2,x)-H(-1,x)$ opens a gap.

Froese et al.\ \cite[proof of Proposition~4.1]{FroeseGHS26} use one-hidden-layer ReLU functions to test individual vertex labels and pairs of labels in a Clique reduction.
We adapt their tests by clamping shifted affine forms to $[0,1]$.
In the difference $H(2,x)-H(-1,x)$ each label or pair test contributes a trapezoid, flat at one near its center and zero outside a narrow interval.

For a graph with $n$ vertices, we test $x_i$ against integer labels of color $i$ between zero and $n-1$.
For colors $i<j$, we test $x_i+n x_j$ against the codes $v+n w$ of adjacent pairs with labels $v,w$.
Within each group of tests for one color or one color pair the centers are distinct integers.
The intervals within each group are disjoint and so narrow that the combined errors in two positive label tests and their positive pair test amount to less than one unit in the pair code.
Thus positive tests in every group force a clique.
The score difference is the sum of all trapezoids minus the number of groups plus one half.

Without a multicolored clique this difference is at most $-1/2$ everywhere.
For $\tfrac12\le Y\le\tfrac32$, moving the comparison points to $2Y$ and $-Y$ changes their score difference by at most $3L|Y-1|$, while the fold and tent contribute at most $-\lambda|Y-1|$.
At other positive levels the tent vanishes at the comparison points and the score difference is at most $3LY$, below the fold's margin $\lambda Y$.
The two ranges therefore overlap at every positive level.
Conversely, the integer labels of a clique give difference $1/2$ and hence a missed interval at $Y=1$.

Froese et al.\ \cite[Definition~5.1 and Lemma~5.2]{FroeseGHS26} remove biases by scaling them with a new input and its absolute value, using symmetry under simultaneous sign reversal of inputs and scale.
In \Cref{app:residual-classification} we adapt this lift to our bounded perturbation by writing each ReLU as $\relu(a)=(a+|a|)/2$: boundedness forces the linear term in the other inputs to cancel, leaving a bias-free single-hidden-layer map built from absolute values plus a separate term proportional to the absolute scale.
The resulting lifted perturbation is invariant under simultaneous sign reversal of inputs and scale.

Positive slices rescale the scale-one map, and on the zero slice the perturbation vanishes.
On negative slices the reflected tent can only decrease the difference between the two comparison values.
By the Lipschitz bound on the graph score, its variation between those points is smaller than the decrease contributed by the fold.
The two ranges therefore overlap at each positive first planar target.
For a nonpositive first planar target, the last output is a nonconstant linear function of $p$ plus a bounded continuous perturbation on the whole line.

The scale is itself an output coordinate, and bounding it bounds the perturbation uniformly over the other inputs.
Since the planar fold is proper and the other coordinates are carried unchanged, the full map is proper.
Reflection in the second planar input forces degree zero.
Only the two planar coordinates change, and two independent branch values certify exact rank two.
With one coordinate per color, one scale and two planar inputs, $d=k+3$ for $k$ colors.
Thus non-surjectivity inherits $\NP$-hardness and $\Wone$-hardness in $d$, and a sublinear exponent in $d$ transfers to one in $k$ because the encoding grows only polynomially.
Copying nonnegative activations through identity layers preserves the reduction at every fixed positive depth.

\paragraph{\emph{Encoding Assignments in the Plane.}}
For \Cref{thm:deepd2} and the variable-depth rank-two bound of \Cref{thm:surjrank}, our planar construction uses the tent iteration analyzed by Telgarsky \cite[Lemmas~3.10 and~3.11]{Telgarsky16} to encode Boolean strings in exponentially many subintervals of one real variable.
Li et al.\ \cite[Lemma~2]{LiLY26} also use iterated tents to encode assignments in one real variable in a reduction for Lipschitz constants.
Our planar construction uses the first input to encode universal assignments and the second to encode existential assignments.
We first clamp both inputs to $[0,1]$.
Each tent step splits every current interval in two according to which side of $1/2$ its input lies on.
A steep continuous ramp at this threshold reads the next bit but may return fractional values.
Such values could allow a spurious existential witness or impose an unintended universal constraint.

The score starts at one and subtracts the positive shortfall of each clause's literal sum from one.
On each encoding interval the final tent iterate runs linearly between zero and one.
We use its distance from $1/2$ to impose an existential penalty that vanishes at the midpoint and has reached one whenever any existential bit is fractional.
The analogous quantity for the universal input supplies a bonus.
The universal bonus is zero on an interval around each encoding midpoint.
As the universal input moves from that interval toward the boundary of its encoding interval, the bonus rises while the decoded universal bits remain Boolean.
By the time any universal bit becomes fractional, the bonus has reached its maximum, the number of clauses plus one, which offsets all losses.

For Boolean universal bits in a true formula, an existential midpoint gives a satisfying assignment with zero loss and zero penalty.
For a false formula, take the midpoint of a universal assignment with no satisfying completion.
Its bonus is zero.
Reaching a score of one would require both zero clause loss and zero existential penalty.
The latter forces Boolean existential bits, contradicting the choice of the universal assignment (\Cref{lem:softbits,lem:gadget}).

For a fixed first input, the score is constant on each side of $[0,1]$ because the decoder clamps the second input to this interval.
We subtract the distance of the second input from $[0,1]$ and form an intermediate planar map pairing the first input with this adjusted score.
Fixing the first input then traces a vertical column whose maximum is unchanged and which covers all heights below it.
Thus the quantified formula is true exactly when every column reaches height one.
The final fold in \Cref{lem:foldimage} maps the region below height one bijectively onto the complement of a ray and sends all heights at or above one onto that ray.
Thus a column that stops below height one leaves a point without a preimage, while reaching height one in all columns gives coverage of the plane.

Erasing the biases removes the constants and makes the clamps vanish, so the score is zero and only the negative absolute value of the second input remains.
The resulting fold is the same proper surjection of degree zero for every formula (\Cref{ex:deg0surj}).
The network differs from this proper map by a bounded amount, so throughout the straight-line interpolation the output norm tends uniformly to infinity as the input norm grows.
The degree therefore stays zero (\Cref{lem:deepproper}).
Copying $d-2$ additional coordinates unchanged extends the construction and its common bias-erased map to every fixed $d\ge2$ (\Cref{thm:deepd2,app:deep-planar}).

The three-dimensional residual lift in \Cref{app:deep-rank-two} carries a third coordinate $t$ and replaces each planar bias $b$ by $b\relu(t)$.
For $t>0$ the planar output is $tF(u/t)$, where $F$ is the hard planar map and $u$ is the planar input.
For $t\le0$ the planar output is the common bias-erased surjection $E$.
The positively homogeneous lift is proper because a zero output forces $t=0$ and then $E(u)=0$ forces $u=0$.
For a regular planar target on the slice $t=-1$, the signed preimage count equals the degree of $E$, which is zero.
Two independent values of the planar displacement on the zero slice give the residual branch exact rank two.

\paragraph{\emph{Quotient Cells and Packed Labels.}}
We now turn to the $N^{O((r+1)d)}$ shallow residual algorithm (\Cref{thm:surjranktime}) and the matching packed Multicolored Clique transfer (\Cref{thm:surjrankpacked}).
At one hidden layer, an activation pattern seen on one fiber need not occur on a parallel fiber because the switching hyperplanes translate as the carried coordinates vary.
Fu, Li, Tang, and Wang \cite[Theorem~1.4]{FuLTW24} show how to partition the offsets of hyperplanes with fixed normals so that the realizable sign vectors are constant on each relatively open face of the partition.
Here the offsets depend affinely on the carried coordinates.
We construct a partition in those coordinates and bound the cost of testing coverage above each cell.

Add the coordinate hyperplanes in the fiber so that each open region lies in an orthant and its closure has a vertex.
Each candidate vertex is determined by independent hyperplane normals and varies affinely with the carried coordinates.
We evaluate every hidden or coordinate affine form at each candidate vertex and cut the space of carried coordinates wherever one of these evaluations can change sign.

To follow a full-dimensional region as the carried coordinates change, choose a vertex and a direction from it toward the interior.
The signs at the corresponding vertex stay fixed throughout an open cell of the carried-coordinate arrangement.
The same direction still points into the required side of every wall through that vertex because the wall normals are fixed.
Moving a sufficiently short distance in that direction thus realizes the same pattern on the new fiber.
Exchanging the two fibers shows that their lists of open-region patterns agree.
A unit constant along each fiber also has fixed sign throughout the cell, since its value is among the vertex evaluations.

For each invertible affine piece on a fiber, substitute its inverse into the weak inequalities defining the closure of the region.
This gives inequalities in target space.
Singular pieces have images contained in hyperplanes.
Above each open carried-coordinate cell, we cut target space along the boundaries of the nonconstant inequalities and along the hyperplanes containing the singular images.
Each resulting open region lies wholly in the image or wholly outside it.
Testing one point per open region suffices because the tested regions form a dense set and the image is closed.

Each arrangement has $N^{O(r+1)}$ hyperplanes in dimension at most $d$, and thus $N^{O((r+1)d)}$ cells.
To sample a test point in each open cell with polynomial bit length despite the $N^{O(r+1)}$ defining hyperplanes, we write each coordinate of the cell's strict inequality system as a difference of two nonnegative variables.
Maximizing a common margin capped at one and then minimizing these variables in order gives a vertex of that constraint system.
Only $O(d)$ independent tight rows determine the vertex, so the sample has polynomial bit length.
Multiplying the two cell-enumeration costs preserves the exponent in \Cref{thm:surjranktime}.

For the lower bound, the carried target coordinates encode one vertex choice per color.
The construction lets a preimage propose a nonedge among the chosen vertices.
A successful proposal makes the same two planar ranges overlap as in the rank-two construction.
Froese, Grillo, Hertrich, and Stargalla \cite[Theorem~9.1 and Corollary~9.4]{FroeseGHS26} pack labels into inputs and extract digits over several layers for scalar positivity.
We adapt their packing to one hidden layer by storing each block of $h$ labels as the digits of one integer in a carried coordinate.
Testing every possible block separately would require exponentially many tests in $h$.

Instead, on the unit-scale slice of a carried scale coordinate, we adjoin $2h+1$ scalar residual decoder coordinates; each decoder differs from the identity by a bounded continuous function and folds several disjoint intervals onto $[-1,1]$, so an interior target admits a separate preimage for each label or nonedge choice.
Two arrays of $h$ decoders supply the digits of the endpoint blocks in the padded odd class size $n_*$, and one more decoder selects a nonedge (a ``mode'').
For each nonedge mode, four trapezoidal tests compare the two carried block codes against the base-$n_*$ values reconstructed from the digit decoders and check the two endpoint labels (using just one array and a trivial second code test when both endpoints lie in the same block).
Each of these four tests is shifted by a multiple of the nonedge decoder's signed displacement from that mode's own center, suppressing all unselected modes.

As in the fixed-depth rank-two construction above, the last two coordinates use the scaled planar map from \Cref{ex:shallowdegreezero} in planar inputs $(p,q)$ with first planar target $Y$, adding a $\lambda$-scaled tent in $p$ and a packed test term $H$ (for fixed carried codes and decoder preimage) to the second coordinate; because $H$ vanishes at $p=-1$, the left-branch maximum at $Y=1$ stays fixed at $-\lambda$ independently of the decoder preimage.
Without a multicolored clique, rounding the codes to allowed integers selects a tuple with a nonedge.
For interior decoder targets and rounding errors up to $14/25$, we can choose preimages adding less than $1/100$ to each error.
Each of the four tests scores one for errors up to $2/3$, and $14/25+1/100<2/3$.
At $Y=1$, the score difference $H(2)-H(-1)$ starts at $7/2$ and subtracts the test scores and nonnegative exterior penalties, so it is at most $-1/2$.
This gives coverage by \Cref{lem:planar-overlap}.
Exterior tests cover more distant codes and decoder targets outside $[-1,1]$, and closedness handles the endpoints.

For exact clique codes and zero decoder targets the preimages are interval centers.
A shift in each test suppresses every nonedge except the selected one, and its four tests cannot all pass since the codes specify adjacent vertices.
At these centers each test scores zero or one, leaving a difference of at least $1/2$.
Because $H$ vanishes at $p=-1$, the left maximum at $Y=1$ is fixed at $-\lambda$, so every decoder preimage misses the same interval $(-\lambda,-\lambda+1/2)$.

To remove biases without adding a layer, we write each ReLU as half the sum of its argument and its absolute value.
For the packed score we only have a bound in the first planar input $p$ with the auxiliary inputs fixed.
We therefore check directly that the linear terms in all inputs cancel.
Each clamped test subtracts two ReLUs with identical input coefficients.
Each exterior test combines clamps with a three-term ReLU expression in its affine form $b$ and the first planar input $p$, proportional to $\relu(b+p)-\relu(b-1)-\relu(p)$, whose input coefficients also cancel.
The tent and the bounded decoder deviations from the identity have the same cancellation by the earlier boundedness argument.
In all three cases only absolute values and a constant remain.
Inside each absolute value we multiply the bias by the scale, and outside we multiply the remaining constant by the absolute scale (\Cref{app:packed-reduction}).

Positive scale slices rescale this construction.
At each scale, every lifted decoder is onto because it differs from the identity by a bounded continuous function.
On a negative slice we first choose decoder preimages.
With those inputs fixed the score is bounded in $p$, and the reflected tent and Lipschitz bound give overlap as above.
Every target at scale zero is a limit of targets at negative scales, so closedness of the image gives coverage there too.

A zero output forces the scale and all carried codes to vanish.
At scale zero the decoders are identities, so their inputs also vanish.
The perturbation then vanishes and the planar fold forces both remaining inputs to be zero.
Positive homogeneity now gives properness, and reflection in the second planar input gives degree zero.
Independent variations of the decoders give $2h+1$ branch directions in addition to the two planar directions.
Thus $m$ carried blocks of $h$ labels handle $2\le k\le mh$ colors in dimension $m+2h+4$ at rank $2h+3$ (\Cref{thm:surjrankpacked}).

For $k\ge2$ colors, take an integer $1\le h\le\sqrt{k}$ and use $m=\lceil k/h\rceil$ blocks.
Then $d=\Theta(k/h)$ and $r=\Theta(h)$, so $rd=\Theta(k)$.
For $k$ at most the vertex count, $mh<2k$ ensures polynomial size, so an exponent $o(rd)$ transfers to $o(k)$ for computable choices of $h$.
For each fixed rational $0\le\theta\le1$, choosing $h=\max(1,\lfloor k^{\theta/(1+\theta)}\rfloor)$ gives $r=\Theta(d^\theta)$.
To prescribe $d\ge10$ and $5\le r\le d$, choose $h=\Theta(r)$ small enough that $2h+3\le r$ and $m=d-2h-4=\Theta(d)$.
Then $k=mh=\Theta(rd)$.
Dilating $r-(2h+3)$ carried coordinates adds exactly that many independent branch directions.
For $r=2,3,4$, start with the rank-two reduction in dimension $d=k+3$ and use the same dilation if needed (\Cref{app:packed-reduction}).

For ordinary square networks, $h=\lfloor\sqrt{k}\rfloor$ gives $d^2=\Theta(k)$.
Dilating to full rank and converting to an ordinary network preserves one hidden layer and polynomial encoding length, so the Clique time implication applies.
In the other direction, implementing $f-\mathrm{id}$ as the branch gives a residual representation of rank at most $d$.
Substitution in the residual algorithm gives the $N^{O(d^2)}$ upper bound (\Cref{sec:network-model,sec:clique-transfer}).

\subsection{Other Related Work}\label{sec:related}

Two related lines of work give geometric certificates for coverage and characterize the complexity of other network verification problems.

\paragraph{\emph{Geometric Conditions for Surjectivity.}}
A continuous piecewise-affine map on $\R^d$ with consistently oriented nonsingular pieces on the unbounded cells of a polyhedral subdivision is onto \cite[Proposition~3.6]{Radons19}.
For proper maps, nonzero topological degree gives another sufficient condition.
Our surjectivity reductions produce proper maps of degree zero, for which the degree test is inconclusive.

In a residual architecture a branch with Lipschitz constant below one gives a bijection by the contraction principle \cite[Section~2]{BehrmannGCDJ19}.
Jiang and Haghtalab \cite[proof of Theorem~3.1 and the next paragraph]{JiangH25} use Brouwer's fixed point theorem to prove surjectivity for a continuous residual branch whose input passes through a bounded continuous normalization.
This bounds the update in norm.
A rank bound alone allows unbounded updates, even on the line with $g(x)=\relu(x)$.

Linear complementarity gives a classical special case of shallow square surjectivity.
For an integer $d\ge1$, a matrix $M\in\R^{d\times d}$ is a $Q$-matrix if, for every $q\in\R^d$, there are nonnegative vectors $w,z$ satisfying $w-Mz=q$ and $w_i z_i=0$ for every $i\in\{1,\ldots,d\}$.
Such pairs are exactly $w=\relu(t)$ and $z=\relu(-t)$ with $t=w-z$.
Thus $M$ is a $Q$-matrix exactly when the bias-free network $t\mapsto\relu(t)-M\relu(-t)$ is onto.
Sridhar \cite[Theorems~3 and~4 and Example~2]{Sridhar95} gives degree-zero examples of complementarity maps that are onto and of complementarity maps that miss a target.
Ghorbal and Kozaily \cite{GhorbalK26} study the corresponding covering by cones and give an algebraic characterization in dimension three.

\paragraph{\emph{Related Network Decision Problems.}}
For networks with $d$ inputs, one hidden layer of width $w$, and one output, Froese et al.\ \cite[Theorem~3.2]{FroeseGHS26} decide surjectivity in time $w^d\operatorname{poly}(N)$.
Their Theorem~5.9 shows that this scalar problem is $\Wone$-hard when parameterized by $d$ and that, under the Exponential Time Hypothesis, no algorithm runs in time $\rho(d)N^{o(d)}$ for any computable $\rho$.
For square networks with one hidden layer, \Cref{sec:clique-transfer} relates a subquadratic exponent in $d$ to a sublinear exponent in the number of clique colors.

With two inputs and one output, Froese et al.\ \cite[Corollary~9.3]{FroeseGHS26} prove $\NP$-hardness for variable-depth surjectivity.
\Cref{thm:deepd2} gives $\Pi_2^{\mathsf P}$-completeness with two inputs and two outputs.

B\"urgisser, Cucker, and Jacob\'e de Naurois \cite[Sections~2--3, 4.5 and~7]{BurgisserCN06} report $\Pi_2^{\mathsf P}$-completeness of surjectivity for additive circuits with constants restricted to zero and one.
Besides addition and subtraction, these circuits allow a gate that selects one of three values according to the sign of a fourth.
Such a gate can be discontinuous, and the circuit in their hardness construction has more inputs than outputs.
The networks in the reduction for \Cref{thm:surj} have one hidden layer and compute continuous square maps.

Puthawala et al.\ \cite{PuthawalaKLDH22} characterize injectivity of a single ReLU layer and study inverse stability.
For square continuous piecewise-affine maps, injectivity implies surjectivity \cite[Propositions~3.8 and~3.6]{Radons19}.
Surjectivity alone still allows two inputs to share their output, as the folded constructions here demonstrate.
Network reachability asks for an input satisfying prescribed input and output constraints and is $\NP$-complete already for simple ReLU networks \cite{SalzerL21}.
Our upper bounds use the same fact that a guessed activation pattern leads to linear constraints.
The additional task is to certify coverage of all targets with one network.

\subsection{Discussion}\label{sec:discussion}

For a proper square ReLU map, nonzero degree certifies surjectivity (\Cref{prop:degfacts}).
At degree zero the signed count cannot distinguish a missed regular target from one whose preimages have cancelling determinant signs.
Even among bias-free proper maps of degree zero, deciding surjectivity is $\Pi_2^{\mathsf P}$-complete with one hidden layer and variable dimension (\Cref{thm:surj}).
At variable depth, knowing the entire map obtained by erasing the biases can leave the answer undetermined.
In each fixed dimension $d\ge2$, the instances constructed for \Cref{thm:deepd2} have the same surjective bias-erased map whether or not the original map is onto.

The branch rank of the supplied residual network gives the dimension of the fiber in which to search for a preimage (\Cref{lem:quotient}).
At rank one, after translating the output, either every fiber covers its line or none does because the two tail slopes are shared by all fibers (\Cref{sec:rank-one}).
At rank two, a gap in a planar fiber can depend on the carried labels (\Cref{app:residual-classification}).
At this rank and any fixed positive hidden depth, testing a specified rational target takes polynomial time (\Cref{sec:fixed-rank-upper}).
Deciding coverage of all targets under the same restrictions is $\coNP$-complete when the ambient dimension varies (\Cref{thm:surjrank}).
With variable depth, a single planar fiber can encode a quantified formula, and one carried scale coordinate suffices for the bias-free reduction in dimension three (\Cref{app:deep-rank-two}).

For a residual branch with one hidden layer, the $O((r+1)d)$ exponent reflects two costs.
The rank controls the bound $N^{O(r+1)}$ on the number of hyperplanes, and counting cells raises that bound to a power of order $d$ (\Cref{thm:surjranktime}).
How far this exponent can be reduced is tied to the running time of Multicolored Clique.
Suppose no algorithm decides Multicolored Clique on $n$ vertices with $k$ colors in time $\rho'(k)n^{o(k)}$ for any computable $\rho'$.
The packed reduction in \Cref{sec:clique-transfer} has $rd=\Theta(k)$ on the constructed families, so the hypothesis excludes a surjectivity test taking time $\rho(d,r)N^{o(rd)}$ on those families for any computable $\rho$.
The full-rank construction likewise excludes time $\rho(d)N^{o(d^2)}$ for ordinary square networks with one hidden layer and any computable $\rho$.
Neither implication fixes the constant factor in the exponent.

\subsection{Open Problems}\label{sec:open}

The shallow square result allows the input and output dimensions to grow together.

\paragraph{\emph{Two Output Coordinates.}}
Froese, Grillo, and Skutella \cite[Section~5.3, footnote~3, and Section~6]{FroeseGS25} and Grillo \cite[Section~6.5]{Grillo26} ask about the complexity of surjectivity with multiple outputs.
With two outputs, even the map $t\mapsto(t,t)$ attains every real value in each coordinate while missing the target $(0,1)$.

\begin{openproblem}\label{op:twooutputs}
Is it $\Pi_2^{\mathsf P}$-complete to decide whether a rational ReLU network with one hidden layer computes a surjection from $\R^n$ to $\R^2$ when the input dimension $n$ is part of the input?
\end{openproblem}

\Cref{lem:smalltargets} gives membership in $\Pi_2^{\mathsf P}$ in this regime.
The scalar $\NP$-hardness result \cite[Corollary~17]{FroeseGS25} gives $\NP$-hardness with two outputs by adjoining an independent input and copying it to the second output with two ReLUs.
The shallow square reduction uses a separate target coordinate for each universal variable.
The planar reduction in \Cref{thm:deepd2} uses successive folds to encode these assignments in one real coordinate, with depth growing with the formula.

\phantomsection\addcontentsline{toc}{subsection}{AI Usage Disclosure}
\begingroup
\makeatletter
\let\addcontentsline\@gobblethree
\makeatother
\subsection*{AI Usage Disclosure}

This work was developed with substantial assistance from large language models by OpenAI (ChatGPT) and Google (Gemini).
These tools were used to discover the proofs appearing in this work, locate relevant papers from the literature, and prepare this manuscript.
The author posed the problem, guided the development, and is responsible for any errors.

\endgroup

\subsection{Paper Organization}\label{sec:organization}

\Cref{sec:prelims} sets out the model and proves the finite witness bound.
\Cref{sec:surj} proves the shallow square theorem and applies it to output indistinguishability.
\Cref{sec:rank} classifies residual networks by rank and depth.
\Cref{sec:ranktime} gives the shallow algorithm and relates its exponent to Multicolored Clique.
\Cref{app:rank} proves the planar and rank-two hardness results.
\Cref{app:packed-reduction} gives the packed Clique reduction.

\section{Preliminaries}\label{sec:prelims}

We fix the network representation and the exact decision model.
Rational linear inequalities describe regions on which the network has one affine formula.
In \Cref{sec:smalltargets} we use these regions to bound the bit length of a missed target.
We also introduce the topological tools used to analyze the maps in the hardness reductions.

\subsection{Notation, Networks, and Activation Patterns}\label{sec:network-model}

We use the following conventions for coordinates and sizes.

\begin{definition}[Basic notation]\label[definition]{def:basic}
For an integer $j\ge0$, write $[j]=\{1,\ldots,j\}$, with $[0]=\varnothing$.
We write $\mathbb Z$, $\Q$ and $\R$ for the integers, rationals and reals.
The space $\R^0$ consists of the empty tuple.
The symbol $|S|$ counts the elements of a finite set or the entries of a list $S$, including repetitions in a list.
For a bit string $I$, $|I|$ is its length.
Logarithms are base two.
For vectors $v,w$ of the same length, $v\cdot w=\sum_i v_iw_i$ is their inner product and $|v|=\sqrt{v\cdot v}$ is the Euclidean norm.
For a scalar, $|\cdot|$ denotes absolute value.
Two vectors are perpendicular when their inner product is zero.
We use the Cauchy--Schwarz inequality $|v\cdot w|\le |v||w|$ and the triangle inequality $|v+w|\le |v|+|w|$ (which follows by expanding $|v+w|^2=|v|^2+2(v\cdot w)+|w|^2\le (|v|+|w|)^2$).
For $v\in\R^j$, $\operatorname{abs}(v)$ has entries $|v_i|$, and $\|v\|_\infty=\max_{i\in[j]} |v_i|$ if $j>0$.
For $t\in\R$, $\operatorname{sgn}(t)$ is $-1$, $0$ or $1$ according as $t$ is negative, zero or positive.
On vectors we apply the sign function coordinatewise.

A matrix acts on a vector by taking its inner product with each row.
An affine map $x\mapsto Wx+b$ adds a fixed vector $b$ to this linear map.
The column space of $W$ consists of all linear combinations of its columns, since $Wx$ uses the entries of $x$ as their coefficients.
Vectors are linearly independent if the only linear combination giving zero has all coefficients zero.
Vectors in a space span it if their linear combinations give every vector in it.
An independent list spanning the space is a basis, and its length is the dimension.
The rank of $W$ is the number of vectors in a basis of its column space.
\end{definition}

To prove that a network covers its target space, we will use limits of outputs and values attained along paths.
A ball of radius $r>0$ about $x$ consists of points at distance less than $r$ from $x$, with equality also allowed for a closed ball.
A bounded set fits inside some ball.
A set is open if a small ball about each of its points stays in the set.
A set is closed if it contains the limit in the ambient Euclidean space of every convergent sequence of its elements, and the closure of a set consists of all limits of sequences from the set.

Hence any point outside a closed set $C$ has an open ball disjoint from $C$ (otherwise picking one point of $C$ in each ball of radius $1/k$ would give a sequence in $C$ converging to it), a finite intersection of closed sets is closed (a convergent sequence in the intersection lies in each set, so its limit lies in each set), and any closed set $C$ containing a set $D$ that meets every open ball covers the whole space (picking $x_k\in D$ within $1/k$ of any $x$ gives $x_k\to x\in C$); similarly, for an open set $P$, if $C$ is closed and contains a subset $D\subseteq P$ meeting every open ball inside $P$, then $C$ contains the closure of $P$ (given $y_k\in P$ with $|y_k-x|<1/(2k)$, openness of $P$ gives a ball of radius $r_k>0$ around $y_k$ inside $P$, so $D$ meets the ball of radius $\min(r_k,1/(2k))$ inside $P$ at some $d_k\in D\subseteq C$, and $|d_k-x|\le|d_k-y_k|+|y_k-x|<1/k$ gives $d_k\to x\in C$).
In Euclidean space a set is compact precisely when it is closed and bounded.

A map on a subset of Euclidean space is continuous if it takes every sequence converging in its domain to a sequence converging to the image of the limit.
Thus, when the domain $D\subseteq\R^a$ is closed (for instance, all of $\R^a$), the preimage $f^{-1}(C)$ of a closed set $C\subseteq\R^b$ under a continuous map $f\colon D\to\R^b$ is closed: if a sequence $(x_k)$ in $f^{-1}(C)$ converges to $x\in\R^a$, then $x\in D$ since $D$ is closed, $f(x_k)\to f(x)$ by continuity, and $f(x)\in C$ since $C$ is closed, so $x\in f^{-1}(C)$.
Every linear map $w\mapsto Mw$ sends bounded sets to bounded sets: if $|w|\le R$, then each coordinate satisfies $|w_j|=\sqrt{w_j^2}\le\sqrt{\sum_k w_k^2}=|w|\le R$, hence $|(Mw)_i|\le\sum_j |M_{ij}||w_j|\le R\sum_j |M_{ij}|$, and since $\sum_i a_i^2\le(\sum_i a_i)^2$ for $a_i\ge0$, $|Mw|=\sqrt{\sum_i(Mw)_i^2}\le\sum_i|(Mw)_i|\le R\sum_{i,j}|M_{ij}|$.

A finite union of closed sets is closed: if a sequence in the union converges to $x$, some set in the union contains infinitely many terms of the sequence, and that subsequence also converges to $x$, placing $x$ in that closed set.
A homogeneous linear system of fewer than $d$ equations in $d$ unknowns has a nonzero solution, since row reduction leaves at least one free variable.
More generally, if a list of vectors in $\R^d$ spans a subspace of dimension less than $d$, selecting a basis of that span yields fewer than $d$ equations and hence a nonzero vector perpendicular to every vector in the list.
In particular, a subspace spanned by $m$ vectors has dimension at most $m$ (any $m+1$ linear combinations of them yield a homogeneous system of $m$ equations in $m+1$ unknowns, which has a nonzero solution and hence is linearly dependent).
A continuous real function on a nonempty compact set attains its minimum and maximum.
We use the intermediate value theorem in the following form.
Along a continuous path, a continuous real output attains every value between its endpoint values.

We use two properties of maps to control their growth and the effect of small changes in the input.

\begin{definition}[Homogeneity and Lipschitz continuity]\label[definition]{def:growth}
Let $f\colon\R^a\to\R^b$ for positive integers $a,b$.
It is positively homogeneous if $f(tx)=tf(x)$ for every $x\in\R^a$ and every real $t\ge0$.
For a real $L\ge0$, it is $L$-Lipschitz if $|f(x)-f(y)|\le L|x-y|$ for all $x,y\in\R^a$.
It is Lipschitz if such an $L$ exists.
\end{definition}

For the complexity bounds, we specify the network layer by layer so that the input length accounts for each parameter.

\begin{definition}[ReLU network]\label[definition]{def:network}
A rational ReLU network $\Phi$ has $L$ layers for some integer $L\ge1$, with positive integer dimensions $n_0,\ldots,n_L$.
Layer $i\in[L]$ has a matrix $W_i\in\Q^{n_i\times n_{i-1}}$ and a bias vector $b_i\in\Q^{n_i}$.
For $t\in\R$ set $\relu(t)=\max(0,t)$ and apply $\relu$ to vectors coordinatewise.
For $x\in\R^{n_0}$ set $a_0=x$ and $a_i=\relu(W_i a_{i-1}+b_i)$ for $i\in[L-1]$.
The computed map is $f_\Phi(x)=W_L a_{L-1}+b_L$.
The map $f_\Phi\colon\R^{n_0}\to\R^{n_L}$ is surjective if $f_\Phi(\R^{n_0})=\R^{n_L}$.
The network has $L-1$ hidden layers.
It is square if $n_0=n_L=d$ and bias-free if all $b_i$ vanish.
We take $N$ to be the bit length of the dense binary encoding, including the dimensions and the integer numerator and positive denominator of each parameter.
\end{definition}

Thus a one-hidden-layer network has an affine readout after its single ReLU layer.
Froese, Grillo, and Skutella \cite{FroeseGS25} count the readout when they call this a two-layer network.

We also study square networks that add the input directly to the output of a ReLU network.
In this representation the last weight matrix restricts the possible changes to the input once we subtract the final bias.

\begin{definition}[Residual network]\label[definition]{def:residual}
A residual network on $\R^d$ is specified by a rational ReLU network for its branch $g\colon\R^d\to\R^d$ and computes $f(x)=x+g(x)$.
Its branch rank is the rank of the final weight matrix of $g$.
Its hidden depth, biases and encoding length $N$ refer to those of $g$.
We write $\mathrm{id}$ for the identity map and $I$ for its matrix in the dimension in use.
An input fiber for this branch is a translate of the column space of the final branch matrix $W$, that is, a set of the form $\{x_0+Wv:v\text{ ranges over all inputs to }W\}$ for fixed $x_0\in\R^d$.
\end{definition}

Residual networks and ordinary square ReLU networks with at least one hidden layer convert into one another in polynomial time while preserving hidden depth and zero biases.
Specifically, in a network with positive hidden depth, each input coordinate $x_i$ of $x\in\R^d$ can be carried through a hidden layer by its two channels $\relu(x_i)$ and $\relu(-x_i)$.
Their difference is $x_i$ (for $x_i\ge0$, $\relu(x_i)-\relu(-x_i)=x_i-0=x_i$; for $x_i<0$, $0-(-x_i)=x_i$), and later ReLUs copy either nonnegative channel unchanged since $\relu(c)=c$ for $c\ge0$.
This gives an ordinary network for $f(x)=x+g(x)$ at the same positive hidden depth and with polynomial encoding length.
Conversely, for an ordinary square network with a hidden layer, use those channels in the branch to subtract $x$ from its readout.
The resulting residual network has the same hidden depth, computes the same map, and preserves zero biases.
This conversion allows a branch rank as large as $d$.

To describe where a network follows a fixed affine formula, we need sets cut out by linear inequalities.

\begin{definition}[Polyhedra]\label[definition]{def:polyhedron}
For an integer $a\ge0$, a polyhedron in $\R^a$ is the solution set of finitely many inequalities $v\cdot x\le b$, with $v,x\in\R^a$, $b\in\R$ and $\cdot$ the Euclidean inner product.
It is rational if it admits such a description with rational coefficients and right-hand sides.
An equality can be written as two such inequalities.
The vector $v$ is the row normal, and a row is tight at $x$ if equality holds.
A nonempty face consists of the maximizers of a linear function with a finite attained maximum.
A vertex is a point of the polyhedron that is not the midpoint of two distinct points of it.
A recession direction is a vector that can be added in any nonnegative multiple to any point of the polyhedron without leaving it.
\end{definition}

We specify an affine region by choosing a sign for the affine input to each hidden unit.
At zero either choice gives the same ReLU output.

\begin{definition}[Activation pattern]\label[definition]{def:regions}
For a network $\Phi$ as in \Cref{def:network}, an activation pattern $P$ assigns a bit to each hidden unit.
For each $i\in[L-1]$, let $D_i^P$ be the $n_i\times n_i$ diagonal matrix of layer $i$'s bits.
When $L\ge2$, define the hidden preactivations under this pattern at $x\in\R^{n_0}$ by $z_1=W_1x+b_1$ and $z_{i+1}=W_{i+1}D_i^Pz_i+b_{i+1}$ for $i\in[L-2]$.
The region $C_P$ consists of the inputs for which each $z_i$ satisfies $z_i\ge0$ on bits equal to one and $z_i\le0$ on bits equal to zero.
These inequalities are coordinatewise and apply only to hidden layers.
With no hidden layers, the pattern is empty and $C_P=\R^{n_0}$.
\end{definition}

Each preactivation $z_i$ is affine in $x$ by induction, since the diagonal matrices are fixed.
Each weak linear inequality $v\cdot x\le b$ defines a closed set (the preimage of $(-\infty,b]$ under the continuous map $x\mapsto v\cdot x$), and a finite intersection of closed sets is closed, so $C_P$ is a closed polyhedron.
To verify that a pattern gives the correct evaluation, observe that $D_i^Pz_i=\relu(z_i)$ whenever its weak inequalities hold.
Induction over the layers gives the network output on that region.
The formula is affine in $x$ because the matrices $D_i^P$ are fixed.
Every input belongs to some $C_P$, and both assignments are permitted when a preactivation is zero.

To subdivide these regions later, we will also use strict signs for the nonconstant affine forms in their descriptions.

\begin{definition}[Hyperplane arrangement]\label[definition]{def:arrangement}
In $\R^a$ for an integer $a\ge0$, an affine hyperplane is the zero set of a nonconstant affine form.
A finite collection of affine hyperplanes is called an arrangement.
An open cell is a connected component of the complement of the hyperplanes.
Here this means a maximal set of points that can be joined to one another by continuous paths avoiding every hyperplane.
\end{definition}

Each open cell is specified by a strict sign for every defining form.
Indeed, if two points in the same component had opposite strict signs for some defining form, the intermediate value theorem would make that form vanish along a joining path, contradicting that the path avoids every hyperplane.
Conversely, if two points have the same strict signs, each affine form keeps its sign along the segment between them.
Thus the segment avoids every hyperplane.

\subsection{Decision Problems and Reductions}

Our decision problems have finite binary inputs, even when the network acts on all real vectors.

\begin{definition}[Certificates and reductions]\label[definition]{def:certificates}
A language belongs to $\NP$ if there is a polynomial-time test such that an instance belongs to the language exactly when some polynomial-length bit string makes the test accept it.
The class $\coNP$ consists of complements of languages in $\NP$.
A polynomial-time many-one reduction computes one instance of the destination problem with the same answer as the source instance.
A problem is hard for a class if every language in that class so reduces to it.
Completeness also requires membership.
For a restriction by a promise, the decision procedure must be correct on promised instances and the reduction must always produce promised instances.
\end{definition}

Surjectivity has a universal quantifier over targets, followed by an existential quantifier over preimages.
We use the bounded-quantifier characterization of the polynomial hierarchy.

\begin{definition}[{Second level of the polynomial hierarchy \cite[Proposition~5.3.10]{Wrathall75}}]\label[definition]{def:pi2}
A language belongs to $\Pi_2^{\mathsf P}$ if membership of an instance $I$ can be written as $\forall y\,\exists z\,R(I,y,z)$, with the bit lengths of $y,z$ bounded by a polynomial in $|I|$ and $R$ decidable in polynomial time.
Its complementary class is $\Sigma_2^{\mathsf P}$.
\end{definition}

For second-level hardness we start from a Boolean formula with one universal and one existential block.

\begin{theorem}[{Quantified CNF satisfiability, see \cite[Theorem~3.4]{DockerDLS20}}]\label{thm:aesat}
Let $k,n\ge0$ be integers and $\phi$ a formula in conjunctive normal form (CNF), a conjunction of clauses, each a disjunction of variables or their negations, called literals.
The input explicitly lists the clauses and both variable blocks, including unused variables.
Its total bit length is the size of the quantified formula.
Deciding whether $\forall x\in\{0,1\}^k\,\exists y\in\{0,1\}^n\,\phi(x,y)$ holds for the given formula and variable blocks is $\Pi_2^{\mathsf P}$-complete.
\end{theorem}

\begin{proof}
Membership follows from \Cref{def:pi2} because evaluating a CNF formula on an assignment takes polynomial time.
For hardness, D\"ocker et al.~\cite[Theorem~3.4]{DockerDLS20} prove completeness even for a restricted family of quantified 3-CNF formulas.
Each instance is already a two-block CNF with the required quantifier order.
Listing the variables in each block takes polynomial time and leaves the truth value unchanged.
\end{proof}

For our fixed-depth residual lower bounds, we also measure complexity as a function of a nonnegative integer parameter $k$ (such as the dimension or number of colors).
To compare parameterized problems, we use parameterized many-one reductions, which keep the new parameter controlled by a computable function of the old one.

\begin{definition}[{Parameterized reductions \cite[Definition~13.1]{CyganFKLMPPS15}}]\label[definition]{def:fptred}
A parameterized many-one reduction maps an instance $I$ with nonnegative integer parameter $k$ to a single instance with nonnegative integer parameter and the same yes-or-no answer.
It runs in time $g(k)|I|^{O(1)}$ and produces a parameter at most $h(k)$ for computable functions $g,h$.
Computable means that an algorithm returns the value for each parameter and always halts.
For the standard parameterized intractability class $\Wone$ (whose completeness for Clique is recalled below), a problem is $\Wone$-hard if every problem in $\Wone$ admits a parameterized many-one reduction to it, and $\Wone$-complete if it also belongs to $\Wone$.
\end{definition}

Parameterized reductions are closed under composition, so $\Wone$-hardness transfers under a single parameterized reduction from any $\Wone$-hard problem.
Indeed, suppose a first reduction maps $(I,k)$ to $(I',k')$ in time $g_1(k)|I|^{c_1}$ with $k'\le h_1(k)$, and a second maps $(I',k')$ to $(I'',k'')$ in time $g_2(k')|I'|^{c_2}$ with $k''\le h_2(k')$.
Because the intermediate length $|I'|$ is at most the first running time, raising $|I'|$ to the constant power $c_2$ still gives a computable function of $k$ times a fixed polynomial in $|I|$.
Replacing $g_2(k')$ and $h_2(k')$ by their maxima over all integers from $0$ through $h_1(k)$ yields computable bounds depending only on $k$.

The fixed-depth residual lower bounds use a parameterized graph problem in which each color specifies one vertex choice.
The number of colors also controls the dimension and rank in the running-time reductions.

\begin{definition}[Clique and Multicolored Clique]\label[definition]{def:multiclique}
In Clique the input is a finite simple undirected graph and an integer $k\ge0$.
The question is whether the graph has $k$ distinct pairwise adjacent vertices.
In Multicolored Clique the vertices also have prescribed colors.
The input lists $k$ color classes, possibly empty, assigning each vertex to exactly one class.
The clique must contain one vertex from each class.
For a graph on $n$ vertices we number the vertices from $1$ to $n$ and use explicit lists of vertices and edges.
In running-time bounds that raise $n$ to a power, use two as the base when $n<2$.
The parameter is $k$.
\end{definition}

Clique supplies both $\NP$-hardness and $\Wone$-hardness for our fixed-depth reductions.

\begin{proposition}[Clique hardness]\label[proposition]{prop:clique}
Clique is $\NP$-complete \cite[Main Theorem, item~3]{Karp72} and $\Wone$-hard in $k$ \cite[Corollary~3.2]{DowneyF95}.
Under \Cref{def:fptred}, Cygan et al.\ give $\Wone$-completeness of Clique \cite[Theorem~13.18]{CyganFKLMPPS15} and $\Wone$-hardness of Multicolored Clique \cite[Theorem~13.25]{CyganFKLMPPS15}.
\end{proposition}

The following polynomial-time reduction from Clique shows directly why Multicolored Clique is also $\NP$-hard and preserves the parameter $k$ up to $\max(k,2)$.
Given a graph with vertex set $V$ and $1\le k\le |V|$, make one copy of $V$ for each color.
Join two copies of vertices in different classes exactly when their original vertices are distinct and adjacent.
A $k$-clique can be ordered and copied into the $k$ classes, and a multicolored clique projects to $k$ distinct pairwise adjacent vertices.
This construction is polynomial and keeps $k$ unchanged.
For $k>|V|$ output a fixed no-instance with two colors, and for $k=0$ a fixed yes-instance with one color.
Thus the output parameter is at most $\max(k,2)$.

\subsection{Properness and Topological Degree}

We next describe a signed preimage count for square maps, weighting each preimage by the sign of the determinant of the map's local linear part.
Recall that the determinant of a square matrix sums the signed products obtained by choosing one entry from each row and each column.
The sign is $(-1)^j$ if the list of chosen column indices in row order has $j$ inversions, that is, pairs in decreasing order.
A square matrix is nonsingular when its columns form a basis.
Equivalently, it has an inverse $A^{-1}$, and this happens precisely when $\det A\ne0$; by Cramer's rule and the cofactor expansion, each entry of $A^{-1}$ is a ratio of a polynomial in the entries of $A$ divided by $\det A$.
Recall that the determinant is multiplicative ($\det(AB)=\det(A)\det(B)$, which implies similarity invariance $\det(QMQ^{-1})=\det(M)$), invariant under transposition ($\det(M^\top)=\det(M)$), and multiplicative on block-diagonal matrices ($\det(A_1\oplus A_2)=\det(A_1)\det(A_2)$).

Adding a multiple of one column (or row) to another preserves the determinant, multiplying a column by a scalar multiplies the determinant by that scalar, and rotating in a two-dimensional plane (fixing the perpendicular space) has determinant $1$ (since in an orthonormal basis of that plane and its orthogonal complement the matrix is block diagonal with a $2\times2$ block of determinant $\cos^2\theta+\sin^2\theta=1$ and the identity on the complement).
A reflection reverses one coordinate in a suitable orthonormal basis, a basis of mutually perpendicular unit vectors, and therefore has determinant $-1$ (the product of its diagonal entries in that basis); since $|Rx-Ry|=|R(x-y)|=|x-y|$ for all $x,y$, a reflection is continuous, and $|Rx|=|x|$ keeps the preimage of every bounded set bounded, so it is proper.
We will use reflections below to force degree zero.
To ensure that the signed preimage count is finite and invariant across regular targets, we work with proper piecewise-affine maps.

\begin{definition}[Proper maps and regular targets]\label[definition]{def:degree}
Let $d\ge1$ be an integer.
A continuous map $f\colon\R^d\to\R^d$ is proper if the preimage of each compact set is compact.
The interior of a subset $A\subseteq\R^d$ consists of the points that lie in some open ball contained in $A$, and its boundary consists of the points whose every open ball meets both $A$ and $\R^d\setminus A$.
A polyhedron in $\R^d$ is full-dimensional if it has nonempty interior.
A finite polyhedral subdivision of $\R^d$ is a finite collection of full-dimensional polyhedra covering $\R^d$ and meeting, if at all, in common faces, together with all faces of those polyhedra.
Call $f$ piecewise affine if it is affine on every polyhedron in such a subdivision.
Call a target regular if it has finitely many preimages and the map is locally affine with nonsingular linear part at each of them.
\end{definition}

We can find regular targets for a proper piecewise-affine map in every open ball.
To find one, avoid the images of the boundaries of the full-dimensional pieces and the images of the pieces with singular linear part.
These exceptional images lie in finitely many proper affine subspaces, that is, translates of linear spaces of dimension less than $d$.
Indeed, because a polyhedron $P$ is closed (a finite intersection of closed half-spaces), any boundary point $x$ of $P$ belongs to $P$ and satisfies all defining inequalities weakly; any constant inequality ($v=0$) satisfied at $x$ holds everywhere on $\R^d$, so if every nonconstant defining inequality were strict at $x$, continuity would preserve all of them on a small ball around $x$, placing that ball inside $P$ and contradicting that $x$ is a boundary point.
Thus $x$ satisfies some nonconstant defining inequality at equality.
Each such equality confines the point to a hyperplane of dimension $d-1$, since one coordinate can be solved for using the others.
An affine map cannot increase dimension, since the images of the spanning directions still span the image directions.
A singular matrix has rank less than $d$ even on the whole space.

Each of these proper affine subspaces lies in a hyperplane.
Indeed, its spanning directions impose fewer than $d$ independent homogeneous equations on a normal vector, so there is a nonzero solution.
The hyperplane with this normal through a chosen point of the subspace contains the whole subspace.

\emph{\hypertarget{hyperplane-density}{Avoiding finitely many hyperplanes.}}
Every open ball contains a smaller ball disjoint from any one given hyperplane.
Indeed, a short step along the normal moves a point off the hyperplane, and then the strict sign persists in a neighborhood.
Repeating for finitely many hyperplanes shows that their complement is dense, meaning that it meets every open ball.

Applying this density fact to the finitely many hyperplanes containing the exceptional proper affine subspaces above, let $y$ be any target outside those hyperplanes.
Because the full-dimensional pieces cover $\R^d$, every preimage $x$ of $y$ lies in some full-dimensional piece, which must be nonsingular and must contain $x$ in its interior (since $y$ avoids the images of all singular pieces and all piece boundaries).
On each nonsingular piece $f(x)=Ax+b$ has invertible linear part $A$, so $Ax+b=y$ has at most one solution $x=A^{-1}(y-b)$.
Since the subdivision has finitely many pieces, $y$ has finitely many preimages and is therefore regular.

At a regular target, count the preimages with positive determinant and subtract the number with negative determinant.
A missed target gives the empty sum, zero.
For example, the map $x\mapsto |x|$ has two preimages of each positive target whose slope signs $-1$ and $1$ cancel, giving the same count, zero, as for any negative target, which has no preimages.
We first check that this procedure applies to proper square networks and then show why the result is independent of the regular target.

\emph{Affine pieces of a network.}
To use the signed count for a proper square network, we construct a subdivision.
We refine the regions of \Cref{def:regions} so that neighboring pieces meet along common faces.
A set is convex when it contains the segment between any two of its points.
The closure of a set consists of all limits of sequences from the set.
There are at most $2^{\sum_{i=1}^{L-1} n_i}$ activation patterns $P$, so collecting all nonconstant affine forms defining all regions $C_P$ gives a finite list of forms and finitely many strict-sign regions as in \Cref{def:arrangement}.
Each nonempty set $U$ with fixed strict signs is open (around any point of $U$, each of the finitely many strict inequalities persists on a small ball, and taking the smallest radius stays in $U$) and convex (an affine form keeps its strict sign along any segment between two points of $U$).
Picking any $x_0\in U$, \Cref{def:regions} places $x_0\in C_P$ for some pattern $P$; every defining weak inequality of $C_P$ is either constant (hence holds on all of $\R^d$) or one of the collected forms (whose sign is fixed on $U$), so $U\subseteq C_P$.
Its closure $\overline{U}$ equals the set $W$ defined by the corresponding weak signs: $W$ is closed and contains $U$, giving $\overline{U}\subseteq W$, and conversely the segment from any $x\in W$ toward a point $x_0\in U$ satisfies the strict signs everywhere except possibly at $x$, giving $W\subseteq\overline{U}$.

Two such closures intersect by imposing equality on the rows where their signs differ.
In each closure, consider just those rows and sum their slacks, where the slack of $v\cdot x\le b$ is $b-v\cdot x$.
If the intersection is nonempty, the negative of this sum attains its maximum zero exactly there.
Removing the constant from this affine objective leaves the maximizers unchanged, so the intersection is a face of each closure.

By the hyperplane argument above, the points with strict signs for all the collected forms are dense.
The finitely many closures cover the space, since their union is closed and contains this dense set.
Continuity extends the affine formulas to the closures.

\emph{From a signed count to a map of the sphere.}
To see why the count is independent of the regular target, we will identify it with an integer defined without choosing a target.
This integer, the degree, records how the map acts on the sphere.
For a general proper continuous map $f\colon\R^d\to\R^d$ with $d\ge1$, add a single point $\infty$ to $\R^d$ to obtain the sphere $S^d$.
Picture the unit sphere in $\R^{d+1}$ with its north pole removed.
Each line from that pole through a point in the equatorial plane meets the sphere again at exactly one point.
As the point in the plane goes farther away, the second intersection approaches the pole, which represents $\infty$.
A sequence in $\R^d$ converges to $\infty$ precisely when its norm tends to infinity, in any direction.

Every closed target ball has compact, hence bounded, preimage by properness.
A sequence tending to $\infty$ eventually leaves each such preimage, so its images eventually leave every closed ball.
Thus setting $f(\infty)=\infty$ extends $f$ continuously to the sphere.
To define the degree, we represent the sphere by a signed sum of pieces whose boundaries cancel.
We then track the image of this sum under the extension.

\begin{definition}[Cycles on the sphere]\label[definition]{def:cycles}
Fix an integer $d\ge1$.
A convex combination of finitely many points in a Euclidean space is a weighted average with nonnegative weights summing to one.
The set of all such combinations is their convex hull.
The points are affinely independent if the differences from one chosen point to all the others are linearly independent.
For each integer $j\ge0$, a $j$-simplex is the convex hull of $j+1$ affinely independent points, its vertices.
In dimensions one, two and three these are segments, triangles and tetrahedra.
An ordered simplex comes with an ordering of its vertices.
For an ordered simplex of positive dimension, the boundary assigns the face omitting vertex $i$ the sign $(-1)^i$, numbering from zero.
For example, the boundary of a directed segment is its end minus its start.

The standard $j$-simplex consists of the nonnegative vectors in $\R^{j+1}$ whose entries sum to one.
Its vertices are the unit coordinate vectors in coordinate order.
Take a formal integer sum of continuous maps from the ordered standard $d$-simplex into $S^d$, allowing each map to fold or collapse its simplex.
The boundary of the sum is the sum of the signed restrictions to faces, each parameterized by its remaining vertices in order.
The sum is called a cycle if its boundary is zero.
For example, dividing a circle into edges directed around it gives a cycle because each endpoint occurs once with each sign.

Call two cycles equivalent if their difference is the boundary of an integer sum of mapped $(d+1)$-simplices.
Each equivalence class is called a homology class.
These classes form the singular homology group $H_d(S^d;\mathbb Z)$ under addition.
Adding two representatives gives a well-defined class because a sum of boundaries is itself a boundary.
A triangulation of $S^d$ is a finite collection of simplices, closed under taking faces and meeting along common faces, together with a continuous bijection with continuous inverse identifying their union with $S^d$.
Simplicial homology fixes one total ordering of all triangulation vertices (inducing an order on every simplex) and uses formal integer sums of those ordered $d$-simplices, with the same boundary operator and equivalence modulo boundaries of $(d+1)$-simplices.
\end{definition}

The next two facts identify the group of these classes and let us compute a generator from a triangulation.
An isomorphism here is a bijection preserving addition, and a generator is a class whose integer multiples give every class.

\begin{proposition}[{Sphere homology \cite[Corollary~2.14 and Theorem~2.27]{Hatcher02}}]\label[proposition]{prop:sphere}
For $d\ge1$ the group $H_d(S^d;\mathbb Z)$ is isomorphic to $\mathbb Z$.
For a triangulation of the sphere, sending each ordered simplex to its inclusion in the sphere induces an isomorphism from simplicial to singular homology.
\end{proposition}

For a generator, use the boundary of a $(d+1)$-simplex as a triangulated sphere.
Projection along rays from an interior point identifies its boundary with a sphere, since each ray meets the boundary exactly once.
Number the vertices from $0$ to $d+1$.
Give the $d$-face omitting vertex $i$ coefficient $(-1)^i$ in the inherited vertex order.

The boundary of this signed sum is zero.
For $i<j$, omitting $i$ first moves $j$ to position $j-1$.
The sign of the shared face in this order is $(-1)^i(-1)^{j-1}$.
Omitting $j$ first gives $(-1)^j(-1)^i$, the opposite sign.
Only these two $d$-faces contain the shared face.
Thus in any simplicial cycle of this triangulation their multiplicities relative to the chosen signs must agree, and this holds for every pair.
The sum of all the oriented $d$-faces thus generates the cycles, and the triangulation has no $(d+1)$-simplices whose boundaries could identify different multiples.
By \Cref{prop:sphere}, this signed sum also generates singular homology.
We take its class to represent the integer $1$, so the sum taken $k$ times represents $k$, with a negative multiplicity reversing signs.

\begin{definition}[Degree on the sphere]\label[definition]{def:spheredegree}
For an integer $d\ge1$ and a proper continuous map $f\colon\R^d\to\R^d$, composing each mapped simplex with the extension of $f$ preserves boundaries, since composition commutes with restriction to a face.
It therefore takes cycles to cycles, and cycles that differ by a boundary still differ by a boundary after mapping.
The integer represented by the image of the class $1$ is the degree $\deg f$ of $f$ \cite[Section~2.2]{Hatcher02}.
\end{definition}

The identity leaves the generator unchanged and has degree $1$.
In the sphere model a reflection that changes the sign of one coordinate interchanges the two hemispheres separated by the corresponding coordinate plane.
Such a reflection has degree $-1$ by Hatcher \cite[Section~2.2, property~(e)]{Hatcher02}.

To compare degrees we will deform one map into another while controlling the preimages of bounded sets.

\begin{definition}[Uniformly proper homotopy]\label[definition]{def:uniformproper}
For an integer $d\ge1$, a homotopy is a continuous map $H\colon[0,1]\times\R^d\to\R^d$ between its endpoint maps $H(0,\cdot)$ and $H(1,\cdot)$.
It is uniformly proper if for each bounded target set $B$ there is a bounded set containing every $x$ with $H(t,x)\in B$ for some $t\in[0,1]$.
\end{definition}

For continuous maps on Euclidean space, properness is equivalent to the preimages of bounded sets being bounded.
If the map is proper, contain the bounded target set in a closed ball.
Its preimage lies in the compact preimage of that ball, so it is bounded.
Conversely, the preimage of a compact set is closed by continuity and bounded by assumption, hence compact.
In particular, a lower bound $|f(x)|\ge c|x|$ for $|x|\ge R$, with $c>0$, gives properness.
An output of norm at most $M$ then forces $|x|\le\max(R,M/c)$.

For a proper piecewise-affine map we seek to extend the signed count from regular targets to all targets.

\begin{definition}[Extension of the signed count]\label[definition]{def:brouwer}
Let $d\ge1$, let $f\colon\R^d\to\R^d$ be proper and piecewise affine, and fix $y\in\R^d$.
At a regular target $y$ keep the signed count unchanged.
At any other target $y$ take the limit of the signed counts as regular targets approach $y$, provided the limit exists.
\end{definition}

Regular targets occur in every open ball by the hyperplane argument above.
The sphere degree will give the limit.
We then compare the extended count with the classical Brouwer degree, an integer defined independently for a map on a domain at a specified target.
Here we use only the whole domain $\R^d$.

\begin{proposition}[Degree facts]\label[proposition]{prop:degfacts}
For continuous proper self-maps of $\R^d$, $d\ge1$, the following properties hold \cite[Section~2.2 and Proposition~2.30]{Hatcher02}.

Maps connected by a uniformly proper homotopy have the same degree.
Degrees multiply under composition of proper maps.
For a target with finitely many preimages, at each of which the map is locally affine with a nonsingular matrix, the degree is the sum of the determinant signs of these matrices.
For proper piecewise-affine maps the extended count exists at every target and equals the sphere degree.
It also equals the classical Brouwer degree on $\R^d$ at that target \cite[Theorems~3.9 and~3.15]{BenevieriFPS23}.
A proper map of nonzero degree is surjective.
\end{proposition}

\begin{proof}
For homotopy invariance, uniform properness lets us extend the homotopy continuously at infinity.
Indeed, for each compact target set, a single ball contains all its preimages throughout the homotopy.
The two sphere extensions are thus joined by a homotopy on the sphere.
Hatcher's homotopy invariance for sphere maps gives equality of their degrees.

For the composition law, the composition $g\circ f$ of two proper continuous maps is continuous and proper, because for any compact set $K\subseteq\R^d$ the preimage $g^{-1}(K)$ is compact and hence $(g\circ f)^{-1}(K)=f^{-1}(g^{-1}(K))$ is compact.
Extending a composition gives the composition of the extensions, since the two maps agree at every finite point and both fix infinity.
By \Cref{def:spheredegree}, each extension sends the class $1$ to its degree.
As mapping a sum of cycles preserves addition, the extension multiplies every integer class by that degree.
Applying the two extensions in succession thus multiplies their degrees.

For the signed count, use the local formula of Hatcher \cite[Section~2.2, Proposition~2.30]{Hatcher02}.
For a sphere map with finitely many preimages of a target, this formula expresses the degree as a sum of integers, one per preimage.
Each integer, called the local degree, depends only on the restriction to an arbitrarily small neighborhood of that preimage.
The extension fixes infinity, so for a finite target all the terms come from finite inputs.
If the map misses a finite target, the sum is empty and the degree is zero.

At a regular preimage the map agrees locally with an invertible affine map $x\mapsto Ax+b$ defined on all of $\R^d$.
The two maps therefore have the same local degree there.
This affine map is proper since $A$ is invertible and the inverse $y\mapsto A^{-1}(y-b)$ maps bounded sets to bounded sets.
It has just one preimage of the target, so its local contribution equals its entire degree.

To compute that degree, deform the columns of $A$ in order.
For each earlier unit direction $v$, subtract the projection $(w\cdot v)v$ from the current column $w$.
This makes the column perpendicular to $v$ (since $(w-(w\cdot v)v)\cdot v = w\cdot v - (w\cdot v)(v\cdot v) = 0$ as $|v|=1$) and leaves it perpendicular to every other earlier unit direction $v'$ (since $(w-(w\cdot v)v)\cdot v' = w\cdot v' - (w\cdot v)(v\cdot v') = 0$ as $w\cdot v'=v\cdot v'=0$).
Perform each subtraction continuously, starting with zero and ending with the full projection.
Adding multiples of other columns preserves the determinant, so no column becomes zero.
Before going to the next column, scale the current one to unit length by a positive factor, preserving the determinant sign.

In dimension at least two, rotate the first unit column onto the first coordinate axis in the positive direction, rotating all columns together.
Each rotation is an orthogonal linear map preserving lengths and inner products, so all columns remain orthonormal and every previously fixed coordinate axis stays fixed as we continue in the space perpendicular to the axes already fixed.
At each step before the last, rotate in the plane spanned by the current and desired directions.
If they are opposite, use a half-turn in any remaining plane containing the column, and if they agree, leave it fixed.
The final column is then a unit vector perpendicular to the first $d-1$ coordinate axes, so it must be plus or minus the $d$-th unit coordinate vector (only the last column can carry a minus sign).
Rotations have determinant one, so by determinant multiplicativity the endpoint has the same determinant sign as $A$, giving the identity for positive determinant and a reflection for negative determinant.
In dimension one the scaling alone reaches that endpoint.

Scale $b$ to zero along this path.
The inverse matrices vary continuously, since their entries are ratios of polynomials in the matrix entries with nonzero determinant as denominator.
On the compact time interval their entries stay bounded.
The inverse affine formulas thus send any bounded set into a common ball, as uniform properness requires.
The degree is consequently $\operatorname{sgn}\det A$, giving the sign in the sum.

For a proper piecewise-affine map $f$, we have now proved that every regular target gives the same signed count, namely the sphere degree of $f$.
Since the regular targets are dense, the limit in \Cref{def:brouwer} exists at every remaining target and equals that same integer.

It remains to compare this integer with the classical Brouwer degree \cite[Theorems~3.9 and~3.15]{BenevieriFPS23}.
At a regular target $y_0$, the Brouwer computation formula \cite[Theorem~3.15]{BenevieriFPS23} sums the signs of the Jacobian determinants over the finitely many preimages of $y_0$, which is exactly the signed count.
Indeed, near each preimage the affine matrix describes the change in output exactly and hence is the derivative.

Now fix a regular target $y_0$ and an arbitrary target $y_1$ in $\R^d$.
Use the constant homotopy $H(t,x)=f(x)$ for $0\le t\le1$ and move the target along $y(t)=(1-t)y_0+ty_1$.
For every compact set $K\subseteq\R^d$, the preimage under $H$ is $[0,1]\times f^{-1}(K)$, which is compact by properness of $f$.
Because the domain $\R^d$ has empty boundary, the target path cannot meet the image of the domain boundary.
By homotopy invariance for proper homotopies with a continuous target path \cite[Theorem~3.9]{BenevieriFPS23}, the classical Brouwer degree at $y_1$ equals its value at $y_0$.
That value is the signed count at $y_0$, which we have shown equals the extended count at $y_1$.
Finally, a proper map of nonzero degree cannot miss any finite target, because a missed target gives the empty sum zero in the local formula above, so the map is surjective.
\end{proof}

We record two immediate consequences of \Cref{prop:degfacts} used below to force degree zero in our hardness reductions.
If $f\circ R=f$ for a reflection $R$, then $R$ is continuous and proper with $\deg R=-1$, so multiplicativity gives $\deg f=\deg f\cdot\deg R=-\deg f$, hence $\deg f=0$.
Degree also multiplies under direct products of square piecewise-affine proper maps $f_1\colon\R^{d_1}\to\R^{d_1}$ and $f_2\colon\R^{d_2}\to\R^{d_2}$.
To see that $f_1\times f_2$ is proper, enclose any compact set $K\subseteq\R^{d_1}\times\R^{d_2}$ in a product of closed balls $B_1\times B_2$ (since $K$ is bounded, $|(y_1,y_2)|\le R$ gives $|y_1|\le R$ and $|y_2|\le R$).
Then $(f_1\times f_2)^{-1}(K)$ is closed by continuity and lies inside the bounded set $f_1^{-1}(B_1)\times f_2^{-1}(B_2)$ (each factor is compact, hence bounded, by properness of $f_1$ and $f_2$), so $(f_1\times f_2)^{-1}(K)$ is compact.
To compute the degree, choose a target in each factor away from the images of affine-region boundaries and singular regions.
The preimages in the product are pairs of preimages, their determinant signs multiply (the local linear part is block diagonal, so its determinant is the product of the two block determinants), and the sum over pairs is the product of the two sums.

\subsection{Finite Witnesses for a Missed Target}\label{sec:smalltargets}

Our first proof that rational ReLU network surjectivity belongs to $\Pi_2^{\mathsf P}$ uses formulas over the reals.
The same argument bounds the bit length of a missed target when the network is not surjective.

\begin{proposition}[{Real addition \cite[Theorem~3.1 and Lemmas~3.2 and~3.3]{Sontag85}}]\label[proposition]{prop:addition}
A rational linear comparison tests a rational affine form against zero using equality or a weak or strict inequality, with coefficients encoded in binary.
Let $F(y,u)$ be a Boolean combination of such comparisons in two finite blocks of real variables.
Deciding $\forall y\,\exists u\,F(y,u)$ belongs to $\Pi_2^{\mathsf P}$.
If this sentence is false, there is a rational $y$ of bit length polynomial in the formula length such that no $u$ satisfies $F(y,u)$.
\end{proposition}

The first assertion applies Sontag's theorem to the negated sentence, whose first block is existential.
For the second, Sontag's Lemma~3.3 eliminates $u$ from $\exists u\,F(y,u)$ with a polynomial bound on the bit size of each resulting hyperplane.
Negation preserves those hyperplanes.
Lemma~3.2 of the same paper bounds the size of a satisfying point of the negation in terms of the number of variables and the maximum hyperplane size, independently of the number of comparisons.

To apply \Cref{prop:addition} to surjectivity, we need a formula of polynomial size that expresses network evaluation using rational linear comparisons.

\begin{proposition}[{Network evaluation \cite[Lemma~3.2]{Wurm26}}]\label[proposition]{prop:evaluation}
For a network with rational parameters and activations from a fixed finite family whose graphs are Boolean combinations of rational linear comparisons, a quantifier-free formula of polynomial size relates the inputs to all node values.
\end{proposition}

In \Cref{prop:evaluation}, use ReLU for the hidden nodes and the identity for the readout.
Each affine layer contributes rational linear equations, and each ReLU with input $s$ and output $t$ contributes \mbox{$(s\le0\land t=0)\lor(s\ge0\land t=s)$}.
Let $y$ be the target vector, equate the readout to $y$ and let $u$ collect the inputs and node values.
Then \Cref{prop:addition} gives the $\Pi_2^{\mathsf P}$ upper bound and the short missed target.

We next give a second, self-contained geometric proof (\Cref{lem:smalltargets}) that describes the image of each activation region with inequalities of polynomial bit length.
Beyond recovering $\Pi_2^{\mathsf P}$ membership and the polynomial-bit missed target, this geometric description also establishes that the network image is closed (so checking a dense set of targets suffices for surjectivity) and that point membership in the image lies in $\NP$.

The main obstacle in bounding the bit length of a missed target geometrically is that a ReLU network can have exponentially many activation regions, so avoiding every nonempty region image can impose exponentially many linear constraints on a missed target.
To avoid bit-length blowup from the number of constraints, we use two descriptions of a rational polyhedron whose conversion bounds depend only on the dimension and the maximum inequality bit length, not on the number of inequalities.

\begin{proposition}[{Polyhedral size bounds \cite[Section~10.2, Theorem~10.2]{Schrijver86}}]\label[proposition]{prop:polybits}
Let $P\subseteq\R^a$ be a nonempty rational polyhedron with $a\ge1$.
An inequality description of $P$ lists finitely many rational inequalities whose common solution set is $P$.
A generator description lists finitely many points and direction vectors in $\Q^a$.
The cone generated by the directions is the set of their linear combinations with nonnegative coefficients.
A generator description of $P$ expresses $P$ as the set of all sums of a convex combination of the listed points and a vector in this cone.

The facet complexity of $P$ is the least bound, at least $a$, on the size of each inequality in some inequality description of $P$.
Its vertex complexity is the least bound, again at least $a$, on the size of each point or direction in some generator description of $P$.
In Schrijver's encoding each complexity is at most $4a^2$ times the other.
\end{proposition}

For the polynomial bounds below, measure a rational vector by the sum of the binary lengths of the signed numerators and positive denominators of its entries in lowest terms.
For an inequality, count the row and its right-hand side together.
Schrijver's size convention and this bit count are polynomially equivalent for each such object.
The factor $4a^2$ refers to the convention in \Cref{prop:polybits}.

The bound controls the length of one generator or one inequality.
There may be exponentially many of them.
For instance, the cube $[0,1]^a$ has $2a$ defining inequalities and $2^a$ corners, one for each binary vector.

For a single activation pattern we can test whether a target has a preimage by solving a small system of linear inequalities.

\begin{proposition}[Rational linear programming]\label[proposition]{prop:lp}
For an explicitly listed system of weak linear inequalities with binary-encoded rational data, feasibility is decidable in polynomial time \cite{Khachiyan79}.
Given also a rational linear objective, one can detect unboundedness on the feasible set or find a rational optimizer when the optimum is finite, in polynomial time \cite[Theorems~10.4 and~13.4]{Schrijver86}.
\end{proposition}

The size bounds give a short witness outside the image, while linear programming tests a proposed preimage region.

\begin{lemma}\label[lemma]{lem:smalltargets}
The image of a rational ReLU network is closed.
If the image is not the entire output space, it misses a rational target of bit length polynomial in $N$.
Given a rational target, deciding whether it has a preimage belongs to $\NP$.
Hence surjectivity belongs to $\Pi_2^{\mathsf P}$, with the depth and dimensions given as part of the input.
\end{lemma}

\begin{proof}
For a pattern $P$, express the preactivation equations and signs of \Cref{def:regions} as a system of rational linear constraints in the input $x$ and all the preactivation variables $z_i$.
The output on this system is $W_LD_{L-1}^Pz_{L-1}+b_L$ if $L\ge2$, and $W_1x+b_1$ if $L=1$.
The part $Q_P$ of the image reached on $C_P$ is the affine image of this lifted feasible set.
An infeasible pattern contributes the empty set.

Each inequality in the system has bit length polynomial in $N$, uniformly in $P$.
Apply \Cref{prop:polybits} to the lifted polyhedron for each feasible pattern.
Here both the dimension of the lifted system and the number of output coordinates are polynomial in $N$, since the dense encoding lists every layer's weights and biases.
The lifted system therefore has point and direction generators of polynomial bit length whenever it is feasible.

The affine output map sends the point generators to rational points, and its linear part sends the direction generators to rational directions.
Their convex combinations and nonnegative direction sums give exactly $Q_P$, since applying the affine map to an input combination yields the corresponding output combination.
Each mapped generator has polynomial bit length because each of its coordinates is a sum of $m=\operatorname{poly}(N)$ products of pairs of $B$-bit rationals ($B=\operatorname{poly}(N)$): placing all $m$ terms over the product of their denominators gives a denominator bounded by $(2^{2B})^m$ and a numerator bounded by $m(2^{2B})^m$, both of bit length $O(mB)=\operatorname{poly}(N)$.

To see that $Q_P$ is a rational polyhedron, append the output equations and eliminate the other coordinates one at a time.
For each eliminated variable $x_k$, divide every inequality in which $x_k$ has a nonzero coefficient $a$ by $|a|>0$ to rewrite it either as a rational lower bound $L_i\le x_k$ (when $a<0$) or as a rational upper bound $x_k\le U_j$ (when $a>0$).
Retain the inequalities independent of $x_k$ and add the rational inequality $L_i\le U_j$ for every lower bound $L_i$ and upper bound $U_j$.
Given values of the remaining variables satisfying this reduced system, choose a value for the eliminated variable as follows: if there is a lower bound, choose the largest lower bound; if only upper bounds occur, choose the smallest of them; and if neither occurs, choose zero.
This proves sufficiency of the reduced system, and necessity follows from any feasible value of the eliminated variable.

Now \Cref{prop:polybits} applied to the mapped generators bounds the facet complexity of $Q_P$ by a polynomial in $N$.
The bound controls each inequality independently of the number of generators or patterns.
Thus every nonempty $Q_P$ is defined by finitely many weak inequalities and is closed.
The network image is their finite union, so it too is closed.

Suppose the image misses a target $y^*$.
For each nonempty $Q_P$, choose from its short description one inequality $a_P\cdot y\le\beta_P$ that $y^*$ violates.
Consider the system
\[
0\le\epsilon\le1,\qquad a_P\cdot y\ge\beta_P+\epsilon
\quad\text{for each nonempty }Q_P.
\]
At $y^*$ we can take $\epsilon$ to be the minimum of one and the finitely many positive differences $a_P\cdot y^*-\beta_P$.
Conversely, any feasible pair with $\epsilon>0$ gives a missed target $y$, since it violates a defining inequality of every nonempty $Q_P$.

The new system has polynomial dimension and each row has polynomial bit length.
By \Cref{prop:polybits} we can take its point and direction generators to have polynomial bit length.
Every direction generator has zero $\epsilon$-coordinate because $\epsilon$ is bounded above and below.
Some point generator must therefore have $\epsilon>0$, since otherwise all feasible pairs would have $\epsilon=0$.
Its $y$-coordinate is the required short rational target.

For the point-membership test, guess a pattern and impose the target equation in its lifted system.
The resulting rational linear program has size polynomial in $N$ and the target length, so \Cref{prop:lp} decides feasibility in polynomial time.
There is a preimage exactly when one such system is feasible.
The small-target bound says that a network is surjective exactly when every rational target of the bounded bit length passes this test.
Using a string encoding for targets and accepting malformed target strings vacuously yields the definition of $\Pi_2^{\mathsf P}$.
\end{proof}

\section{Shallow Square Surjectivity}\label{sec:surj}

\Cref{lem:smalltargets} gives the upper bound for arbitrary depth.
We prove a matching lower bound with one hidden layer, then reduce surjectivity to the problem of comparing two output sets of a single network.

\subsection{Encoding Assignments by Signs}\label{sec:assignment-signs}

To prove $\Pi_2^{\mathsf P}$-hardness in \Cref{thm:surj}, we reduce from quantified CNF satisfiability (\Cref{thm:aesat}).
In the reduction, the signs of designated nonzero target coordinates encode the universal assignment, and the signs of the nonzero input coordinates representing existential variables encode a choice of existential completion.

\begin{theorem}[Formal version of \Cref{ithm:surj}]\label{thm:surj}
Deciding whether a square rational ReLU network with one hidden layer is surjective is $\Pi_2^{\mathsf P}$-complete.
The problem remains $\Pi_2^{\mathsf P}$-complete on the promise that the network has no biases and computes a proper map of degree zero.
\end{theorem}

To prove \Cref{thm:surj}, we first construct a planar factor (\Cref{ex:shallowdegreezero}) that imposes the degree-zero promise via a direct product, and then build a bias-free proper main factor whose surjectivity matches the truth of a quantified CNF formula (\Cref{thm:aesat}), with output coordinates partitioned into existential-magnitude outputs, universal coordinates, and a single final clause-testing output.
When the formula is true, for every choice of the non-final outputs (existential-magnitude and universal coordinates) whose universal coordinates are nonzero, the proof constructs two curves on which those outputs stay fixed.
They meet at one input, and the main factor's last output tends to opposite infinities along them.
If a universal assignment has no satisfying completion, we choose values for the main factor's non-final outputs that encode this assignment.
The main factor's last output is then bounded below on all inputs giving these values.

\begin{example}\label[example]{ex:shallowdegreezero}
The following planar proper surjection of degree zero is computed without biases with one hidden layer.
For real $s,t$, put $a=|s|$, $b=|t|$ and
\[
D=\max(a/4,b)-2\max(a/2,b)+\max(3a/4,b),\qquad
F(s,t)=(a-b,s-8D).
\]
For each $k\in\{1/4,1/2,3/4\}$ the term $\max(ka,b)$ equals $(|ks+t|+|ks-t|)/2$: indeed, for any reals $u,v$, if $|u|\ge|v|$ then $u+v$ and $u-v$ both lie in $[0,\infty)$ when $u\ge0$ or in $(-\infty,0]$ when $u\le0$, so $|u+v|+|u-v|=2|u|$, whereas if $|v|>|u|$ then $u+v$ and $v-u$ both lie in $[0,\infty)$ when $v\ge0$ or in $(-\infty,0]$ when $v\le0$, so $|u+v|+|u-v|=2|v|$, giving $(|u+v|+|u-v|)/2=\max(|u|,|v|)$ (take $u=ks$, $v=t$).
Thus the realization uses a single hidden layer.

Fix the first target coordinate $X$ and set $b=a-X$.
When $X\le0$, we have $b=a-X\ge a\ge 3a/4\ge a/2\ge a/4\ge0$ for all $s$ (admissible via $t=b$), so all three maxima equal $b$ and $D=b-2b+b=0$, and the second coordinate equals $s$, taking all real values.
For $X>0$, at the endpoint $s=-X$ of the negative branch $s\le-X$ we have $a=X$ and $b=0$, so $D=X/4-2(X/2)+3X/4=0$ and the second coordinate equals $-X$.
On the positive branch $s\ge X$, set $s=2X$, so $b=X$.
The three maxima are $X,X,3X/2$, giving $D=X/2$ and second coordinate $2X-8(X/2)=-2X$.
For $a=|s|\ge4X$, we have $b=a-X\ge3a/4$, so all three maxima equal $b$ and $D=0$.
The second coordinate therefore equals $s$ in both tails.
By the intermediate value theorem the negative branch covers $(-\infty,-X]$ and the positive branch covers $[-2X,\infty)$.
These intervals overlap because $X>0$.
We will use this overlap again in \Cref{app:residual-classification}.

For $X=0$ the second coordinate is $s$, so the only preimage of zero is zero.
By continuity, $|F(s,t)|$ has a positive minimum on the unit circle.
By homogeneity, multiplying that minimum by the input norm gives a lower bound on the output norm, proving properness.
The reflection $R(s,t)=(s,-t)$ preserves $b$ and hence $F$.
By \Cref{prop:degfacts}, $\deg F=\deg(F\circ R)=-\deg F$, so $\deg F=0$.
\end{example}

\begin{proof}[Proof of \Cref{thm:surj}]
Membership follows from \Cref{lem:smalltargets}.
For hardness, take an instance $\forall x\,\exists y\,\phi(x,y)$ of \Cref{thm:aesat}, with $k$ universal and $n$ existential variables.
Adding unused variables lets us assume $k,n\ge1$.
Give each existential variable $y_i$ a copy $y_i'$ and add the two clauses expressing $y_i=y_i'$.
They are $\neg y_i\vee y_i'$ and $y_i\vee\neg y_i'$.
Denote the resulting formula by $\phi'$.
For a fixed assignment to $x$, its existential satisfiability is unchanged.
Flipping a single one of the $2n$ existential bits in a satisfying assignment falsifies at least one equality clause.

The input is $(p,\eta,u)\in\R\times\R^{2n}\times\R^k$.
The real parameter $p$ sets the scale, and the signs of $\eta$ and $u$ will represent existential and universal choices, respectively.
For a literal $\ell$ of $\phi'$ let $q_\ell$ be its corresponding coordinate in $\eta$ or $u$, and let $s_\ell$ be $1$ for a positive literal and $-1$ for a negative one.
The outputs are $(A,U,B)\in\R^{2n}\times\R^k\times\R$.

The block $A$ constrains the magnitudes of the existential coordinates while leaving their signs free.
We want a nonzero target for $U_i$ to fix the sign of $u_i$ while allowing its magnitude to grow with $p$.

The clause test in $B$ depends on the magnitudes as well as the signs.
At positive scale $p$, a variable takes value $p$ for true and $-p$ for false in the Boolean encoding.
A literal $\ell$ then contributes $\tfrac12(p+s_\ell q_\ell)$ to its clause, giving $p$ for a true literal and zero for a false one.
Subtracting these contributions from $p$ and applying ReLU gives $p$ for a false clause and zero for a true one.

Away from the Boolean encoding, a small universal coordinate can make even a false literal contribute to its clause.
We therefore add a penalty to $B$ for universal coordinates near zero relative to the scale.
In the formulas below $j\in[2n]$, $i\in[k]$, and $C$ runs over the clauses of $\phi'$.
\begin{align*}
A_j&=|\eta_j|-p,\\
U_i&=S(u_i,p),\\
S(a,p)&=a+p-2\relu(a+p)+2\relu(a+p/2)-2\relu(a-p/2)+2\relu(a-p),\\
B&=\sum_{C}\relu\left(p-\sum_{\ell\in C}\tfrac12(p+s_\ell q_\ell)\right)
-\tfrac12p
+2\sum_i\left(\relu(u_i+p/2)-2\relu(u_i)+\relu(u_i-p/2)\right).
\end{align*}

For $p\ge0$, the contribution of coordinate $u_i$ to the final sum, including the factor two, is $\max(0,p-2|u_i|)$.
Indeed, splitting at $-p/2$, $0$ and $p/2$ gives zero outside the middle two intervals and $p-2|u_i|$ inside.
Thus $u_i=0$ incurs penalty $p$, whereas $u_i=\pm p$ incurs none.

Every displayed output is a linear combination of ReLUs of homogeneous linear forms and linear terms.
Signed pairs of ReLUs implement the linear terms and the absolute values.
In particular the map is positively homogeneous and the scalar function $B$ is globally Lipschitz, as a finite linear combination of Lipschitz functions.
For a row $w$ the function $x\mapsto\relu(w\cdot x)$ has Lipschitz constant $|w|$, by Cauchy--Schwarz since scalar ReLU cannot increase distances.
Moreover, the number of units and the encoding length are polynomial in the size of the quantified formula.
Indeed each clause contributes one hidden unit, each variable uses a constant number of other units, and repeated literals give coefficients of magnitude at most one plus the clause length.

\emph{Solving the first outputs.}
Write $(Y,Z,v)\in\R^{2n}\times\R^k\times\R$ for the target.
A fiber of the first outputs here consists of all inputs giving $A=Y$ and $U=Z$.
For $p>0$ the four ReLUs in $S$ turn on in order at $-p,-p/2,p/2,p$.
Starting with $a+p$, the first subtracts $2(a+p)$, leaving $-a-p$.
The next adds $2a+p$, the third subtracts $2a-p$ and the last adds $2a-2p$.
The consecutive formulas are therefore $a+p$, $-a-p$, $a$, $p-a$ and $a-p$.
Thus $S(a,p)=0$ has roots $-p,0,p$.

Still with $p>0$, fix $Z_i\ne0$ and solve $S(a,p)=Z_i$ across the five consecutive intervals $(-\infty,-p]$, $[-p,-p/2]$, $[-p/2,p/2]$, $[p/2,p]$, and $[p,\infty)$ using their formulas $a+p$, $-a-p$, $a$, $p-a$, and $a-p$.
When $Z_i>0$, the first two pieces stay nonpositive and only the last three can reach $Z_i$: $a-p=Z_i$ gives $a=Z_i+p\in(p,\infty)$ always, while $a=Z_i$ and $p-a=Z_i$ lie in $[-p/2,p/2]$ and $[p/2,p]$ precisely when $Z_i\le p/2$.
Symmetrically, when $Z_i<0$, only the first three pieces can reach $Z_i$: $a+p=Z_i$ gives $a=Z_i-p\in(-\infty,-p)$ always, while $-a-p=Z_i$ and $a=Z_i$ lie in $[-p,-p/2]$ and $[-p/2,p/2]$ precisely when $-Z_i\le p/2$.
Combining both signs, the outer root is $Z_i+\operatorname{sgn}(Z_i)p$, and the other possible roots, when $|Z_i|\le p/2$, are $Z_i$ and $\operatorname{sgn}(Z_i)p-Z_i$.
At $p=2|Z_i|$ these last two roots coincide.
For $p>2|Z_i|$ all three roots are distinct.
As $p$ tends to infinity, dividing the roots by $p$ gives two ratios tending to $\operatorname{sgn}(Z_i)$ and one tending to zero.
For every $p>0$ each root is within $|Z_i|$ of $0$ or $\operatorname{sgn}(Z_i)p$.

The root $u_i=Z_i$ illustrates why $B$ needs the penalty.
As $p$ grows, $u_i/p$ tends to zero even though $u_i$ retains the target sign.
For either literal on this variable, the contribution divided by $p$ then tends to $1/2$.
Thus even a literal that is false under the sign assignment can reduce the term for a false clause.

For $p<0$ the ReLUs turn on in reverse order at $p,p/2,-p/2,-p$.
The slope starts at $1$ and changes by $2,-2,2,-2$ at these points, giving slopes $1,3,1,3,1$.
Hence $S(\cdot,p)$ is an increasing bijection with lower slope at least one.
At $p=0$ we have $S(a,0)=a$.
For fixed $Z_i$, the unique solution of $S(a,p)=Z_i$ varies continuously with $p\le0$.
Indeed, if $S(a,p)=Z_i=S(a',p')$ with $p,p'\le0$, then $S(\cdot,p')$ has slope at least $1$ on every piece (slopes $1$ or $3$ for $p'<0$, and slope $1$ for $p'=0$), so $|a-a'|\le|S(a,p')-S(a',p')|=|S(a,p')-S(a,p)|$, which tends to $0$ as $p'\to p$ by continuity of $S$.
For each nonzero target this solution joins the outer root continuously at scale zero.

\emph{The last output at unit scale.}
The values of $B$ at unit scale will give the eventual slopes of the last output along the curves we construct for true formulas.
For signs $\varepsilon\in\{-1,1\}^{2n}$ and $\xi\in\{-1,1\}^k$, evaluate $B$ at $(1,\varepsilon,\xi)$.
The final sum in $B$ vanishes since each universal coordinate has absolute value one.
A variable is true for $q_\ell=+1$ and false for $q_\ell=-1$, so its literal $\ell$ is true exactly when $s_\ell q_\ell=1$.
By the clause calculation above, each false clause contributes one and each true clause contributes zero.
Thus $B(1,\varepsilon,\xi)$ equals the number of false clauses minus $1/2$.

\emph{True formulas.}
It suffices to reach targets $(Y,Z,v)$ such that all entries of $Z$ are nonzero, because these targets are dense and the image is closed by \Cref{lem:smalltargets}.
Put $T=\max_j(-Y_j)$ and $\xi=\operatorname{sgn}(Z)$ coordinatewise.
For $p\ge T$ and a fixed sign vector $\varepsilon$, choose $\eta_j=\varepsilon_j(p+Y_j)$; since $p\ge T\ge -Y_j$, we have $p+Y_j\ge0$, so $|\eta_j|=p+Y_j$ and $A_j=|\eta_j|-p=Y_j$.
For $p\le0$ take the unique solution $u_i$ of $S(u_i,p)=Z_i$ for each $i$.
For $p>0$ use the outer root $u_i=Z_i+\xi_i p$.
The two choices agree in the limit at zero, so we obtain a continuous curve in the fiber $A=Y$, $U=Z$.
Write $\varepsilon\circ Y$ for coordinatewise multiplication.
For large positive $p$ the curve has the form $p(1,\varepsilon,\xi)+(0,\varepsilon\circ Y,Z)$.
Homogeneity and the Lipschitz bound give
\[
B\left(p(1,\varepsilon,\xi)+(0,\varepsilon\circ Y,Z)\right)
=pB(1,\varepsilon,\xi)+O(1).
\]
Here the error is bounded by the Lipschitz constant of $B$ times $|(0,\varepsilon\circ Y,Z)|$, independently of $p$.
In fact each hidden preactivation is affine in $p$ on this ray and hence eventually has fixed sign.
The last output is therefore eventually affine, with slope $B(1,\varepsilon,\xi)$.

Choose $\varepsilon$ satisfying $\phi'$ at $\xi$.
Flip the sign at an index $j$ at which $T=-Y_j$ to obtain $\varepsilon'$.
The two curves meet at $p=T$, where $\eta_j=0$.
The first curve has eventual slope $-1/2$ in the last output because all clauses are true.
The flip falsifies an equality clause, so the corresponding slope on the second curve is at least $1/2$.
Thus the last outputs tend to $-\infty$ and $+\infty$, respectively.
Take one point on each curve far enough out that the last outputs straddle $v$.
Following the first curve back to the meeting point and then the second to its chosen point gives a continuous path.
The intermediate value theorem supplies the last output $v$ on this path.

For example, take $\phi(x,y)=x\vee y$ and the first outputs $Y=(0,0)$ and $Z=1$.
For $p\ge0$ choose $u=p+1$, so $S(u,p)=1$, and compare $\eta=(p,p)$ with $\eta=(p,-p)$.
On both curves the clause $x\vee y$ and the penalty term contribute zero to $B$.
On the first curve both equality clauses also contribute zero.
On the second, $\neg y\vee y'$ contributes $p$ since both literal contributions vanish, while the other equality clause contributes zero.
The last outputs are therefore $-p/2$ and $p/2$.
The two inputs agree at $p=0$, and the two half-lines of last outputs together cover $\R$.

\emph{False formulas.}
Take a universal assignment $\xi^*$ with no satisfying completion and fix $Y=0$, $Z=\xi^*$ in sign notation.
On this fiber $|\eta_j|=p$, so $p\ge0$; when $p>0$, writing $\varepsilon_j=\eta_j/p\in\{-1,1\}$ gives $\eta=p\varepsilon$.
When $p>0$, replace each $u_i$ by a value $0$ or $\xi_i^*p$ at distance at most one, leaving the other coordinates fixed.
This displacement has Euclidean norm at most $\sqrt{k}$.
If no replacement coordinate is zero, then the replacement input is $p(1,\varepsilon,\xi^*)$; because $\xi^*$ has no satisfying completion in $\phi$ (hence none in $\phi'$), at least one clause of $\phi'$ is false under $(\varepsilon,\xi^*)$, so homogeneity and the unit-scale formula give $B(p(1,\varepsilon,\xi^*))=pB(1,\varepsilon,\xi^*)\ge p/2$.
A zero replacement coordinate contributes $p$ to the penalty by the formula $\max(0,p-2|u_i|)$ above.
All penalty terms for $p\ge0$ and all clause terms are nonnegative, so again $B\ge p/2$.

At $p=0$, we have $u=Z=\xi^*$, so replacing $u$ by zero moves the input by $\sqrt{k}$ and gives $B=0=p/2$.
The outer root formula allows arbitrarily large $p$ on this fiber, so we need a lower bound independent of the scale.
Since the displacement is at most $\sqrt{k}$, the Lipschitz bound gives a uniform lower bound on $B$ over this entire fiber.
A target with the same $Y,Z$ and sufficiently negative last component is therefore missed.

\emph{Properness and degree.}
If all outputs vanish then $p\ge0$.
For $p=0$, the equations $A=0$ and $U=0$ force $\eta=u=0$.
For $p>0$, the possible $u_i$ are $-p,0,p$.
If some is zero, the penalty makes $B\ge p/2$.
Otherwise $B$ is $p$ times an integer minus $p/2$, which is nonzero.
Thus the origin is the only zero.
On the unit sphere the continuous output norm has a positive minimum, and homogeneity implies properness.
Take the direct product with \Cref{ex:shallowdegreezero}.
The product is computed by concatenating the hidden units of the two factors, keeps all biases zero, is proper, and is surjective exactly when the first factor is.
Its reflection symmetry in the last input of the planar factor gives degree zero by \Cref{prop:degfacts}.
\end{proof}

\subsection{Comparing Two Output Sets}\label{sec:outind}

Wurm \cite[Problem~7.5]{Wurm26} asks whether every output on either of two input sets has a match within a given tolerance on the other set.
The two inputs need not be close.
We show that this comparison can encode surjectivity even when the sets are coordinate subspaces.

\begin{definition}[{Output indistinguishability \cite[Section~2 and Problem~7.5]{Wurm26}}]\label[definition]{def:outind}
For a real output vector $z$, write $\|z\|_1=\sum_j|z_j|$ and use the maximum norm of \Cref{def:basic} for $\|z\|_\infty$.
Fix $p\in\{1,\infty\}$.
In this subsection a ReLU network $\Phi$ as in \Cref{def:network} also applies a ReLU at each output node, computing $G=\relu\circ f_\Phi\colon\R^{n_0}\to\R^{n_L}$.
More generally, a rational network with activations from a fixed finite family applies one activation from that family at each hidden and output node to compute $G\colon\R^{n_0}\to\R^{n_L}$.
Given such a network $\Phi$, input polyhedra $A_1,A_2\subseteq\R^{n_0}$ specified by explicit lists of weak linear inequalities with rational data, and a rational tolerance $\delta\ge0$, \emph{output indistinguishability} asks whether the following holds for each $i\in\{1,2\}$.
\[
\forall x\in A_i\,\exists x'\in A_{3-i}\,
\|G(x)-G(x')\|_p\le\delta.
\]
\end{definition}

Wurm's $\Pi_2^{\mathsf P}$ upper bound for output indistinguishability holds not only for ReLU networks, but for a broader family of piecewise-linear activations.

\begin{proposition}[{Output comparison \cite[Proposition~7.6]{Wurm26}}]\label[proposition]{prop:outindupper}
For either norm in \Cref{def:outind}, output indistinguishability belongs to $\Pi_2^{\mathsf P}$ for rational networks with activations from a fixed finite family whose graphs are Boolean combinations of rational linear comparisons.
\end{proposition}

For ReLU, even coordinate subspaces suffice for a matching lower bound.

\begin{corollary}[Formal version of \Cref{icor:outind}]\label[corollary]{cor:outind}
For each $p\in\{1,\infty\}$, output indistinguishability for rational ReLU networks is $\Pi_2^{\mathsf P}$-complete.
Hardness holds for every fixed rational $\delta\ge0$, even for bias-free ReLU networks with one hidden layer from $\R^{2d}$ to $\R^{2d}$, with $d$ part of the input, and with the two subspaces
\[
A_1=\R^d\times\{0\},\qquad A_2=\{0\}\times\R^d.
\]
\end{corollary}

\begin{proof}
For membership, apply \Cref{prop:outindupper} with ReLU as the only activation.
Its graph is the union of the two rays described in \Cref{sec:smalltargets}.
For hardness, take a bias-free instance $f\colon\R^d\to\R^d$ of \Cref{thm:surj} with one hidden layer and a linear readout.
Encode a vector $z$ by $\mathcal E(z)=(\relu(z),\relu(-z))$.
Subtracting the second block from the first recovers $z$, so $\mathcal E$ is injective.

On inputs $(u,v)$ use the network
\[
G(u,v)=\mathcal E(u+f(v)).
\]
Its hidden layer computes the hidden units of $f$ on $v$ and the $2d$ signed channels of $u$.
The output nodes form $u+f(v)$ and its negative before applying ReLU.
All biases vanish and the construction takes polynomial time.
Since $f(0)=0$, the two output sets are $\mathcal E(\R^d)$ and $\mathcal E(f(\R^d))$, respectively.
If $f$ is onto, these sets coincide, so exact matching works in both directions.

Otherwise take $z\notin f(\R^d)$.
By injectivity, $\mathcal E(z)\notin G(A_2)$.
The set $G(A_2)$ is the image of $v\mapsto G(0,v)$, which is an ordinary ReLU network map after appending an identity readout.
It is closed in either norm by \Cref{lem:smalltargets}, since for every $w\in\R^{2d}$ we have $\|w\|_\infty=\max_j|w_j|=\sqrt{\max_j w_j^2}\le\sqrt{\sum_j w_j^2}=|w|\le\sum_j|w_j|=\|w\|_1\le 2d\|w\|_\infty$, and $\|w^{(k)}-w\|_\infty\to0$ holds precisely when every coordinate $w_j^{(k)}\to w_j$, so convergence in $\|\cdot\|_1$, $|\cdot|$, or $\|\cdot\|_\infty$ is equivalent to coordinatewise convergence.
Thus some open ball of radius $\epsilon>0$ in the chosen norm around $\mathcal E(z)$ misses $G(A_2)$.
For every $t>0$ and $v\in\R^d$, positive homogeneity gives
\[
\|G(tz,0)-G(0,v)\|_p
=t\|\mathcal E(z)-G(0,v/t)\|_p\ge t\epsilon.
\]
Taking $t>\delta/\epsilon$ leaves an output on $A_1$ with no match on $A_2$.
\end{proof}

The reduction answers Wurm's completeness question \cite[Section~7.2]{Wurm26} for ReLU networks.
It uses unbounded input sets to turn any missed target into arbitrarily large separation.

\section{Residual Rank and Depth}\label{sec:rank}

We now turn from ordinary shallow networks to residual networks $f(x)=x+g(x)$ (\Cref{def:residual}), analyzing how the branch rank $r$ and hidden depth of $g$ govern the complexity of surjectivity.
By definition, the difference $f(x)-x=g(x)$ belongs, up to translation by the branch's output bias, to the image of the branch's final weight matrix, which has dimension $r$.
Since any preimage of a target $y$ satisfies $x=y-(f(x)-x)$, changing to coordinates whose last $r$ axes span that image fixes the first $d-r$ coordinates of $x$ from $y$, so only the last $r$ input coordinates can vary among preimages of a given target.

\begin{lemma}\label[lemma]{lem:quotient}
For a rational residual network of dimension $d$ and branch rank $r$, one can compute rational coordinates and an output translation in polynomial time in which its map is $(z,u)\mapsto(z,F_z(u))$, with $z\in\R^{d-r}$ and $u\in\R^r$.
The coordinates $z$, which we call the carried or quotient coordinates, label the fibers, and $F_z\colon\R^r\to\R^r$ acts within each fiber.
A target $(z,y)$ has a preimage exactly when $y$ belongs to $F_z(\R^r)$.
If $r=0$, then $F_z$ is the unique map from $\R^0$ to itself.
If $r>0$, fixing a rational $z$ gives a rational network of the same hidden depth for $F_z$, with polynomial bit cost in the network and in $z$.
\end{lemma}

\begin{proof}
Subtract the branch output bias by translating the output.
Choose a basis for the column space of the final branch matrix and extend it to a basis of $\R^d$.
In this basis the coordinates of a vector are the coefficients in its unique expansion.
Put those $r$ image vectors last in the coordinate system.
In these coordinates, the translated branch has zero first $d-r$ components.
Thus the translated map leaves $z$ unchanged and acts on the other coordinates by $F_z$.

Append the columns of $I$ to the final branch matrix and clear denominators by their product $D$: since each positive denominator $q$ uses at least $\log_2 q$ bits in the binary encoding of length $N$, we have $D<2^N$ (at most $N+1$ bits), and every scaled integer entry has magnitude at most $B=2^{2N}$, so $\log B=O(N)$.
Select independent columns by row elimination, scanning the original columns first and then the appended ones, pivoting whenever a column has a nonzero entry in the remaining rows and skipping it otherwise.
Because row operations preserve linear relations among columns, a column is skipped precisely when it lies in the span of the earlier pivot columns; thus the original pivot columns form a basis of the column space and the appended pivot columns extend it to a basis of $\R^d$.
Let $Q$ be the $d\times d$ integer basis matrix formed by these selected $D$-scaled pivot columns, with the $r$ image columns placed last.

A pivot step uses a nonzero entry to clear its column in the remaining rows by subtracting multiples of the pivot row.
A minor of order $j$ is the determinant of a square submatrix on $j$ rows and $j$ columns.
After $j\ge1$ pivots each remaining entry is a ratio of minors of orders $j+1$ and $j$ of the initial integer array, with rows and columns in pivot order.
Indeed, in the submatrix consisting of the pivot rows and columns and one further row and column, eliminating the pivot columns leaves the pivot determinant times that entry as the determinant of the submatrix.

An order-$s$ minor with integer entries of absolute value at most $B\ge1$ has absolute value at most $s!B^s$ by the determinant expansion.
Since $s\le d\le N$ and $s!\le s^s$, each minor has $O(s(\log(s+1)+N))$ bits.
By the cofactor formula, each entry of the inverse basis matrix $Q^{-1}$ is a signed $(d-1)$-minor of $Q$ divided by $\det Q$.
Each of these $d^2+1$ determinants is computed in polynomial time by the same forward pivot elimination (which yields $\pm$ the product of its diagonal pivots, keeping every intermediate entry a ratio of minors of $Q$ of polynomial bit length), so polynomially many rational operations compute $Q^{-1}$ with polynomial bit length.

At rank zero the translated map is the identity, so the remaining map on $\R^0$ is the unique map on that space.
For $r>0$, write $Q=[Q_1\mid Q_2]$ with the $r$ column-space basis vectors in $Q_2$; substituting $x=Q_1 z+Q_2 u$ for fixed rational $z$ turns the first affine layer of the translated branch into $(W_1 Q_2)u+(W_1 Q_1 z+b_1)$ (with $b_1$ replaced by $0$ when $L=1$, since the branch output bias was subtracted above), and multiplying the final branch output by the last $r$ rows of $Q^{-1}$ projects it onto the last $r$ coordinates.
Carry the $r$ coordinates of $u$ through the hidden layers as in \Cref{sec:network-model} and add them at the output.
With no hidden layers, add $u$ directly to the affine output.
These operations use polynomial time and polynomial bit length in the network and in $z$.
\end{proof}

The rank fixes the dimension of the search within each fiber, and depth can affect its cost.
When the fiber is a line, the polynomial-time test works at any depth.
Throughout the running-time statements, $\rho$ and $\rho'$ are positive integer-valued functions of the indicated integer parameters.

\begin{theorem}[Formal version of \Cref{ithm:surjrank}]\label{thm:surjrank}
Let $f=\mathrm{id}+g$ be a rational residual network in dimension $d$, and let $r$ be the rank of the final weight matrix of $g$.
\begin{enumerate}
\item If $r\le1$, surjectivity is decidable in polynomial time for every number of hidden layers.
\item For a fixed bound on $r$ and a fixed positive number of hidden layers, surjectivity is in $\coNP$.
With $d$ part of the input it is $\coNP$-complete at exact branch rank two for every fixed positive number of hidden layers, even for bias-free proper maps of degree zero.
For one hidden layer, on these promised instances, non-surjectivity is $\Wone$-hard in $d$.
A time $\rho(d)N^{o(d)}$ algorithm would decide Multicolored Clique with $k$ colors on $n$ vertices in time $\rho'(k)n^{o(k)}$ for computable $\rho'$ whenever $\rho$ is computable.
\item When the number of hidden layers is part of the input, surjectivity is $\Pi_2^{\mathsf P}$-complete at branch rank two in dimension three, even for bias-free proper maps of degree zero.
\end{enumerate}
\end{theorem}

We prove the algorithmic bounds in \Cref{sec:rank-one,sec:fixed-rank-upper} and summarize the rank-two hardness constructions in \Cref{sec:rank-two-hardness}.
The full hardness proofs are given in \Cref{app:rank}, which first constructs the variable-depth planar map and its rank-two lift and then proves the fixed-depth rank-two Clique reduction (whose overlap test also underlies the packed reduction in \Cref{app:packed-reduction}).

\subsection{The Rank-One Algorithm}\label{sec:rank-one}

To decide whether a line fiber covers the line, we need the slopes of its two tails.
Froese et al.\ \cite[proof of Theorem~3.6]{FroeseGHS26} test the two directions of the line after erasing the biases of a scalar network.
Their test uses the scalar bias-removal result of Froese, Grillo, and Skutella \cite[Lemma~14(b)]{FroeseGS25}.
To apply the test to all parallel fibers at once, we use the uniform bound from the proof of Proposition~2.3 of Hertrich et al.\ \cite{HertrichBDS23}.
Given a network $\Phi$, let $\Phi^0$ denote the same network with every bias set to zero, and write $f=f_\Phi$ and $f^0=f_{\Phi^0}$.

\begin{lemma}\label[lemma]{lem:recession}
Let $\Phi$ be a ReLU network.
\begin{itemize}
\item The map $f^0$ is positively homogeneous: $f^0(tx)=tf^0(x)$ for all $x$ and all $t\ge0$.
\item There is a constant $B$ with $\lvert f(x)-f^0(x)\rvert\le B$ for all $x$.
\item For every $u$ there are $T_u\ge0$ and a vector $c_u$ with $f(tu)=tf^0(u)+c_u$ for all $t\ge T_u$.
\end{itemize}
\end{lemma}

\begin{proof}
For $L=1$ all three claims follow from $f(x)=W_1x+b_1$ and $f^0(x)=W_1x$.
Assume henceforth that $L\ge2$.
The first item holds because each map $y\mapsto\relu(W_iy)$ and the map $y\mapsto W_Ly$ is positively homogeneous, and compositions of positively homogeneous maps are positively homogeneous.

For the second item, let $y_i$ and $y_i^0$ be the activation vectors at hidden layer $i$ of $\Phi$ and $\Phi^0$ at the same input $x$.
Write $\lVert\cdot\rVert$ for the operator norm induced by the Euclidean norm.
Here $\lVert W\rVert$ is the maximum of $|Wv|$ over unit vectors $v$, so scaling gives $|Wv|\le\lVert W\rVert\,|v|$ for all $v$.
Applying ReLU to two scalars cannot increase their distance, since it only moves negative arguments to zero.
Squaring these inequalities and summing over the coordinates gives $|\relu(u)-\relu(v)|\le|u-v|$.

Apply this bound at each hidden layer and use the triangle inequality to separate the bias.
This gives
\[
\lvert y_1-y_1^0\rvert\le\lvert(W_1x+b_1)-W_1x\rvert=\lvert b_1\rvert,\qquad\lvert y_{i+1}-y_{i+1}^0\rvert\le\lVert W_{i+1}\rVert\lvert y_i-y_i^0\rvert+\lvert b_{i+1}\rvert
\]
for $i\in[L-2]$, and $\lvert f(x)-f^0(x)\rvert\le\lVert W_L\rVert\lvert y_{L-1}-y_{L-1}^0\rvert+\lvert b_L\rvert$.
By induction, each difference is bounded by a constant that does not depend on $x$.

For the third item, fix $u$ and consider $t\mapsto f(tu)$ for $t\ge0$.
We show by induction on $i$ that every preactivation of layer $i$ is a continuous piecewise affine function of $t$ with finitely many pieces.
For $i=1$ the preactivations are affine in $t$.
If a preactivation $p(t)$ is continuous and piecewise affine with finitely many pieces, then $\relu(p(t))$ has the same property.
Indeed, on each piece $p$ is affine, so it is either identically zero or changes sign at most once.
Thus $\relu(p)$ is affine on each of at most two subintervals of that piece.
Sums and scalar multiples preserve the property.

Hence $t\mapsto f(tu)$ is continuous and piecewise affine with finitely many pieces, and on its last piece $[T_u,\infty)$ it equals $t\alpha+c_u$ for some vectors $\alpha$, $c_u$.
The eventual affine formula gives $f(tu)/t\to\alpha$ as $t\to\infty$.
The first two items also give
\[
\frac{f(tu)}{t}=f^0(u)+\frac{f(tu)-f^0(tu)}{t}\to f^0(u).
\]
So $\alpha=f^0(u)$.
\end{proof}

We now apply \Cref{lem:recession} to compute the two tail slopes along every line fiber and prove item~1 of \Cref{thm:surjrank}.

\begin{proof}[Rank at most one in \Cref{thm:surjrank}]
Use the rational coordinates of \Cref{lem:quotient}, in which the map is $(z,u)\mapsto(z,F_z(u))$ with $u\in\R^r$.
For $r=0$ the original map is a translation, so the normalized map above is the identity and is always surjective.

For $r=1$, it is even simpler to work directly in the original input coordinates after subtracting the branch output bias as in \Cref{lem:quotient}: the translated branch has the form $ah$ for a fixed nonzero vector $a\in\Q^d$ and a scalar ReLU map $h$, so each fiber is a line parallel to $a$.
For any $x_0\in\R^d$, write the points of its line as $x_0+ta$ with $t\in\R$.
After the output translation, this point maps to $x_0+(t+h(x_0+ta))a$, so the scalar update is $t+h(x_0+ta)$.
It is continuous and piecewise affine with two affine tails.
Indeed, restricting the first preactivations to $x_0+ta$ gives affine functions of $t$.
The finite splitting argument of \Cref{lem:recession} applies on both half-lines, since it uses only this initial affinity.

By applying \Cref{lem:recession} to $h$ and using its Lipschitz continuity, the right and left slopes are respectively $1+h^0(a)$ and $1-h^0(-a)$, where $h^0$ erases all biases.
Indeed, $\left|h(x_0+ta)-h^0(ta)\right|$ is bounded independently of $t$: if $h$ has Lipschitz constant $L_h$ and erasing its biases changes its value by at most $B$, the triangle inequality gives $|h(x_0+ta)-h^0(ta)|\le|h(x_0+ta)-h(ta)|+|h(ta)-h^0(ta)|\le L_h|x_0|+B$.
Such an $L_h$ exists because each affine layer is Lipschitz with the operator norm of its matrix, and ReLU is $1$-Lipschitz.
Writing $t+h(x_0+ta)=s_+t+c_+$ on the right tail ($t\to+\infty$) and $t+h(x_0+ta)=s_-t+c_-$ on the left tail ($t\to-\infty$), dividing by $t$ and using $h^0(ta)=t h^0(a)$ for $t>0$ and $h^0(ta)=(-t)h^0(-a)$ for $t<0$ gives $s_+=1+h^0(a)$ and $s_-=1-h^0(-a)$.
Both slopes are independent of $x_0$.
A continuous piecewise affine function of one variable is onto precisely when the slopes of its two tails have the same nonzero sign, because its image is an interval and the compact middle contributes no infinite endpoints.

To check the bit cost, take $a$ to be a nonzero column of the final branch matrix.
The other columns are rational multiples of $a$, with multipliers obtained by dividing entries in a row where $a$ is nonzero.
These multipliers give the readout of $h$.
Let $M$ be the combined encoding length of $a$ and this scalar network, which is polynomial in $N$.
Through each layer, every denominator in reduced form divides the product of the input denominators and all parameter denominators up to that layer.
Indeed each affine sum uses the preceding common denominator and the denominators in its own row, and a ReLU either preserves the result or returns zero.

This product has at most $M+1$ bits.
At the input layer every coordinate of $\pm a$ satisfies $|a_j|\le 2^M$, and applying $\relu$ never increases coordinate magnitudes since $0\le\relu(t)\le|t|$; each affine layer multiplies the maximum of one and the absolute coordinate values by at most $(M+1)2^M$, because each row has at most $M$ entries of magnitude at most $2^M$ plus a bias of magnitude at most $2^M$.
There are at most $M$ layers, so after all layers the rational coordinate values have magnitude at most $2^M((M+1)2^M)^M$; multiplying by the denominator bound $2^{M+1}$ gives integer numerators of magnitude at most $2^{2M+1}((M+1)2^M)^M$, which has polynomial bit length.
Thus we can evaluate both slopes exactly in polynomial time.
\end{proof}

\subsection{Upper Bounds at Fixed Rank and Depth}\label{sec:fixed-rank-upper}

A rational target fixes the carried coordinates of its fiber.
At fixed rank and depth we can test whether the remaining coordinates reach the target by enumerating the open cells of successive hyperplane arrangements (\Cref{def:arrangement}).
\begin{lemma}\label[lemma]{lem:enumeration}
For integers $a,m\ge0$ and $m$ rational affine hyperplanes of $\R^a$ there are at most $\sum_{j=0}^a\binom{m}{j}\le(m+1)^a$ open cells.
The cells, with their defining signs and one rational point each, can be listed using $O((m+1)^{a+1})$ rational linear programs of polynomial input size in the arrangement description.
\end{lemma}

\begin{proof}
Start with the whole space and the origin as its sample point.
Remove repeated hyperplanes, recording the sign of the proportionality factor so that the original signs can be restored (two nonconstant affine forms $v_1\cdot x+c_1$ and $v_2\cdot x+c_2$ with the same zero set $H$ must satisfy $(v_2,c_2)=\lambda(v_1,c_1)$ for some $\lambda\ne0$: picking $x_0=-(c_1/|v_1|^2)v_1\in H$, any $u$ perpendicular to $v_1$ has $x_0+u\in H$, so $v_2\cdot u=0$; setting $w=v_2-\frac{v_2\cdot v_1}{|v_1|^2}v_1$ gives $w\cdot v_1=0$, hence $v_2\cdot w=0$ and $|w|^2=v_2\cdot w-\frac{v_2\cdot v_1}{|v_1|^2}(v_1\cdot w)=0$, so $v_2=\lambda v_1$ with $\lambda\ne0$, and evaluating at $x_0$ gives $c_2=\lambda c_1$).
When adding one hyperplane, an open cell is split precisely when it meets the new hyperplane.
Each split gives a distinct cell of the preceding arrangement restricted to that hyperplane, after discarding empty restrictions and duplicates.
In fact the intersection of a split cell with the new hyperplane is the nonempty region there with its old strict signs.
Two such intersections cannot coincide because their old signs differ.

Thus for $m,a\ge1$ the old cells and the extra cells from splits contribute at most
\[
\sum_{j=0}^a\binom{m-1}{j}+\sum_{j=0}^{a-1}\binom{m-1}{j}
=\sum_{j=0}^a\binom{m}{j}
\]
by induction and Pascal's identity, with a binomial coefficient zero if its lower index exceeds its upper index.
The base cases $m=0$ and $a=0$ each have one cell.
For $a\ge1$, the sum also counts subsets of size at most $a$ of $[m]$.
Each is encoded by its sorted list padded by zero to length $a$, proving the stated simpler upper bound.

To implement this enumeration, maintain the feasible sign lists as rows are added.
For each old list test both extensions by maximizing a common margin $\epsilon$ in $[0,1]$ over its signed affine inequalities.
Discard an infeasible program or one with maximum zero.
A positive maximum is equivalent to feasibility of the strict signs, since a point satisfying finitely many strict inequalities has a positive common margin.
An optimizer supplies a rational sample point.
Each program uses the given coefficients up to signs and the extra margin bounds, so \Cref{prop:lp} gives polynomial time per call.
Each step uses at most two programs per current cell.
With at most $(m+1)^a$ current cells and $m$ steps, the total is at most $2m(m+1)^a$.
\end{proof}

We now combine \Cref{lem:enumeration} with the short missed-target bound of \Cref{lem:smalltargets} to prove both membership assertions of \Cref{thm:surjrank}: $\coNP$ membership at fixed branch rank and fixed positive hidden depth (item~2), and $\Pi_2^{\mathsf P}$ membership at variable depth (item~3).

\begin{proof}[Membership bounds in \Cref{thm:surjrank}]
Use the fiber coordinates $(z,u)$ of \Cref{lem:quotient}, where $u\in\R^r$.
The case $r=0$ is a translation and always surjective; for fixed $r>0$, a given rational target fixes $z$.
With a fixed number of hidden layers, the network on the $r$ remaining variables then has a polynomially enumerable list of affine pieces.
On each current piece $P$, the nonconstant preactivations of the next layer of $F_z$ define an arrangement of at most $N$ hyperplanes in $\R^r$: the $2r$ carried signed units $\relu(\pm u_j)$ from \Cref{lem:quotient} share only $r$ hyperplanes $u_j=0$, and the $n_i$ units of $g$ plus $r\le d$ satisfy $n_i+r\le N$ because $b_i$ ($n_i$ entries) and $b_L$ ($d$ entries) are disjoint parameters in the dense encoding of \Cref{def:network}.
Each child piece is a nonempty intersection $P\cap C$ for an open cell $C$ of this new arrangement, so \Cref{lem:enumeration} bounds the number of child pieces of $P$ by $(N+1)^r=N^{O(r)}$.
Use the incremental sign enumeration of that lemma, imposing the same margin on the strict inequalities of the current piece and on the new signed inequalities.
Constant preactivations do not cut the piece.

At each layer the new coefficients are sums of at most polynomially many products of earlier coefficients with network entries.
Putting each sum over the product of its summands' denominators gives a polynomial bit bound at the next layer.
A fixed number of such steps keeps both the bit lengths and the product of the cell counts polynomial in the combined input length.

At each refinement, deleting the finitely many new hyperplanes leaves a dense subset of the open parent piece.
The union of the child closures is closed because there are finitely many children, so it contains the parent closure.
For each nonempty open piece its closure is given by replacing strict inequalities by weak ones.
Indeed, the weak system is closed, and the segment from any weak solution toward a strict sample satisfies all the strict inequalities as soon as it leaves the weak solution.
Thus the closures of the final pieces cover the fiber, and continuity extends each piece's affine formula to its closure.
Impose the target equation and solve a rational linear program on each closure; this decides in polynomial time whether a specified rational target lies in the image.

To pass from this single-target test to global surjectivity, \Cref{lem:smalltargets} gives a polynomial-bit missed rational target whenever the image is incomplete.
To apply the lemma, express the residual map as an ordinary network.
With a hidden layer we carry the identity through the branch using positive and negative parts.
With no hidden layers the map is already affine, with weight matrix $I+W_1$ and bias $b_1$.
At fixed depth and rank the preceding test verifies that a proposed target is missed, giving an $\NP$ certificate for non-surjectivity.
The conversion itself needs no depth bound, so the lemma also gives $\Pi_2^{\mathsf P}$ membership at arbitrary depth.
\end{proof}

\subsection{Hardness at Rank Two}\label{sec:rank-two-hardness}

Having established the algorithmic upper bounds of \Cref{thm:surjrank}, we now outline the two rank-two hardness constructions whose full proofs appear in \Cref{app:rank}.
We begin with item~3 (variable depth), which we derive from a surjectivity problem for ordinary square networks in the plane.

\begin{proposition}[Formal version of \Cref{iprop:deepd2}]\label[proposition]{thm:deepd2}
For every fixed dimension $d\ge2$, square rational ReLU network surjectivity with the number of hidden layers as part of the input is $\Pi_2^{\mathsf P}$-complete.
For each such $d$ there is a surjection $E_d\colon\R^d\to\R^d$ such that hardness persists when the input network computes a proper map of degree zero and setting all its biases to zero gives $E_d$.
\end{proposition}

For ordinary networks, the planar ($d=2$) case of \Cref{thm:deepd2} extends to every fixed dimension $d>2$ by carrying the remaining coordinates unchanged.
The planar reduction encodes universal and existential Boolean strings in the two coordinates via successive folds of $[0,1]$, producing a score for each pair.
A final piecewise-affine fold turns the condition that the maximum score over the second coordinate reaches height one at every first coordinate into global surjectivity.
\Cref{app:deep-planar} constructs the fold and identifies the common bias-erased map $E_2$ of the networks produced by the planar reduction.

Because the planar network from \Cref{thm:deepd2} uses biases, proving the bias-free rank-two residual assertion in item~3 of \Cref{thm:surjrank} requires eliminating those biases without increasing the branch rank above two.
To do this, \Cref{app:deep-rank-two} adjoins a third scale coordinate $t$ carried unchanged to the output and multiplies every bias of the planar network by $\sigma(t)$.
For fixed positive values of $t$, the lifted map's planar outputs are rescaled copies of the planar network from \Cref{thm:deepd2}.
For nonpositive values of $t$, all bias terms vanish and its planar outputs are given by the same bias-erased planar surjection $E_2$ for every instance (\Cref{ex:deg0surj}).
Because $E_2$ already covers every nonpositive slice, the lifted map is surjective if and only if the planar network is surjective.
Because the scale coordinate is carried unchanged, the residual branch modifies only the two planar coordinates (giving branch rank at most two); \Cref{app:deep-rank-two} verifies that the branch has exact rank two and that the lifted map is proper of degree zero.

We next outline the fixed-depth Clique reduction in \Cref{app:residual-classification}, which proves item~2 of \Cref{thm:surjrank} ($\coNP$-hardness at exact branch rank two for every fixed positive number of hidden layers, together with $\Wone$-hardness in $d$ and the Multicolored Clique running-time transfer for one hidden layer, all for bias-free proper maps of degree zero).
Writing $(p,q)$ for the planar inputs of \Cref{ex:shallowdegreezero} (whose first output is $|p|-|q|$), the reduction adds carried coordinates for vertex labels and a scale coordinate $t$ to that planar map.
On each positive slice $t>0$ (which rescales the unit-scale slice $t=1$), it keeps the first planar output $|p|-|q|$ and adds a bounded graph-testing perturbation (depending only on $p$ and the carried coordinates) to a positive constant multiple of the second planar output; on nonpositive slices $t\le0$, a symmetry construction removes all biases while keeping every slice surjective.

Because the second planar output depends on $q$ only through $|q|$, at unit scale and any positive first planar target $Y$, the level set $|p|-|q|=Y$ reduces to two rays ($p\le -Y$ and $p\ge Y$) whose final outputs sweep two intervals extending to $-\infty$ and $+\infty$, respectively.
If the graph has no multicolored clique, the perturbation forces these two intervals to overlap for every choice of carried coordinates and every positive first planar target $Y$, while nonpositive values of $Y$ always cover the line.
With a clique, its vertex labels open a gap between the two intervals when $t=1$ and $Y=1$.
\Cref{app:residual-classification} also verifies exact branch rank two, degree zero, and padding to arbitrary fixed positive hidden depth.
This fixed-depth reduction is the starting point for the running-time transfer in the next section, where \Cref{thm:surjrankpacked} extends it to higher rank by packing several vertex labels into one coordinate.

\section{Rank and Dimension in Shallow Networks}\label{sec:ranktime}

For residual networks with one hidden layer in the branch, we first bound the running time in terms of the branch rank $r$ and the dimension $d$.
We then relate the exponent in this bound to the number $k$ of colors in Multicolored Clique by a reduction with $rd=\Theta(k)$.

\subsection{The Shallow Surjectivity Algorithm}\label{sec:shallow-algorithm}

In the coordinates $(z,u)$ of \Cref{lem:quotient}, the hyperplanes in each fiber where hidden preactivations vanish have fixed normals and offsets affine in $z$.
For fixed normals, Fu et al.~\cite[Theorem~1.4]{FuLTW24} partition the space of offsets into relatively open faces on which the sign patterns are constant.
Here we partition the space of carried coordinates $z$ by tracking vertices of fiber cells.
At positive rank the algorithm enumerates the fiber cells once per open cell of this partition.
Closedness of the image will let us omit the boundary hyperplanes.

\begin{theorem}[Formal version of \Cref{ithm:surjranktime}]\label{thm:surjranktime}
Let $f$ be a rational residual network with one hidden layer in its branch, dimension $d$, branch rank $r$, and encoding length $N$.
Surjectivity is decidable in time $N^{O((r+1)d)}$.
\end{theorem}

\begin{proof}[Proof of \Cref{thm:surjranktime}]
At rank zero the network is a translation and hence surjective.
For $r>0$, use the coordinates $(z,u)$ of \Cref{lem:quotient}, with $z\in\R^{d-r}$ and $u\in\R^r$.
The hidden affine forms restricted to a fiber have the same normals in $u$ for all $z$, while their offsets are affine in $z$.
Add the $r$ coordinate hyperplanes of the $u$-space to ensure that the closure of each open fiber cell has a vertex.
For each set $T$ indexing $r$ hyperplanes with linearly independent fiber normals, the matrix $N_T$ of those row normals satisfies $\det(N_T)=\det(N_T^\top)\ne0$ and is therefore invertible, so they meet at a unique point $u_T(z)$ on the fiber.
This point is affine in $z$ because the normals are fixed and the offsets are affine in $z$.
Evaluate every hidden or coordinate form at each $u_T(z)$.
These evaluations are affine functions of the quotient coordinates $z$.
Because the single hidden layer has $n_1\le N$ forms plus $r$ coordinate forms, there are at most $\binom{n_1+r}{r}\le (N+r)^r$ choices of $T$ and at most $N+r$ forms evaluated per choice, so their nonconstant zero sets give at most $(N+r)^{r+1}$ hyperplanes in the quotient space, which we call the quotient walls.

We show that the list of open fiber cells, described by their signs, is constant within each open quotient cell.
Fix two points $z_0,z_1$ in the same open quotient cell.
Choose an open cell of the fiber at $z_0$ using all rows with nonzero fiber normal, including the coordinate hyperplanes.
The coordinate rows require each coordinate to stay nonnegative or to stay nonpositive throughout the closure.
The set defined by these coordinate conditions is a closed orthant.
It contains no line, since along a line in a nonzero direction some coordinate takes both signs.

To find a vertex, start at any point of the closure.
If the tight row normals do not span $\R^r$, move in a nonzero direction perpendicular to all of them.
All currently tight rows stay tight.
If no other row became tight in either direction, the entire line would remain in the closure, contradicting its containment in this orthant.
In a direction with a finite bound, move to the first such bound among the finitely many rows.
Its normal has nonzero dot product with the chosen direction, so the rank of the tight normals increases.
Within $r$ such steps the tight rows determine a unique point $p$.

Choose $r$ independent rows among them and denote their index set by $T$.
Then $p=u_T(z_0)$ is a vertex of the closure (if $p=(a+b)/2$ for points $a,b$ in the closure, each tight row of $T$ has the same weak sign at $a$ and $b$ and averages to zero, so both $a$ and $b$ satisfy all $r$ independent equations of $T$, forcing $a=b=p$), and the corresponding intersection on the second fiber is $p'=u_T(z_1)$.
For every form $\ell_j$, the affine function $z\mapsto \ell_j(z,u_T(z))$ is identically zero, a nonzero constant (hence having the same strict sign at $z_0$ and $z_1$), or nonconstant (whose zero set is a quotient wall); since $z_0$ and $z_1$ lie in the same open quotient cell (avoiding every quotient wall), $\ell_j(z_0,u_T(z_0))=0$ forces the function to vanish identically on the cell, and otherwise it keeps the same strict sign at $z_0$ and $z_1$.
Thus the sign of every row at $p'$ agrees with its sign at $p$, including zero.

Take an interior point $q$ of the chosen cell and put $v=q-p$.
For each row tight at $p$, moving along $v$ gives the strict sign at $q$.
Its normal is the same on the other fiber, so $p'+\epsilon v$ has that sign for every $\epsilon>0$.
For each row that was strict at $p$, its value at $p'$ already has the required sign and keeps it for all sufficiently small $\epsilon>0$.
There are finitely many rows, so one positive $\epsilon$ works for all of them.
The original sign pattern is therefore realized on the fiber at $z_1$.
Interchanging $z_0$ and $z_1$ proves equality of the two lists.

The signs of the coordinate rows and the hidden rows with nonzero fiber normal identify the open fiber cell.
To determine the network's affine formula there, take the activation bits from the hidden rows and add the bits for hidden units with zero fiber normal.
For each such unit the preactivation on the fiber equals its offset.
The $r$ coordinate hyperplanes have independent normals and meet at $u=0$.
We evaluated every hidden form at this intersection when constructing the quotient walls.
Thus each offset in question has constant sign on the open quotient cell.
A unit that vanishes identically can be assigned bit zero.

At a rational sample of the quotient cell, enumerate the open fiber cells by \Cref{lem:enumeration}.
That lemma gives at most $(N+r+1)^r$ cells, and polynomial work per linear program.
Their closures cover the fiber, since the interiors contain the dense complement of the fiber hyperplanes and the union of the closures is closed.

Let $S$ denote an open fiber cell identified by its sign list.
Across the quotient cell the region may vary, but the activation bits stay fixed.
They give the affine formula $F_z(u)=A_Su+b_S(z)$, with a constant matrix $A_S\in\Q^{r\times r}$ and an affine function $b_S\colon\R^{d-r}\to\R^r$.
By continuity, this formula holds on the closure of $S$ in each fiber.
For a target $(z,y)$ with $y\in\R^r$, consider first the case in which $A_S$ is invertible.
Substitute $u=A_S^{-1}(y-b_S(z))$ in each weak defining inequality $n\cdot u+c(z)\ge0$ (or $\le0$) of the closure of $S$, including the coordinate inequalities; this gives $(n^\top A_S^{-1})y - n^\top A_S^{-1}b_S(z) + c(z)\ge0$ (or $\le0$).
The resulting affine inequalities in $(z,y)$ describe exactly the targets reached by that piece over the quotient cell.
Because every defining row of $S$ has a nonzero fiber normal $n$ and $A_S$ is invertible, the $y$-coefficient row $n^\top A_S^{-1}$ is nonzero, so each substituted inequality is nonconstant in $y$.

If $A_S$ is singular, its rows are linearly dependent.
Indeed, interchanging rows and columns gives the transpose, which has the same determinant.
Solving for a nontrivial dependence by rational elimination gives a nonzero column $\ell\in\Q^r$ of coefficients.
Writing $\ell^\top$ for the corresponding row, we have $\ell^\top A_S=0$.
Every target reached from this piece satisfies $\ell^\top (y-b_S(z))=0$, which defines a proper affine hyperplane since $\ell\ne0$.

Form the target arrangement from the quotient walls, the zero hyperplanes of all nonconstant inequalities obtained from cells with invertible $A_S$, and the hyperplane just chosen for each cell with singular $A_S$.
For this quotient cell there are at most $(N+r)^{r+1}$ quotient walls and at most $N+r$ further rows for each of at most $(N+r+1)^r$ fiber cells.
Thus its target arrangement has $(N+r)^{O(r+1)}$ hyperplanes.
On each open target cell that projects into the chosen quotient cell, every substituted inequality has a fixed sign.
Each invertible piece therefore covers the whole cell or none of it, and each singular piece misses the cell because its image lies on one of the hyperplanes.
Test one sample per such cell using the affine substitutions.

The points omitted by the open cells lie on quotient walls or on one of the finitely many target hyperplanes used over the quotient cells.
A quotient wall is still a hyperplane in the full target space, with zero coefficients on $y$.
By the \hyperlink{hyperplane-density}{hyperplane argument} following \Cref{def:degree}, every open ball contains a smaller ball avoiding all these hyperplanes, so the tested cells together are dense.
The image of the network is closed by \Cref{lem:smalltargets} (since the ordinary-network conversion of \Cref{sec:network-model} followed by the invertible affine coordinate change of \Cref{lem:quotient} realizes $(z,u)\mapsto(z,F_z(u))$ as an ordinary rational ReLU network), so covering the tested cells is equivalent to surjectivity.

Construct the quotient walls by examining at most $(N+r)^r$ choices of rows and evaluating at most $N+r$ forms per choice.
If there are $B$ walls, listing the open quotient cells takes $O((B+1)^{d-r+1})$ linear programs by \Cref{lem:enumeration}.
Since $r\ge1$ and $B\le (N+r)^{r+1}$, this number is at most $(N+r)^{O((r+1)d)}$.
The number of quotient cells is at most $(N+r)^{O((r+1)(d-r))}$, with one cell when $d=r$.
The target arrangement has dimension $d$ and $(N+r)^{O(r+1)}$ rows.
Enumeration and testing within each quotient cell therefore take time $(N+r)^{O((r+1)d)}$.
This includes the cost of computing the sample points, as we verify below.
Multiplying by the number of quotient cells gives total time $(N+r)^{O((r+1)d)}$, since $d-r\le d$.

The arrangement coefficients have polynomial bit length by rational elimination.
For the sample points we need a polynomial bit bound independent of the number of rows.
To obtain such a sample, use the strict sign inequalities for the cell with common margin $\epsilon\in[0,1]$.
Split the free coordinates into differences of nonnegative coordinates.
Maximize the margin, fix its value and then minimize the nonnegative split coordinates one at a time, fixing each minimum before proceeding.
The margin has a positive feasible value because any point in the cell satisfies all its finitely many strict inequalities with positive slack.
Each objective is bounded in the required direction, so \Cref{prop:lp} gives an optimizer at every step.

The resulting point is a vertex of the original system in the split coordinates and the margin.
Indeed, if it is the midpoint of two feasible points, both must attain the maximum margin because their margins average to that maximum.
At each successive minimization, the two points are still feasible and the average of the coordinates being minimized equals the minimum, so both attain it.
Thus the points agree in every coordinate.

There are at most $2d$ split coordinates and one margin.
The tight rows at a vertex must span all these directions, since otherwise a nonzero vector $v$ perpendicular to all tight rows would keep every tight row at equality for $p^*\pm\delta v$ while preserving all finitely many strict inequalities for sufficiently small $\delta>0$, making the vertex $p^*$ a midpoint.
Select a square independent system of at most $2d+1$ of these tight rows, and clear the denominators in each selected row by multiplying that row by the product of its denominators (each row has at most $2d+2$ rational entries of $\operatorname{poly}(N)$ bit length, so each cleared integer entry still has $\operatorname{poly}(N)$ bits).
By Cramer's rule each coordinate is a determinant ratio of this cleared integer system, with one column replaced by the right-hand side in the numerator.
The integer minor bound from the proof of \Cref{lem:quotient} therefore gives polynomial bit length independently of how many other rows there are.

The vertex realizes every intermediate optimum, so the same bit bound applies to all the added equalities.
Subtracting the paired split coordinates gives a sample of polynomial bit length in the original coordinates.
There are at most $2d$ additional linear programs per sample.
Linear programming takes polynomial time in the full size of each tested system, already included in the bound above.
Since $r\le d\le N$ in the dense encoding, the same exponent bound holds with base $N$.
\end{proof}

\subsection{The Clique Transfer}\label{sec:clique-transfer}

The upper bound in \Cref{thm:surjranktime} has exponent $O((r+1)d)$, whereas the fixed-depth rank-two reduction of \Cref{thm:surjrank} only matches this exponent at $r=2$ (with $d=k+3$).
To match the product $rd$ across larger ranks, \Cref{app:packed-reduction} generalizes that Multicolored Clique reduction by packing blocks of $h$ colors into each of $m$ carried coordinates, so that one carried coordinate stores $h$ vertex labels as the digits of an integer and checking a proposed nonedge requires decoding at most two blocks.

\begin{theorem}[Formal version of \Cref{ithm:surjranktime}]\label{thm:surjrankpacked}
For integers $m,h\ge1$ and $2\le k\le mh$, there is a reduction from Multicolored Clique with $k$ colors to non-surjectivity of one-hidden-layer, bias-free, proper residual maps of degree zero with dimension $d=m+2h+4$ and branch rank $r=2h+3$.
It takes time polynomial in the graph encoding length and $mh$.
For every $d\ge10$ and $2\le r\le d$, one can choose $k=\Theta(rd)$ and reduce to instances of exactly this dimension and rank.
\end{theorem}

We outline the construction for the first assertion.
The network carries $m$ block codes and a scale coordinate unchanged.
The other outputs come from $2h+1$ scalar decoders and a planar map based on the fixed-depth reduction described in \Cref{sec:rank-two-hardness}.
It suffices to study the slice at scale one, since all positive slices rescale it and every nonpositive slice is onto.

To reach $mh$ colors, add singleton colors whose vertices are adjacent to all vertices of every other color.
Then add isolated vertices to give all colors the same odd class size $n_*\ge3$, strictly larger than every class size before this step.
Every original multicolored clique extends by the singleton vertices.
Conversely, a clique meeting all the padded colors uses no isolated vertex because $k\ge2$, so it restricts to a clique meeting the original colors.

Label each color class from $0$ to $n_*-1$ and use one base-$n_*$ digit per color in a block.
The allowed codes are the integers from $0$ to $C=n_*^h-1$.
All such digit strings are allowed, including those with leading zeros.

A target fixes the carried codes and the decoder outputs.
For decoder outputs in $(-1,1)$, the choice of a preimage lets us propose a nonedge and the digits of its endpoint blocks.
The planar map will test these proposals against the carried codes.
To provide the choices, each decoder folds disjoint intervals of the real line onto $[-1,1]$.
Each target in $(-1,1)$ has one preimage per interval.
The preimages of zero are the interval centers.
Beyond the outer intervals the decoder is first constant on each side and then has slope one, so it covers the whole line.
For each of $2h$ digit decoders the intervals index possible labels.
For the last decoder they index a list of nonedges between colors.
The added isolated vertices ensure that the list is nonempty.
Number the entries from zero.
The interval for label or index $a$ has center $4a$.

Fix the carried codes and a choice of decoder preimages at scale one.
For planar inputs $p,q\in\R$, write $Y$ for the first planar target, so $|p|-|q|=Y$.
For $Y>0$, the equation $|q|=|p|-Y$ leaves two branches, $p\le-Y$ and $p\ge Y$.
The last output depends on $q$ only through $|q|$, so we can study it as a function of $p$ on these two rays.

The last output adds a bounded test term $H$ (built from nonedge and exterior tests specified below) to the scaled planar map and tent of \Cref{lem:planar-overlap} (proved in \Cref{app:residual-classification} using the planar carrier from \Cref{ex:shallowdegreezero}).
A single Lipschitz bound $L$ for $H$ in $p$ works for every decoder choice, since the weights are fixed.
We use the factor $\lambda=3L+1$ for both the planar map's last coordinate and the tent $\tau(p)=\max(0,1-|p-2|)$.

First take $Y=1$.
Before adding $H$, \Cref{lem:planar-overlap} shows that the left branch has maximum $-\lambda$ at $p=-1$ and the right branch has minimum $-\lambda$ at $p=2$, and that moving a distance $s$ from the indicated anchor on either ray changes the unperturbed value by at least $\lambda s$ in magnitude.
The test term $H$ changes this comparison by at most $Ls$, so both extrema stay at the same anchors.

Write $c_-$ for the resulting left maximum and $c_+$ for the right minimum.
The last output is continuous and tends to opposite infinities on the two tails, so its ranges are $(-\infty,c_-]$ and $[c_+,\infty)$.
Each test contribution in \Cref{app:packed-reduction} is constructed to vanish at $p=-1$.
Thus $c_-=-\lambda$ for every decoder choice, and the test term at $p=2$ gives $c_+-c_-$.
A positive difference leaves a gap.

If $c_+\le c_-$, then \Cref{lem:planar-overlap} (proved in \Cref{app:residual-classification}) gives coverage of the entire plane.
Specifically, for every $Y>0$ the lemma evaluates the difference of the last output at $p=2Y$ minus the last output at $p=-Y$, where the scaled planar map alone contributes $-\lambda Y$ and adding the tent $\tau$ and test term $H$ gives $-\lambda(Y-\tau(2Y))+H(2Y)-H(-Y)$.
For $1/2\le Y\le3/2$, we have $Y-\tau(2Y)\ge|Y-1|$, so the planar map and tent contribute at most $-\lambda|Y-1|$ to this difference, while the $L$-Lipschitz test term $H$ can increase its contribution from $Y=1$ (where it equals $c_+-c_-\le0$) by at most $3L|Y-1|$ as the two inputs move by $2|Y-1|$ and $|Y-1|$.
Outside $[1/2,3/2]$ the tent vanishes at both inputs, which are $3Y$ apart, so combining the planar map's $-\lambda Y$ contribution with the $3LY$ Lipschitz bound gives a difference of at most $(3L-\lambda)Y<0$.
Thus when $c_+\le c_-$ the ranges overlap and extend to opposite infinities at every positive first planar target $Y$, while \Cref{lem:planar-overlap} also shows that nonpositive values of $Y$ always cover the whole line.

For the packed reduction it therefore remains to determine the sign of $c_+-c_-$ from the decoder choices.
Divide the $2h$ digit decoder inputs by four to get two lists of $h$ proposed digits, one for each endpoint block.
At the interval centers the proposed digits are the labels themselves.
For each nonedge form four differences.
The first two are the carried codes minus the codes reconstructed from the corresponding lists.
The other two are the proposed digits at the endpoint positions minus the labels specified by the nonedge.
If both endpoints lie in one block, read both digits from the first list and set the second code difference to zero.

We use the last decoder input $w$ to suppress scores from unselected entries at exact codes and interval centers.
For entry $j$ add $K(w-4j)$ to each of its four differences, where $K=C+n_*+4$.
At $w=4j$ the shift vanishes for this entry and has magnitude at least $4K$ for every other entry.
Each test scores between zero and one, depending on the absolute value of the shifted difference.
The score is one up to $2/3$ and zero from $5/6$ onward.
There are also pairs of one-sided exterior tests for the carried codes and decoder inputs, with scores in $[0,1]$: for each carried code, the two tests ramp continuously from $0$ on $[0,C]$ to $1$ at distance $14/25$ or more beyond their respective endpoints (chosen between $1/2$ and $2/3-1/100$ so any code within $14/25$ of an allowed integer still passes the nonedge tests), while for each decoder input, the two tests score $0$ at the interval centers and $1$ on their respective outer tails beyond the outer plateaus.
At $p=2$ the test term of \Cref{app:packed-reduction} subtracts the nonedge scores and four times the exterior scores from the constant $7/2$, giving
\[
c_+-c_-=\frac{7}{2}-\sum\text{nonedge test scores}-4\sum\text{exterior test scores}.
\]
Both sums include all the corresponding tests.
Because $4>7/2$, four unit scores for one nonedge or a single unit exterior score suffice to make $c_+-c_-<0$ and force overlap.

Suppose there is no multicolored clique and all decoder targets lie in $(-1,1)$.
If each carried code is within $14/25$ of an allowed integer, round each code to a nearest allowed integer.
The resulting labels select one vertex per color in the padded graph, so they contain a nonadjacent pair.
Choose decoder preimages for this nonedge and the digits of its endpoint blocks.

To bound the errors, first evaluate the tests at the centers of the chosen intervals.
The label differences and the shift for this nonedge vanish there, leaving only the rounding errors in the carried codes.
To control the errors away from the centers, we give each decoder interval radius $\eta=1/(100(K+C+1))$.
Moving to the chosen preimages changes the shift by at most $K\eta$ and each proposed digit by at most $\eta/4$.
The sum of the $h$ place values is $C/(n_*-1)\le C$, so a reconstructed code changes by at most $C\eta/4$.
Since $C\ge1$, each shifted difference changes by at most $(K+C/4)\eta<1/100$.
Even with rounding, the error is at most $14/25+1/100<2/3$, so all four tests score one.
The score formula now gives $c_+-c_-\le-1/2$.

If a code is farther than $14/25$ from every allowed integer, it lies more than $14/25$ beyond the nearest end of the allowed range.
Indeed, within the range the distance to a nearest integer is at most $1/2$.
At either end, the corresponding exterior test scores one once the code is $14/25$ or more beyond that end.

This proves coverage when all decoder targets are interior.
If some decoder target lies outside $[-1,1]$, its preimage is on an outer tail, where an exterior test scores one.
The image is closed by \Cref{lem:smalltargets}, so taking limits also covers decoder targets equal to $\pm1$.

With a clique, use its exact codes and set the decoder targets to zero.
The decoder preimages then encode exact choices.
As in \Cref{app:packed-reduction}, the unshifted code and label differences have magnitude at most $C$ and $n_*-1$, respectively.
For every unselected entry the shift therefore leaves all four magnitudes above $5/6$, so all four scores vanish.
For the selected nonedge the four scores are zero or one, and four ones would certify a nonedge among the clique vertices.
Thus at most three points are subtracted from $7/2$, since the exterior penalties vanish at the exact codes and the decoder interval centers.
Hence $c_+\ge-\lambda+1/2$ for every decoder preimage.
With $c_-=-\lambda$, all choices miss the last output $-\lambda+1/4$ at $Y=1$.

\Cref{app:packed-reduction} gives the full construction and concludes with the proof of the second assertion of \Cref{thm:surjrankpacked}, where the dimension and rank are prescribed.
It chooses the block sizes for $r\ge5$ and uses the rank-two reduction for $2\le r\le4$.
In both cases doubling selected carried outputs brings the branch rank up to $r$.

We now derive the conditional running-time transfer from \Cref{ithm:surjranktime} using the first assertion of \Cref{thm:surjrankpacked}, choosing the dimension and rank as functions of the number of colors.
For $k\ge2$, take any computable integer-valued function $h(k)$ with $1\le h(k)\le\sqrt{k}$ and let $m(k)=\lceil k/h(k)\rceil$.
Since $h(k)^2\le k$, we have $1\le h(k)\le k/h(k)\le m(k)<k/h(k)+1$ and $k/h(k)\ge\sqrt{k}>1$.
Substituting into $r=2h(k)+3$ and $d=m(k)+2h(k)+4$ gives $2h(k)\le r\le 5h(k)$ and $k/h(k)\le m(k)<d<3(k/h(k))+5<8(k/h(k))$, hence $r=\Theta(h(k))$, $d=\Theta(k/h(k))$, and $rd=\Theta(k)$.

To track the encoding length, first answer directly if $k\le1$ or $k>n$, where $n$ is the number of vertices.
The empty clique always exists, a one-color clique needs a vertex, and a larger clique needs at least $k$ vertices.
Reading the lists in these cases takes time polynomial in $n+k+1$.
For $2\le k\le n$ the graph description has length polynomial in $n$ and $m(k)h(k)<(k/h(k)+1)h(k)=k+h(k)\le2n$.
After computing $h(k)$ in some computable time $T_h(k)$, the reduction therefore takes time at most $n^c$ and produces $N\le n^c$ for an absolute constant $c\ge1$.

On a family of parameter pairs $(d,r)$, an exponent $o(rd)$ divided by $rd$ must tend to zero along every sequence in the family with $rd\to\infty$, including sequences of bounded rank.
A surjectivity test taking time $\rho(d,r)N^{o(rd)}$ on the family constructed above now decides Multicolored Clique by reversing its answer.
To see the exponent explicitly, write $e(d,r)\ge0$ for the exponent $o(rd)$.
For the constructed pairs, $e(d,r)/k$ is the product of $e(d,r)/(rd)$, which tends to zero, and $rd/k$, which stays bounded.
Thus $N^{e(d,r)}\le n^{c e(d,r)}$ has exponent $o(k)$ in $n$.
Combining the preprocessing, reduction, and surjectivity test for $2\le k\le n$ gives total time at most $T_h(k)+n^c+\rho(d,r)n^{c e(d,r)}\le (T_h(k)+1+\rho(d,r))n^{\max(c,c e(d,r))}$ (using $n\ge2$); for $k>n$, the direct test runs in time $\operatorname{poly}(n+k+1)\le\operatorname{poly}(2k+1)$, which depends only on $k$, and for $k\le1$ it runs in time $\operatorname{poly}(n+2)\le C_0 n^{c_0}$ (using base $2$ when $n<2$ by \Cref{def:multiclique}).
Enlarging the constant $c$ if needed so that $c\ge c_0$, we still have $\max(c,c e(d,r))=o(k)$ as $k\to\infty$; absorbing $C_0$ into $\rho'(0),\rho'(1)$ and the direct-test bound $\operatorname{poly}(2k+1)$ into $\rho'(k)$ gives total time $\rho'(k)n^{o(k)}$ across all $k$ and $n$, with $\rho'$ computable whenever $\rho$ is computable.
In particular, for any fixed rational $\theta=p/q$ with integers $0\le p\le q$ and $q\ge1$, taking $h(k)=\max(1,\lfloor k^{\theta/(1+\theta)}\rfloor)$ is computable (as the largest integer $x\in[1,k]$ with $x^{p+q}\le k^p$, found by testing $x=1,\dots,k$), satisfies $1\le h(k)\le\sqrt{k}$ (since $p/(p+q)\le 1/2$), and gives $r=\Theta(k^{\theta/(1+\theta)})$ and $d=\Theta(k^{1/(1+\theta)})$, hence $r=\Theta(d^\theta)$.

Finally, the same construction yields the full-rank and ordinary-network bounds from \Cref{sec:results}.
To reach full rank for every $k\ge2$, take $h(k)=\lfloor\sqrt{k}\rfloor$ (computable as the largest integer $x\in[1,k]$ with $x^2\le k$, satisfying $\sqrt{k}/2\le h(k)\le\sqrt{k}$ since $\lfloor x\rfloor\ge x/2$ for $x\ge1$); the initial rank is $r_0=2h(k)+3<m(k)+2h(k)+4=d$ with $m(k)+1=d-r_0$ carried coordinates, so multiplying all $m(k)+1$ carried outputs by two pads the branch rank to $r_0+(d-r_0)=d$ (see the end of \Cref{app:packed-reduction}).
The network then has $d=\Theta(k/h(k))=O(\sqrt{k})$, and the ordinary-network realization in \Cref{sec:network-model} gives the direct transfer from time $\rho(d)N^{o(d^2)}$.
For the upper bound, represent an ordinary square network with one hidden layer as a residual network of branch rank at most $d$.
\Cref{thm:surjranktime} then gives the ordinary bound $N^{O(d^2)}$.
The conversions increase the network encoding length by at most a polynomial factor, which preserves the stated exponent transfers.

\Needspace{5\baselineskip}
\phantomsection\addcontentsline{toc}{section}{References}
\begingroup
\makeatletter
\let\addcontentsline\@gobblethree
\makeatother
\newcommand{\etalchar}[1]{$^{#1}$}

\endgroup

\appendix
\section{Hardness at Rank Two and in the Plane}\label[appendix]{app:rank}

This appendix supplies the full proofs of the rank-two and fixed-dimension hardness results outlined in \Cref{sec:rank-two-hardness}.
\Cref{app:deep-planar} proves \Cref{thm:deepd2} (variable-depth $\Pi_2^{\mathsf P}$-completeness in every fixed dimension $d\ge2$ with a common bias-erased surjection), \Cref{app:deep-rank-two} lifts the planar construction to prove variable-depth rank-two hardness (item~3 of \Cref{thm:surjrank}), and \Cref{app:residual-classification} proves the fixed-depth rank-two Multicolored Clique reduction (item~2 of \Cref{thm:surjrank}).

\subsection{The Planar Variable-Depth Construction}\label[appendix]{app:deep-planar}

To prove \Cref{thm:deepd2}, we encode a quantified Boolean formula in the maxima of vertical columns in the plane, and then fold the region on and below these maxima so that the resulting map is surjective if and only if every column reaches height one.
We first record a consequence of the zero-bias estimate in \Cref{lem:recession} that lets us verify properness and degree zero directly on the bias-erased map, then build the construction in four stages: ReLU programs, tent-map bit decoding, a two-variable formula gadget, and the final planar fold.

\begin{lemma}\label[lemma]{lem:deepproper}
Let $\Phi$ be a square ReLU network with any number of layers, and let $f=f_\Phi$ and $f^0=f_{\Phi^0}$.
Then $f$ is proper if and only if $f^0(u)\ne0$ for every $u\ne0$, and in that case $\deg f=\deg f^0$.
\end{lemma}

\begin{proof}
By \Cref{lem:recession}, $f^0$ is positively homogeneous and there is a constant $B$ such that $\lvert f(x)-f^0(x)\rvert\le B$ for all $x$.
If $f^0(u)=0$ for some $u\ne0$, then $\lvert f(tu)\rvert\le B$ for every $t\ge0$.
The preimage of the closed ball of radius $B$ thus contains an unbounded ray, which rules out properness.

Otherwise the continuous function $\lvert f^0\rvert$ has a positive minimum $m$ on the unit sphere.
Positive homogeneity gives $\lvert f^0(x)\rvert\ge m\lvert x\rvert$ for all $x$.
The straight-line homotopy $H(\theta,x)=f^0(x)+\theta(f(x)-f^0(x))$, $0\le\theta\le1$, satisfies
\[
\lvert H(\theta,x)\rvert\ge m\lvert x\rvert-B .
\]
The preimages of any bounded target set therefore stay in one bounded ball for all $\theta$.
This proves that $f$ is proper and that $H$ is uniformly proper, so $\deg f=\deg f^0$ by \Cref{prop:degfacts}.
\end{proof}

\paragraph{\emph{ReLU Programs.}}
We describe the networks of this subsection by short programs.
For positive integers $d,s,d'$, a \emph{ReLU program} with inputs $x_1,\dots,x_d$ specifies a sequence of functions $v_1,\dots,v_s$ on $\R^d$.
Each $v_j$ either equals an input coordinate or equals $\relu(\ell_j)$, where $\ell_j=\alpha_{j,0}+\sum_{i<j}\alpha_{j,i}v_i$ has rational coefficients.
The program also specifies outputs $o_1,\dots,o_{d'}$ as rational affine combinations of the $v_j$.

The \emph{level} of an input coordinate is $0$.
The level of $v_j=\relu(\ell_j)$ is one more than the largest level of a $v_i$ with $\alpha_{j,i}\ne0$, or $1$ if there is none.
The \emph{depth} of the program is the largest level of its functions.
The \emph{program without constants} is obtained by replacing every constant term $\alpha_{j,0}$ and the constant terms of the outputs by $0$.
We write $v_j^0$ and $o^0=(o_1^0,\dots,o_{d'}^0)$ for its functions and outputs.

\begin{lemma}\label[lemma]{lem:program}
Let a ReLU program of depth $\delta\ge1$ with $s$ functions, $d\ge1$ inputs and $d'\ge1$ outputs be given, and let $\mu$ be the largest encoding length of its coefficients.
There is a ReLU network $\Phi$ with $\delta+1$ layers that computes $o=(o_1,\dots,o_{d'})$.
Its encoding length and construction time are polynomial in $s+d+d'+\mu$, and $\Phi^0$ computes $o^0$.
\end{lemma}
\begin{proof}
For $i\in[\delta]$, hidden layer $i$ has a unit with preactivation $\ell_j$ for every $v_j$ of level $i$.
It also has the two units $\relu(v_j)$ and $\relu(-v_j)$ for every $v_j$ of level less than $i$, including the input coordinates.

We show by induction on $i$ that every $v_j$ of level at most $i$ is a linear combination of the outputs of layer $i$ without a constant term.
In each hidden layer, a function of level $i$ is the output of its own unit in that layer, and each function of lower level equals $\relu(v_j)-\relu(-v_j)$.
For $i=0$, use the input as layer $0$.
Each program function of level $0$ equals one input coordinate.

The preactivation $\ell_j$ of a unit at level $i$ is therefore an affine function of layer $i-1$ with constant term $\alpha_{j,0}$.
The preactivations $\pm v_j$ of the carried units are linear functions of layer $i-1$.
The output layer computes $o$ by applying an affine map to layer $\delta$, with the constant terms specified for the program outputs.

Every hidden layer has at most $3(s+d)$ units, and there are $\delta\le s$ hidden layers (by definition of level, any function of level $i\ge2$ uses at least one function of level $i-1$ with a nonzero coefficient, so every level $1,\ldots,\delta$ contains at least one of the $s$ program functions).
Substituting signed pairs can negate program coefficients.
Several program functions of level $0$ can equal the same input coordinate, in which case their coefficients are added in the first-layer row.
Every weight is a sum of $O(s+d)$ terms, each a signed program coefficient or one of $0,1,-1$.
Using the product of the denominators as a common denominator shows that these sums have polynomial bit length in $s+d+\mu$.
Consequently all entries can be computed in polynomial time and the assembled network has polynomial encoding length.

The bias vectors of $\Phi$ are exactly the constant terms of the program, and the same induction applied to the program without constants shows that $\Phi^0$ computes $o^0$.
\end{proof}

If the arguments are affine combinations of functions up to a given level, each abbreviation below needs at most one more level.
The clamp $\kappa(u)=\relu(u)-\relu(u-1)$ equals $\min(\max(u,0),1)$.
For the absolute value and minimum we use $\lvert u\rvert=\relu(u)+\relu(-u)$ and $\min(u,u')=u-\relu(u-u')$.
We also use the tent map $T(u)=2u-4\relu(u-\tfrac12)$.
In the program without constants, $\kappa(u)$ becomes $\relu(u^0)-\relu(u^0)=0$, where $u^0$ is $u$ without constants, $\lvert u\rvert$ becomes $\lvert u^0\rvert$, and $\min(u,u')$ becomes $\min(u^0,u'^0)$.

\paragraph{\emph{Bits of One Real Number.}}
We use the iterated tent map of Telgarsky \cite[Lemmas~3.10 and~3.11]{Telgarsky16}.
Li et al.\ \cite[proof of Lemma~2]{LiLY26} use such iterates to encode Boolean assignments in one real input.
Here we also need to control the decoded bits near the endpoints of the encoding intervals.

For an integer $r\ge0$, a \emph{level-$r$ interval} is an interval $[j2^{-r},(j+1)2^{-r}]$ with integer $0\le j<2^r$.
These intervals cover $[0,1]$.
The level-$(r+1)$ intervals split each level-$r$ interval in half.
Every endpoint at level $r$ remains an endpoint at all levels $r'\ge r$.
On $[0,1]$ the tent map is $T(u)=2u$ for $u\le\tfrac12$ and $T(u)=2-2u$ for $u\ge\tfrac12$, so it maps $[0,1]$ onto $[0,1]$.
For $a\in\R$ let $\tau_0(a)=\kappa(a)\in[0,1]$ and $\tau_i(a)=T(\tau_{i-1}(a))$ for $i\ge1$; on $[0,1]$ we have $\kappa(a)=a$.

\begin{lemma}\label[lemma]{lem:tent}
Let $r\ge1$.
\begin{itemize}
\item For every $i\ge0$ and every level-$i$ interval $J$, the map $\tau_i$ is affine on $J$ with slope $\pm2^i$ and maps $J$ onto $[0,1]$.
\item For every level-$r$ interval $J$ and every $i\in[r]$, the number $\tau_{i-1}(\alpha)-\tfrac12$ is non-zero and has the same sign for all $\alpha$ in the interior of $J$; let $\nu(J)\in\{0,1\}^r$ have $i$-th entry $1$ if this sign is positive and $0$ otherwise.
The map $J\mapsto\nu(J)$ is a bijection from the $2^r$ level-$r$ intervals onto $\{0,1\}^r$.
\item For every level-$r$ interval $J$, every $\alpha\in J$ and every $i\in[r]$,
\[
\left\lvert\tau_{i-1}(\alpha)-\tfrac12\right\rvert\ge2^{-r}\min\left(\tau_r(\alpha),1-\tau_r(\alpha)\right).
\]
\end{itemize}
\end{lemma}

\begin{proof}
The first item holds for $i=0$, because $\tau_0$ is the identity on $[0,1]$.
Let it hold for $i$, and let $J$ be a level-$(i+1)$ interval, one of the two halves of a level-$i$ interval $J'$.
Since $\tau_i$ maps $J'$ affinely onto $[0,1]$ with slope $\pm2^i$, it maps $J$ affinely onto $[0,\tfrac12]$ or onto $[\tfrac12,1]$ with slope $\pm2^i$, and $T$ maps each of these intervals affinely onto $[0,1]$ with slope $\pm2$.

For the second and third items, let $J$ be a level-$r$ interval, let $i\in[r]$, and let $J'$ be the level-$(i-1)$ interval that contains $J$.
Denote the midpoint of the containing interval by $p$.
By the first item, $\tau_{i-1}$ is affine on $J'$ with slope $\pm2^{i-1}$ and takes the values $0$ and $1$ at the endpoints of $J'$, so $\tau_{i-1}(\alpha)-\tfrac12=\pm2^{i-1}(\alpha-p)$ on $J'$.
The point $p$ is an endpoint of level-$i$ intervals, hence of level-$r$ intervals because $i\le r$, so $p$ is not in the interior of $J$.
So $\tau_{i-1}-\tfrac12$ does not vanish on the interior of $J$, which is connected, and its sign is constant there.

Write $\mathrm{dist}(\alpha,\partial J)$ for the distance from $\alpha$ to the nearer endpoint of $J$.
For $\alpha\in J$, the segment between $\alpha$ and $p$ meets the boundary of $J$, so $\lvert\tau_{i-1}(\alpha)-\tfrac12\rvert=2^{i-1}\lvert\alpha-p\rvert\ge\mathrm{dist}(\alpha,\partial J)$.
By the first item, $\tau_r$ is affine on $J$ with slope $\pm2^r$ and takes the values $0$ and $1$ at the two endpoints, so $\mathrm{dist}(\alpha,\partial J)=2^{-r}\min(\tau_r(\alpha),1-\tau_r(\alpha))$, which gives the third item.

For injectivity of $J\mapsto\nu(J)$, let $J_1\ne J_2$ be level-$r$ intervals, and let $i\in[r]$ be the least index such that $J_1$ and $J_2$ lie in different level-$i$ intervals.
Both lie in one level-$(i-1)$ interval $J'$, in its two different halves.
On $J'$ the function $\tau_{i-1}-\tfrac12$ is affine and nonconstant and vanishes at the midpoint of $J'$.
It therefore has opposite signs on the interiors of the two halves, and $\nu(J_1)$ and $\nu(J_2)$ differ in entry $i$.
There are $2^r$ level-$r$ intervals and $2^r$ vectors in $\{0,1\}^r$, so the map is a bijection.
\end{proof}

For $r\ge1$, $i\in[r]$ and $a\in\R$, define the \emph{soft bits} and the \emph{penalty}
\[
\beta_{r,i}(a)=\kappa\left(\tfrac12+2^{r+2}\left(\tau_{i-1}(a)-\tfrac12\right)\right),\qquad\pi_r(a)=\kappa\left(8\left\lvert\tau_r(a)-\tfrac12\right\rvert-2\right),
\]
and let $\beta_r(a)=(\beta_{r,1}(a),\dots,\beta_{r,r}(a))$.
The vector $\beta_r(a)$ lies in $[0,1]^r$, and the penalty $\pi_r(a)$ lies in $[0,1]$.
Both depend on $a$ only through $\kappa(a)$.

\begin{lemma}\label[lemma]{lem:softbits}
Let $r\ge1$ and $a\in\R$.
\begin{itemize}
\item If $\pi_r(a)<1$, then $\kappa(a)$ lies in the interior of a level-$r$ interval $J$, and $\beta_r(a)=\nu(J)\in\{0,1\}^r$.
\item If $a$ is the midpoint of a level-$r$ interval $J$, then $\pi_r(a)=0$ and $\beta_r(a)=\nu(J)$.
\item If $a\notin(0,1)$, then $\pi_r(a)=1$.
\end{itemize}
\end{lemma}

\begin{proof}
Let $\alpha=\kappa(a)$.
For the first item, $\pi_r(a)<1$ gives $\lvert\tau_r(\alpha)-\tfrac12\rvert<\tfrac38$, so $\min(\tau_r(\alpha),1-\tau_r(\alpha))>\tfrac18$.
The point $\alpha$ lies in some level-$r$ interval $J$, and it is not an endpoint of $J$, because $\tau_r$ takes the values $0$ and $1$ at the endpoints by \Cref{lem:tent}.
By the third item of \Cref{lem:tent}, $\lvert\tau_{i-1}(\alpha)-\tfrac12\rvert>2^{-r-3}$ for each $i\in[r]$.
Multiplication by $2^{r+2}$ makes this distance greater than $1/2$.
Adding $1/2$ to the signed difference after this multiplication gives a number above one on the upper side of the threshold and below zero on the lower side.
Clamping gives exactly the $i$-th entry of $\nu(J)$.

For the second item, the midpoint $a\in(0,1)$ satisfies $\alpha=a$.
Since $\tau_r$ is affine on $J$ with endpoint values $0$ and $1$, we have $\tau_r(a)=\tfrac12$ and $\pi_r(a)=\kappa(-2)=0$.
The first item applies, and since $a$ lies in the interior of $J$, the interval it provides is $J$.
Thus $\beta_r(a)=\nu(J)$.
For the third item, $\alpha\in\{0,1\}$, and $T(0)=T(1)=0$, so $\tau_r(\alpha)=0$ because $r\ge1$, and $\pi_r(a)=\kappa(2)=1$.
\end{proof}

\paragraph{\emph{A Gadget in Two Variables.}}
Let a formula $\forall x\in\{0,1\}^k\,\exists y\in\{0,1\}^n\,\phi(x,y)$ be given as in \Cref{thm:aesat}, with clauses $C_1,\dots,C_m$.
By adding a dummy variable to each block and the clause $y_1\vee\neg y_1$ if necessary, we may assume $k,n,m\ge1$.
For $(a,b)\in\R^2$, the \emph{value} of a literal is $\beta_{k,i}(a)$ for $x_i$, $1-\beta_{k,i}(a)$ for $\neg x_i$, $\beta_{n,j}(b)$ for $y_j$, and $1-\beta_{n,j}(b)$ for $\neg y_j$.
Let $\lambda_C(a,b)$ be the sum of the values of the literals of a clause $C$, and let
\[
D(a,b)=\sum_{C}\relu\left(1-\lambda_C(a,b)\right),\qquad\Psi(a,b)=1-D(a,b)-\pi_n(b)+(m+1)\pi_k(a).
\]
The values of literals lie in $[0,1]$, so $0\le D\le m$ and $-m\le\Psi\le m+2$.
If all soft bits are in $\{0,1\}$, then $\lambda_C$ is the number of true literals of $C$ under the assignment $x=\beta_k(a)$, $y=\beta_n(b)$, and $D$ is the number of false clauses.

\begin{lemma}\label[lemma]{lem:gadget}
For all $a,b\in\R$ we have $\Psi(a,b)=\Psi(\kappa(a),\kappa(b))$.
The formula $\forall x\,\exists y\,\phi(x,y)$ is true if and only if for every $a\in\R$ there is $b\in[0,1]$ with $\Psi(a,b)\ge1$.
\end{lemma}

\begin{proof}
The first claim holds because all soft bits and penalties depend only on $\kappa(a)$ and $\kappa(b)$.

Let the formula be true and let $a\in\R$.
If $\pi_k(a)=1$, then $\Psi(a,0)\ge1-m-1+(m+1)=1$, using $D\le m$ and $\pi_n\le1$.
Otherwise $x=\beta_k(a)\in\{0,1\}^k$ by \Cref{lem:softbits}.
Choose $y$ with $\phi(x,y)$ true, and let $b$ be the midpoint of the level-$n$ interval $J$ with $\nu(J)=y$, which exists by \Cref{lem:tent}.
For this $b\in[0,1]$, we have $\pi_n(b)=0$ and $\beta_n(b)=y$ by \Cref{lem:softbits}.
Thus every clause has a true literal, giving $D(a,b)=0$ and $\Psi(a,b)=1+(m+1)\pi_k(a)\ge1$.

Conversely, let every $a$ admit such a $b$, and let $x\in\{0,1\}^k$.
Let $a$ be the midpoint of the level-$k$ interval $J$ with $\nu(J)=x$, so $\pi_k(a)=0$ and $\beta_k(a)=x$ by \Cref{lem:softbits}.
Some $b$ has $1-D(a,b)-\pi_n(b)\ge1$, and since $D,\pi_n\ge0$ this forces $D(a,b)=0$ and $\pi_n(b)=0$.
By \Cref{lem:softbits}, $y=\beta_n(b)\in\{0,1\}^n$, and $D(a,b)=0$ says that every clause has a true literal under $(x,y)$, so $\phi(x,y)$ is true.
\end{proof}

\paragraph{\emph{A Fold of the Plane.}}
At each $a$ we will use the maximum of $\Psi(a,b)$ over $b$ as the height of a vertical column extending downward without bound.
We want the images of these columns under a single map to cover the plane exactly when every column reaches height one.
Below that height each point of the plane should be the unique preimage of its output, so a short column leaves a target uncovered.
Writing $t$ for height, we first map the half-plane $t<0$ bijectively onto the complement of a ray and then shift the cutoff to one.
Let $Q_0\colon\R^2\to\R^2$ and the closed ray $\rho$ be
\[
Q_0(s,t)=\left(\lvert s\rvert+t,-t+\relu(s+t)-\relu(s-t)\right),\qquad\rho=\{(X,0):X\ge0\}.
\]

\begin{lemma}\label[lemma]{lem:fold}
The map $Q_0$ maps the open half-plane $\{t<0\}$ bijectively onto $\R^2\setminus\rho$, and it maps the line $\{t=0\}$ onto $\rho$.
Moreover $Q_0(s,t)=0$ with $t\le0$ holds only for $(s,t)=(0,0)$.
\end{lemma}

\begin{proof}
Write $t=-r$ with $r\ge0$.
For $s\le-r$ both ReLUs in the second coordinate vanish, giving $r$.
For $-r\le s\le r$ the second coordinate is $r-(s+r)=-s$.
For $s\ge r$ it is $r+(s-r)-(s+r)=-r$.
Thus $Q_0(s,-r)=\left(\lvert s\rvert-r,-\min(\max(s,-r),r)\right)$.
For $r=0$ this is $(\lvert s\rvert,0)$, which takes every value in $\rho$, and it vanishes only for $s=0$.

Let $r>0$ and $(X,Y)=Q_0(s,-r)$.
If $\lvert s\rvert\ge r$, then $s\ne0$, $X\ge0$ and $Y=-\operatorname{sgn}(s)r\ne0$.
If $\lvert s\rvert<r$, then $X<0$ and $Y=-s$.
In both cases $(X,Y)\notin\rho$.
In particular $Q_0(s,-r)\ne0$.

Conversely, let $(X,Y)\notin\rho$.
If $X<0$, a preimage with $r>0$ must satisfy $\lvert s\rvert<r$, so $s=-Y$ and $r=\lvert Y\rvert-X$.
This pair has $r>0$ and $\lvert s\rvert<r$, so it is a preimage.
If $X\ge0$, then $Y\ne0$, and a preimage with $r>0$ must satisfy $\lvert s\rvert\ge r$, so $r=\lvert Y\rvert$ and $s=-\operatorname{sgn}(Y)(X+\lvert Y\rvert)$.
This pair has $r>0$ and $\lvert s\rvert\ge r$, so it is a preimage.
So every point outside $\rho$ has exactly one preimage in $\{t<0\}$.
\end{proof}

Let $Q(s,t)=Q_0\left(s,\min(t,1)-1\right)$.
Since $t\mapsto t-1$ maps $\{t<1\}$ bijectively onto $\{t<0\}$, \Cref{lem:fold} shows that $Q$ maps $\{t<1\}$ bijectively onto $\R^2\setminus\rho$ and maps $\{t\ge1\}$ onto $\rho$.

\begin{lemma}\label[lemma]{lem:foldimage}
Let $M\colon\R\to\R$ be any function and $\Omega=\{(s,t):t\le M(s)\}$.
Then $Q(\Omega)=\R^2$ if and only if $M(s)\ge1$ for every $s\in\R$.
\end{lemma}

\begin{proof}
If $M\ge1$, then $\Omega$ contains $\{t<1\}$ and the line $\{t=1\}$, whose images are $\R^2\setminus\rho$ and $\rho$.
Conversely, let $M(s_0)<1$, choose $t_0$ with $M(s_0)<t_0<1$, and let $w=(s_0,t_0)\notin\Omega$.
Then $Q(w)\notin\rho$, so every preimage of $Q(w)$ lies in $\{t<1\}$, where $Q$ is injective.
Thus $w$ is the only preimage of $Q(w)$, and $Q(w)\notin Q(\Omega)$.
\end{proof}

\paragraph{\emph{Hardness of Surjectivity.}}
The fold detects whether every column reaches height one.
To obtain the degree-zero promise as well, we use the same bias-erased map for every formula in a fixed dimension.

\begin{example}\label[example]{ex:deg0surj}
For $a,b\in\R$, let $E(a,b)=Q_0(a,-\lvert b\rvert)=\left(\lvert a\rvert-\lvert b\rvert,\lvert b\rvert+\relu(a-\lvert b\rvert)-\relu(a+\lvert b\rvert)\right)$, and for $d\ge2$ let $E_d(a,b,w)=(E(a,b),w)$ for $w\in\R^{d-2}$.
Then $E_d$ is computed by a square ReLU network with two hidden layers and without biases, and it is proper, surjective and of degree $0$.

The first hidden layer computes $\relu(\pm a)$, $\relu(\pm b)$ and $\relu(\pm w_i)$.
The second layer computes $\relu(a-\lvert b\rvert)$ and $\relu(a+\lvert b\rvert)$, with $a=\relu(a)-\relu(-a)$ and $\lvert b\rvert=\relu(b)+\relu(-b)$.
It also carries $\lvert a\rvert$ and $\lvert b\rvert$ by one unit each and $w$ by pairs of units.
The output layer is linear.

The bijections $(a,b)\mapsto(a,-b)$ on $\{b>0\}$ and $(a,b)\mapsto(a,b)$ on $\{b<0\}$ both have image $\{t<0\}$.
By \Cref{lem:fold}, $E$ therefore maps each of the half-planes $\{b>0\}$ and $\{b<0\}$ bijectively onto $\R^2\setminus\rho$.
It maps $\{b=0\}$ onto $\rho$, so $E$ and $E_d$ are surjective.

By \Cref{lem:fold}, $E(a,b)=0$ only for $(a,b)=0$, so $E_d$ vanishes only at $0$, and it is proper by \Cref{lem:deepproper}, because it is its own zero-bias map.
Reflecting $b$ leaves $E_d(a,b,w)$ unchanged, since its formula uses only $\lvert b\rvert$.
A reflection has degree $-1$, so the composition rule in \Cref{prop:degfacts} gives $\deg E_d=-\deg E_d$.
Hence $\deg E_d=0$.
\end{example}

Erasing the biases in the quantified reduction gives the map $E_d$.

\begin{restatement}[\Cref{thm:deepd2}]
For every fixed dimension $d\ge2$, square rational ReLU network surjectivity with the number of hidden layers as part of the input is $\Pi_2^{\mathsf P}$-complete.
For each such $d$ there is a surjection $E_d\colon\R^d\to\R^d$ such that hardness persists when the input network computes a proper map of degree zero and setting all its biases to zero gives $E_d$.
\end{restatement}

\begin{proof}[Proof of \Cref{thm:deepd2}]
Membership in $\Pi_2^{\mathsf P}$ follows from \Cref{lem:smalltargets}.
For hardness, let a formula $\forall x\,\exists y\,\phi(x,y)$ be given as in \Cref{thm:aesat}, with $k,n,m\ge1$ as above.
Remove repeated copies of each literal within each clause.
This takes polynomial time and preserves the truth of the formula.
Each resulting clause contains at most $2(k+n)$ literals.
Let $\Psi$ be the gadget for the resulting formula.
Let
\[
g(a,b)=\Psi(a,b)-\relu(-b)-\relu(b-1),\qquad F(a,b)=Q\left(a,g(a,b)\right),
\]
and for $w\in\R^{d-2}$ let $F_d(a,b,w)=(F(a,b),w)$.
Then $F_d$ is surjective if and only if $F$ is, and we show that $F$ is surjective if and only if the formula is true.

\emph{The columns.}
Fix $a\in\R$.
The two terms subtracted from $\Psi(a,b)$ satisfy $\relu(-b)+\relu(b-1)=\operatorname{dist}(b,[0,1])\ge0$, vanishing precisely for $b\in[0,1]$.
By \Cref{lem:gadget}, clamping $b$ to $[0,1]$ leaves $\Psi(a,b)$ unchanged, so for every $b\in\R$ we have $g(a,b)=\Psi(a,\kappa(b))-\operatorname{dist}(b,[0,1])\le\Psi(a,\kappa(b))=g(a,\kappa(b))$.
Consequently $g(a,b)$ has maximum
\[
M(a)=\max_{0\le b\le1}\Psi(a,b),
\]
attained by continuity on the compact interval $[0,1]$.
For $b\le0$ we have $g(a,b)=\Psi(a,0)+b$, which tends to $-\infty$ as $b\to-\infty$.
By continuity, $g(a,\cdot)$ takes every value between any such tail value and the maximum, so its image is $(-\infty,M(a)]$.
Thus $F(\R^2)=Q(\Omega)$ for $\Omega=\{(s,t):t\le M(s)\}$.
By \Cref{lem:foldimage}, this is the whole plane exactly when $M(a)\ge1$ for every $a$, which by \Cref{lem:gadget} is equivalent to truth of the formula.

\emph{The network.}
A ReLU program for $F_d$ takes inputs $a,b,w_1,\dots,w_{d-2}$.
Use $\kappa$ and $T$ to compute the iterates up to $\tau_k(a)$ and $\tau_n(b)$.
Compute the soft bits and penalties using $\kappa$ and $\lvert\cdot\rvert$, then $D$ using one $\relu$ per clause, and form $\Psi$ by an affine combination.
Subtract the two level-one terms $\relu(-b)$ and $\relu(b-1)$ to obtain $g$, then compute $t'=g-\relu(g-1)-1=\min(g,1)-1$.
The first two outputs are $\relu(a)+\relu(-a)+t'$ and $-t'+\relu(a+t')-\relu(a-t')$.
The remaining outputs carry $w$ unchanged.

Put $h=\max(k,n)$.
The initial clamp uses level one, and each tent step needs one more level, so $\tau_i$ uses levels through $i+1$.
Each soft bit clamps an affine function of an iterate of index at most $h-1$, giving level at most $h+1$.
A clause applies one more ReLU to these bits, giving level at most $h+2$.
A penalty starts with an iterate of index at most $h$, takes an absolute value and then clamps, giving level at most $h+3$.
Thus $g$, $t'$ and $F$ are affine combinations of functions of level at most $h+3$, $h+4$ and $h+5$, respectively.

The program has $O(d+k+n+m)$ functions.
After expanding the abbreviations, the coefficients and constant terms are integers or halves of integers of absolute value at most $2^{2h+4}+2(k+n+m)$.
Each tent step doubles the coefficients of the existing affine expression and introduces a coefficient $-4$.
The coefficients in $\tau_0$ have magnitude at most one, so induction gives a bound $2^{i+1}$ for $\tau_i$.
The largest iterate used inside a soft bit has index at most $h-1$.
Multiplying by at most $2^{h+2}$ gives coefficients of magnitude at most $2^{2h+2}$, and the shift from the midpoint contributes at most $2^{h+1}$ to the constant term.
For the penalties, the absolute value uses two new units with coefficients from $\pm(\tau_i-1/2)$, followed by a clamp with multiplier eight.

Each clause affine form $1-\lambda_C$ has constant term of absolute value at most $1+2(k+n)$ (each literal contributes $0$ or $-1$ to the constant) and at most $2(k+n)$ literal terms, $\Psi$ uses constant $1$ and universal penalty coefficient $m+1$, and the remaining steps ($g$, $t'$, and $Q_0$) use coefficients in $\{0,\pm1,\pm2\}$ and constants in $\{0,-1\}$.
The encoding length of each coefficient is therefore $O(k+n+\log m)$.
By \Cref{lem:program}, $F_d$ is computed by a square ReLU network $\Phi$ with input dimension $d$, at most $\max(k,n)+6$ layers (since every program function has level at most $h+5$) and encoding length polynomial in the size of the quantified formula, constructed in polynomial time.

By \Cref{lem:program}, $\Phi^0$ evaluates the preceding program with all constant terms set to zero.
Every soft bit and penalty is a clamp, which becomes $0$.
For a negated literal, the constant one in its affine formula is erased too.
Thus each $\lambda_C$ becomes $0$ and each clause unit $\relu(1-\lambda_C)$ becomes $\relu(0)=0$.
The constant term in $\Psi$ is erased as well, so $\Psi$ becomes $0$.
Consequently $g$ becomes $-\relu(-b)-\relu(b)=-|b|$.
In the next step $\relu(g-1)$ becomes $\relu(-|b|)=0$, so $t'$ also becomes $-|b|$.
The remaining fold computes $Q_0(a,-|b|)=E(a,b)$, and the outputs $w$ are unchanged.
So $\Phi^0$ computes $E_d$, which vanishes only at $0$ by \Cref{ex:deg0surj}, and \Cref{lem:deepproper} shows that $f_\Phi$ is proper with $\deg f_\Phi=\deg E_d=0$.
\end{proof}

\subsection{The Variable-Depth Lift to Rank Two}\label[appendix]{app:deep-rank-two}

We prove the variable-depth hardness assertion in item~3 of \Cref{thm:surjrank} (restated below); the upper bounds for all three parts were proved in \Cref{sec:rank-one,sec:fixed-rank-upper}, and the fixed-depth hardness of item~2 follows in \Cref{app:residual-classification}.
For the third part we lift the planar maps constructed above to dimension three.
Their common bias-erased map ensures coverage on every nonpositive slice of the lift.

\begin{restatement}[\Cref{thm:surjrank}]
Let $f=\mathrm{id}+g$ be a rational residual network in dimension $d$, and let $r$ be the rank of the final weight matrix of $g$.
\begin{enumerate}
\item If $r\le1$, surjectivity is decidable in polynomial time for every number of hidden layers.
\item For a fixed bound on $r$ and a fixed positive number of hidden layers, surjectivity is in $\coNP$.
With $d$ part of the input it is $\coNP$-complete at exact branch rank two for every fixed positive number of hidden layers, even for bias-free proper maps of degree zero.
For one hidden layer, on these promised instances, non-surjectivity is $\Wone$-hard in $d$.
A time $\rho(d)N^{o(d)}$ algorithm would decide Multicolored Clique with $k$ colors on $n$ vertices in time $\rho'(k)n^{o(k)}$ for computable $\rho'$ whenever $\rho$ is computable.
\item When the number of hidden layers is part of the input, surjectivity is $\Pi_2^{\mathsf P}$-complete at branch rank two in dimension three, even for bias-free proper maps of degree zero.
\end{enumerate}
\end{restatement}

\begin{proof}[Variable-depth hardness in \Cref{thm:surjrank}]
Use the hard planar maps $F$ of \Cref{thm:deepd2}, whose common zero-bias map $E$ is proper, surjective, and of degree zero.
Write $u\in\R^2$ for the planar input and introduce a real coordinate $t$.
In hidden layer $1$ of the lifted network, compute $s=\relu(t)$ and carry the two coordinates of $u$ as signed ReLU pairs $\relu(u_j),\relu(-u_j)$ (all with zero bias).
Then shift the hidden layers of the planar network for $F$ forward by one index (so hidden layer $i$ of $F$ becomes hidden layer $i+1$ of the lift): hidden layer $2$ reads $u$ via $\relu(u_j)-\relu(-u_j)$ and replaces $F$'s first bias $b_1$ by the linear term $b_1 s$, and every subsequent layer $i+1$ (as well as the final readout) replaces $F$'s bias vector $b_i$ by $b_i s$ while carrying $s$ unchanged via $\relu(s)=s$ (valid since $s\ge0$).
Denote the resulting planar output by $G(u,s)$.
At $s=0$ every bias term vanishes, so $G(u,0)=E(u)$.
For $s>0$, induction through the layers using $\relu(sv)=s\relu(v)$ gives $G(u,s)=sF(u/s)$.

The full map sends $(u,t)$ to $(G(u,\relu(t)),t)$.
For $t>0$ the planar output covers the plane exactly when $F$ does, and for $t\le0$ it covers the plane because $E$ is onto.
In particular a target missed by $F$ gives a missed target on the slice $t=1$.
This map is continuous and positively homogeneous.
A zero output forces $t=0$ and then $E(u)=0$, which forces $u=0$ by \Cref{ex:deg0surj}.
Its norm thus has a positive minimum on the unit sphere, proving properness.
To compute its degree, take a planar target $y$ outside the images of the boundaries and singular pieces of $E$ and use the full target $(y,-1)$.
Near every preimage the full map is $(E(u),t)$, so its local determinant sign is precisely the sign for $E$ at $u$.
Summing gives degree $\deg E=0$.

For the residual representation, carry the signed pairs for $u$ to the readout.
The branch outputs $G(u,\relu(t))-u$ in the two planar coordinates and zero in the last coordinate.
This uses rational weights, zero biases and polynomial encoding length.
Its last weight matrix has rank at most two.
At $t=0$ and $u=(0,\pm1)$ the two planar branch values are $(-1,-1)$ and $(-1,1)$, respectively, by \Cref{ex:deg0surj}.
Indeed $E(0,\pm1)=(-1,0)$ and the branch subtracts $(0,\pm1)$.
Both differences belong to the column space of the final matrix because the output bias is zero.
They are linearly independent, so the branch rank is exactly two.
\end{proof}

\subsection{The Fixed-Depth Rank-Two Reduction}\label[appendix]{app:residual-classification}

We now prove the fixed-depth hardness assertion in item~2 of \Cref{thm:surjrank} via a reduction from Multicolored Clique.
We first isolate the planar coverage-and-gap tool used by both this reduction and the packed reduction in \Cref{app:packed-reduction}: the next lemma gives conditions under which keeping the first coordinate of the planar map in \Cref{ex:shallowdegreezero} unchanged and adding a bounded perturbation to a positive multiple of its second coordinate preserves surjectivity or opens a gap.

\begin{lemma}[Planar overlap and gap]\label[lemma]{lem:planar-overlap}
For $p,q\in\R$, set $a=|p|$, $b=|q|$, and
\[
A=a-b,\qquad
D=\max(a/4,b)-2\max(a/2,b)+\max(3a/4,b),\qquad B_0=p-8D.
\]
Put $\tau(p)=\max(0,1-|p-2|)$.
For every $\lambda>0$, the map $(A,\lambda B_0)$ is a proper planar surjection.
If $\lambda$ is rational, a bias-free rational ReLU network with one hidden layer computes this map.
All the coordinates displayed above are even in $q$.
For a bounded continuous scalar function $K$ of $p$, consider the map $(A,\lambda B_0+K(p))$.
\begin{enumerate}
\item For $Y\le0$, every last-coordinate target is attained on $A=Y$.
For $Y>0$, this holds if $K(2Y)-K(-Y)\le\lambda Y$.
\item If $K=\lambda\tau+H$, where $H$ is bounded and $L$-Lipschitz and $\lambda>3L$, put $\Psi=H(2)-H(-1)$.
If $\Psi\le0$, the map is surjective.
If $\Psi>0$, at $A=1$ the interval with endpoints $-\lambda+H(-1)$ and $-\lambda+H(2)$, excluding its endpoints, is missed.
\end{enumerate}
\end{lemma}

\begin{proof}
For $c\ge0$, the identity $\max(c|p|,|q|)=(|q+cp|+|q-cp|)/2$ gives every maximum used in $D$.
For the three rational values of $c$ in $D$, signed ReLU pairs compute the required absolute values in one hidden layer with no biases.
The same layer computes $|p|$ and $|q|$ and carries $p$ by a signed pair.
The output uses rational coefficients whenever $\lambda$ is rational, giving the claimed network.

For the first item, consider $Y\le0$ and set $q=|p|-Y$.
This gives $A=Y$ and $D=0$, and the continuous function $\lambda p+K(p)$ tends to opposite infinities at the two ends of the line.

If $Y>0$, the values of $p$ on $A=Y$ form the two branches $p\ge Y$ and $p\le-Y$, with $|q|=|p|-Y$.
On each branch, $D=0$ when $|p|\ge4Y$, because $|p|-Y\ge3|p|/4$.
The two continuous last-coordinate ranges therefore reach toward positive and negative infinity, respectively.
At their anchors $p=2Y$ ($a=2Y,b=Y$, giving $D=Y-2Y+3Y/2=Y/2$) and $p=-Y$ ($a=Y,b=0$, giving $D=Y/4-Y+3Y/4=0$), the values of $B_0=p-8D$ are $-2Y$ and $-Y$, respectively.
Thus the difference of the last-coordinate values is $-\lambda Y+K(2Y)-K(-Y)$.
If this difference is nonpositive, the two ranges overlap and together cover the line.
This proves the coverage criterion for $Y>0$.
In particular $K=0$ gives surjectivity.
At zero output under $(A,\lambda B_0)$, the equation $A=0$ gives $D=0$, so $B_0=p=0$ and then $q=0$.
Positive homogeneity gives properness of this carrier by the minimum of its norm on the unit sphere.

Now let $K=\lambda\tau+H$.
At $Y>0$, we have $|-Y-2|=Y+2>1$ and hence $\tau(-Y)=0$, so the anchor difference equals
\[
-\lambda\left(Y-\tau(2Y)\right)+H(2Y)-H(-Y).
\]
Outside $[1/2,3/2]$, the tent term is zero and the difference is at most $(3L-\lambda)Y$.
Inside $[1/2,3/2]$, we have $2Y\in[1,3]$ so $|2Y-2|=2|Y-1|\le1$ and hence $\tau(2Y)=1-2|Y-1|$.
Thus $Y-\tau(2Y)=Y-1+2|Y-1|\ge-|Y-1|+2|Y-1|=|Y-1|$, and since the two arguments $2Y,-Y$ of $H$ move from $2,-1$ by $2|Y-1|,|Y-1|$ respectively, the $H$ difference is at most $\Psi+3L|Y-1|$.
This proves overlap for $\Psi\le0$.

For $Y=1$ the four formulas for $B_0$ on $p\ge1$, cut at $4/3,2,4$, are $p$, $8-5p$, $3p-8$, and $p$.
To obtain them, substitute $b=p-1$ in $D$.
The quantity $p-1$ reaches $p/4$, $p/2$ and $3p/4$ at the three cuts, so $D$ has successive values $0$, $3p/4-1$, $1-p/4$ and $0$.
Adding the unit tent gives a minimum of $-1$ at $p=2$, with excess at least $|p-2|$ on the entire positive branch.
Indeed on the five subintervals with endpoints $1,4/3,2,3,4,+\infty$, the excesses are $2p$, $8-4p$, $2p-4$, $3p-7$, and $p+1$.
Each is at least $|p-2|$ on its stated subinterval.

On $p\le-1$ the tent vanishes.
Moreover, $\max(a/4,b)+\max(3a/4,b)$ is at least $a$ and at least $2b$, hence at least $2\max(a/2,b)$, so $D\ge0$ everywhere.
Thus $B_0=p-8D\le p$ on $p\le-1$, with $B_0=-1$ at $p=-1$, so the deficit from $-1$ is at least $|p+1|$.
At distance $s$ from the relevant anchor, multiplication by $\lambda$ gives a margin at least $\lambda s$.
Adding $H$ changes the comparison with that anchor by at most $Ls$, so both extrema stay at their anchors.
The difference of these extrema is $\Psi$, giving the stated gap.
\end{proof}

With \Cref{lem:planar-overlap} in hand, we now build the fixed-depth Multicolored Clique reduction for item~2 of \Cref{thm:surjrank} (restated in \Cref{app:deep-rank-two}).
The carried coordinates encode vertex labels, and we adapt the vertex and edge tests of Froese et al.\ \cite[proof of Proposition~4.1]{FroeseGHS26} to build the perturbation $H$ so that a gap opens on some fiber exactly when the graph has a multicolored clique.
To remove biases, we adapt their criterion for symmetry under simultaneous reversal of inputs and scale \cite[Definition~5.1 and Lemma~5.2]{FroeseGHS26}, retaining a separate term proportional to the absolute scale.

\begin{proof}[Fixed-depth hardness in \Cref{thm:surjrank}]
Let the input graph for Multicolored Clique have $k$ colors and $n$ vertices.
Within each color, assign its vertices distinct labels from $\{0,\ldots,n-1\}$.
Use carried coordinates $x=(x_1,\ldots,x_k)\in\R^k$.
Consider $k$ groups of affine forms $x_i-v$ for the labels $v$ in color $i$, and for every pair of colors $i<j$ a group of forms
\[
x_i+n x_j-(v+n w)
\]
for their adjacent pairs of labels $(v,w)$.

Let $m$ be the number of groups, including empty groups, and let $\mathcal L$ be the list of all forms across the groups.
Recall $\kappa(t)=\min(1,\max(0,t))$ and let $M=4(n+2)$.
Define a one-hidden-layer term by
\[
H(p,x)=\sum_{\ell\in\mathcal L}\kappa(M\ell(x)+p)-(m-\tfrac12)\kappa(p).
\]
It is globally bounded and $L$-Lipschitz in $p$ uniformly in $x$, for $L=|\mathcal L|+m+1$.
Indeed each clipped term is $1$-Lipschitz in $p$ before weighting, and $|m-\tfrac12|\le m+1$ even for an empty list of groups.

The difference $\Psi(x)=H(2,x)-H(-1,x)$ is the sum of trapezoids $\kappa(2+M\ell(x))-\kappa(-1+M\ell(x))$ minus $m-\tfrac12$.
Each trapezoid has value one at the center $\ell(x)=0$ and vanishes for $|\ell(x)|\ge2/M$.
Within a group, the forms have the same scalar coordinate, either $x_i$ or $x_i+n x_j$, and distinct integer offsets.
The support intervals in this coordinate have radius $2/M<1/2$, so at most one trapezoid in each group is positive.

If every group has a positive trapezoid, the first $k$ groups give labels with $|x_i-v_i|<2/M$.
A positive pair trapezoid for $(v',w')$ gives $|x_i+n x_j-(v'+n w')|<2/M$, so by the triangle inequality
\[
|(v'+n w')-(v_i+n v_j)|\le |x_i+n x_j-(v'+n w')|+|x_i-v_i|+n|x_j-v_j|<(1+1+n)\frac{2}{M}=\frac{1}{2}<1,
\]
which forces the integer codes $v'+n w'$ and $v_i+n v_j$ to agree, so the labels are adjacent.
For $n\ge2$, taking the remainder and quotient upon division by $n$ recovers the two labels from their code.
For $n=1$ only label zero is available, and for $n=0$ there are no pairs to test.
Thus without a clique, $\Psi(x)\le-1/2$ everywhere.
With a clique, the integer label vector gives $\Psi(x)=1/2$.

\emph{The two output coordinates.}
Use the planar carrier $A,B_0$ and the tent $\tau$ of \Cref{lem:planar-overlap}, with $\lambda=3L+1$.
The map sends $(x,p,q)$ to
\[
\left(x,A(p,q),\lambda B_0(p,q)+\lambda\tau(p)+H(p,x)\right).
\]
Each fixed $x$ gives a perturbation satisfying the lemma.
Without a clique, $\Psi(x)\le-1/2$ for every $x$, so every fiber is covered.
With a clique, take its integer label vector $x$ so $\Psi(x)=1/2$.
The lemma gives a missed open interval at the first planar target $Y=1$.

\hypertarget{rank-zero-bias}{\emph{Zero biases and degree zero.}}
Because each clamp $\kappa$ uses two ReLUs and $\tau(p)=\relu(p-1)-2\relu(p-2)+\relu(p-3)$, the bounded term $K(p,x)=\lambda\tau(p)+H(p,x)$ is a one-hidden-layer ReLU function $V\relu(Wv+b_*)+c_*$, where $v=(p,x)$.
For fixed $v$ and $s>0$, positive homogeneity of ReLU gives
\[
\frac{K(sv)}s=V\relu(Wv+b_*/s)+c_*/s.
\]
As $s$ tends to infinity the left side tends to zero by boundedness, and the right side tends to $V\relu(Wv)$ by continuity.
Replacing $v$ by $-v$ gives $V\relu(-Wv)=0$ as well.
Subtracting the two identities gives $VWv=0$ for every $v$, since $\relu(z)-\relu(-z)=z$.
Thus $VW=0$.
Adding them gives $V\operatorname{abs}(Wv)=0$ because for each real $z$ we have $\relu(z)+\relu(-z)=|z|$.

Carry a new scalar $t$ and replace $K$ by the bias-free map
\[
\widehat K(v,t)=\tfrac12 V\operatorname{abs}(Wv+b_*t)+\left(c_*+\tfrac12 Vb_*\right)|t|.
\]
It is zero at $t=0$, equals $tK(v/t)$ for $t>0$, and equals $|t|K(-v/|t|)$ for $t<0$.
Indeed, for $t>0$, expand $tK(v/t)$ using $2\relu(a)=a+|a|$ in each component.
The linear part contributes $(VWv+tVb_*)/2=tVb_*/2$.
The absolute values give $V\operatorname{abs}(Wv+b_*t)/2$, and the constant contributes $tc_*$.
For the negative slice use $\widehat K(v,t)=\widehat K(-v,-t)$.
The full map $f$ sends $(x,t,p,q)$ to $(x,t,A,\lambda B_0+\widehat K((p,x),t))$.

By positive homogeneity of the full map, each positive slice is the map at $t=1$ rescaled by $t$, so it is onto exactly when the slice at $t=1$ is onto.
At $t=0$ the planar carrier alone is surjective by \Cref{lem:planar-overlap}.
At negative $t$, positive homogeneity of the full map writes $(x,t,p,q)\mapsto |t|\,f(x/|t|,-1,p/|t|,q/|t|)$, so it suffices to check surjectivity on the normalized slice $t=-1$.
There the perturbation is $K_-(p)=\widehat K((p,x),-1)=\lambda\tau(-p)+H(-p,-x)$, which is continuous and bounded in $p$ for fixed $x$.
For $Y>0$, since $\tau(-2Y)=0$, $\tau(Y)\ge0$, $|H(-2Y,-x)-H(Y,-x)|\le 3LY$, and $\lambda=3L+1$, the anchor difference in \Cref{lem:planar-overlap} is
\[
K_-(2Y)-K_-(-Y)-\lambda Y=-\lambda Y-\lambda\tau(Y)+H(-2Y,-x)-H(Y,-x)\le(3L-\lambda)Y<0.
\]
For $Y\le0$, \Cref{lem:planar-overlap} gives coverage without a condition on the anchor difference.
Thus every negative slice is surjective.
If a clique exists, the positive slices retain the corresponding gaps.

The homogeneous carrier is proper by \Cref{lem:planar-overlap}.
The added term is bounded by $|t|\sup|K|$, and $x,t$ are carried unchanged, so the full map is proper.
Reflecting $q$ leaves the full map unchanged.
The carrier depends on $q$ only through $|q|$ and the added term is independent of $q$.
The reflection has degree $-1$, so by \Cref{prop:degfacts} the degree of the full map equals its own negative and is zero.
Subtract the identity on the two modified coordinates using signed ReLU pairs.
This gives the skip form with a branch supported on those coordinates and one hidden layer without biases.
\hypertarget{rank-planar-values}{At} $x=t=p=0$ and $q=\pm1$ the branch has independent values $(A-p,\lambda B_0-q)=(-1,\mp1)$ in those coordinates, so its output weight matrix has rank exactly two.

There are $k+\binom{k}{2}$ groups and at most $n+\binom{n}{2}$ listed forms.
Each clamp uses two ReLUs, and $\tau(p)=\relu(p-1)-2\relu(p-2)+\relu(p-3)$.
The lift replaces each absolute value by two ReLUs in the same layer.
All coefficients have bit length polynomial in the graph description, since the integer label and pair codes are at most $n^2$, and $M$, $L$ and $\lambda$ grow at most quadratically in $n+k+1$.
Thus the dense encoding and construction time are polynomial in the graph input.

The map in dimension $d=k+3$ misses a target exactly when the graph has a multicolored clique.
By \Cref{prop:clique} and the reduction following it, non-surjectivity is $\NP$-hard and $\Wone$-hard in $d$.
Taking complements gives $\coNP$-hardness of surjectivity, and the membership proof in \Cref{sec:fixed-rank-upper} gives completeness.

For the conditional running-time transfer at one hidden layer, we handle $k\le1$ and $k>n$ directly in time $\operatorname{poly}(n+k+1)$ (absorbed into $\rho'(k)$ and a constant exponent as in \Cref{sec:clique-transfer}).
For $2\le k\le n$, both the construction time and $N$ are at most $n^c$ for a constant $c$.
Since $d=k+3$, a test taking time $\rho(d)N^{o(d)}$ would therefore give a Multicolored Clique test with exponent $c\cdot o(k+3)=o(k)$ in $n$ and a computable parameter factor whenever $\rho$ is computable.

To extend $\coNP$-hardness under the same bias-free, proper, degree-zero, exact-rank-two promise to arbitrary fixed positive hidden depth, pad the branch by copying its last hidden activation vector through any required number of new hidden layers.
All its entries are nonnegative so a ReLU with the identity weight matrix copies the vector exactly.
No nonzero bias is introduced and the final output matrix keeps the same rank.
Thus $\coNP$-completeness under the same promise holds at every fixed positive hidden depth.
\end{proof}

\section{The Packed Clique Reduction}\label[appendix]{app:packed-reduction}

Following Froese et al.\ \cite[proof of Theorem~9.1 and Corollary~9.4]{FroeseGHS26}, we encode several labels as the digits of one integer.
Their network extracts digits in successive layers.
Here we use the preimages of scalar outputs to choose the digits in one hidden layer and the planar overlap test of \Cref{lem:planar-overlap} to check the choice.
For decoder targets in $(-1,1)$, the scalar folds give preimages that propose labels for up to two blocks and choose a candidate nonedge.
A proposal that passes the code and endpoint checks gives overlap of the planar output ranges.
At unit scale and zero decoder targets, exact clique codes leave the same open interval of last outputs uncovered for every decoder preimage at first planar target one.

\begin{restatement}[\Cref{thm:surjrankpacked}]
For integers $m,h\ge1$ and $2\le k\le mh$, there is a reduction from Multicolored Clique with $k$ colors to non-surjectivity of one-hidden-layer, bias-free, proper residual maps of degree zero with dimension $d=m+2h+4$ and branch rank $r=2h+3$.
It takes time polynomial in the graph encoding length and $mh$.
For every $d\ge10$ and $2\le r\le d$, one can choose $k=\Theta(rd)$ and reduce to instances of exactly this dimension and rank.
\end{restatement}

\begin{proof}[Proof of \Cref{thm:surjrankpacked}]
\emph{Packed labels and outputs.}
Take a Multicolored Clique instance with $k$ colors ($2\le k\le mh$).
Pad the graph to $mh$ colors using singleton colors whose vertices are adjacent to every vertex of every other color.
Choose the least odd integer $n\ge3$ strictly larger than the largest current class size (odd counts will be used below so the folded decoders attach increasing outer tails cleanly).
Add isolated vertices until each color has size $n$.
Any multicolored clique in the original graph extends to the new colors by including the vertex of each added singleton.
Conversely, since $k\ge2$, a clique meeting all colors cannot contain an isolated vertex.
Restricting it to the original colors therefore gives a multicolored clique in the original graph.
Thus padding preserves the clique question.
Use labels $0,\ldots,n-1$ and divide the colors into $m$ blocks of $h$ colors.
Let $x=(x_1,\ldots,x_m)\in\R^m$ be the carried coordinates.
Each carried coordinate $x_i$ will encode its block as an integer in $[0,C]$, where $C=n^h-1$.

Use two arrays $u,v\in\R^h$ to decode two blocks, and a scalar $w$ to choose a nonedge.
Enumerate every nonedge between different colors as a mode $j$, specifying the two colors and vertex labels.
There are at least two colors, each with at least one newly added isolated vertex.
Thus the list is nonempty.
If the list has even length, repeat one mode so that the resulting length $J$ is odd.
Number the modes from zero.
The odd class size is at most the larger of three and the previous maximum class size plus two.
Hence the padded vertex count is polynomial in the graph size and $mh$, and the mode count is at most one plus the square of this vertex count.

To separate the tests for different modes and keep the decoder intervals narrow, set
\[
K=C+n+4,\qquad \eta=\frac{1}{100(K+C+1)}.
\]
Since $n\ge3$, $h\ge1$, and $C=n^h-1\ge2$, we have $K\ge9$ and $\eta<1/1000<2$, so the intervals $[4a-\eta,4a+\eta]$ ($0\le a<s$) are pairwise disjoint and lie strictly inside $(-10,4(s-1)+10)$.
For each odd integer $s\ge1$ (applied below with $s=n$ for each digit decoder in $u,v$ and $s=J$ for the nonedge decoder $w$), define a scalar piecewise-affine function $P_s$ with centers $4a$ for integers $0\le a<s$.
On $[4a-\eta,4a+\eta]$ it maps affinely onto $[-1,1]$, alternating between increasing order for even $a$ and decreasing order for odd $a$.
Because $s$ is odd, both the first ($a=0$) and last ($a=s-1$) intervals increase, so the outer endpoints have values $-1$ on the left and $1$ on the right; this lets us attach increasing tails without introducing any new preimages of targets in $(-1,1)$.
Extend by constants between the intervals and to the exterior points $-10$ and $4(s-1)+10$, then use slope one on the two tails (so the left tail is $x+9$, which meets the left plateau $[-10,-\eta]$ continuously at $x=-10$ with value $-1$).
Each target in $(-1,1)$ has exactly one preimage in each center interval.
The preimages of zero are exactly the centers.
A target outside $[-1,1]$ has its preimage beyond an exterior plateau.
In particular $P_s$ is onto and $P_s(x)-x$ is bounded on $\R$.

The breakpoints of $P_s$ are the $2s$ interval endpoints and the two exterior points.
For each breakpoint $b$, let $\Delta_b$ be the slope immediately to its right minus the slope immediately to its left.
The left tail is $x+9$, so
\[
P_s(x)=x+9+\sum_b\Delta_b\relu(x-b).
\]
The two sides agree on the left tail, and at each breakpoint their slopes change by the same amount.
Thus the deviation $P_s(x)-x$ uses $2s+2$ ReLU units in one hidden layer.

The slopes belong to $\{0,1,\pm1/\eta\}$, and the breakpoints have denominator dividing $1/\eta$ and magnitude at most $4s+10$.
Each weight and bias therefore uses $O(\log(s+1)+\log(1/\eta))$ bits.
For $s=n$ or $s=J$, the number of units is polynomial in the padded graph size, and $\log(1/\eta)=O(h\log n)$ by the definition of $C$.

To assemble the full biased map on $\R^{m+2h+3}$, we return $x$ unchanged, apply $P_n$ coordinatewise to $u,v$ and $P_J$ to $w$, and adjoin planar inputs $(p,q)\in\R^2$ using the planar carrier $(A,B_0)$ and tent $\tau$ from \Cref{lem:planar-overlap}.
Setting $z=(x,u,v,w)$, the biased map sends $(x,u,v,w,p,q)$ to $(x,P_n(u),P_n(v),P_J(w),A(p,q),\lambda B_0(p,q)+\lambda\tau(p)+H(p,z))$, where the bounded planar perturbation $H$ (with uniform $p$-Lipschitz bound $L$ and $\lambda=3L+1$ so that $\Psi(z)=H(2,z)-H(-1,z)\le0$ forces coverage by \Cref{lem:planar-overlap}) is constructed next; adjoining a carried scale coordinate $t$ below will yield the final bias-free map on $\R^{m+2h+4}$.

\emph{Tests.}
The scores below set the difference between the perturbation values at $p=2$ and $p=-1$ in the overlap test of \Cref{lem:planar-overlap}.
Let $\theta(u)=\frac14\sum_{\ell=0}^{h-1}n^\ell u_{\ell+1}$, which gives a base-$n$ code at the decoder centers.
This expression uses $h$ powers of $n$, each with $O(h\log n)$ bits, to represent the $n^h$ possible block codes.
Order the two endpoints of each mode $j$ by color.
Let their block indices be $i,i'\in[m]$, their positions within those blocks $a,b\in[h]$, and their required labels $\alpha_j,\gamma_j\in\{0,\ldots,n-1\}$, respectively.
In different blocks the positions can satisfy $a=b$ even when the two labels differ.
Form the four tests
\[
x_i-\theta(u),\qquad x_{i'}-\theta(v),\qquad
u_a/4-\alpha_j,\qquad v_b/4-\gamma_j.
\]
When $i=i'$, use zero as the second test and replace $v_b$ by $u_b$.
Add $K(w-4j)$ to each test of mode $j$.
At exact block codes and decoder centers, the shift will rule out positive test scores from every mode except the one selected by $w$.

For example, take $h=2$, $n=3$ and let the two colors in one block have selected labels $2$ and $1$, in that order.
Their carried code is $x_i=2+3\cdot1=5$.
At the decoder centers $u=(8,4)$ we have $\theta(u)=(8+3\cdot4)/4=5$.
If these vertices form the nonedge of mode $j$, its same-block tests at $w=4j$ are $5-5$, $0$, $8/4-2$ and $4/4-1$.
All four vanish, regardless of the second decoder array $v$.

For $c>0$ and $t\in\R$, put $\kappa_c(t)=\min(c,\max(0,t))$.
For each shifted test value $a_*$ use the score
\[
\beta(a_*)=3\left(\kappa_{1/3}(5/3+2a_*)-\kappa_{1/3}(-4/3+2a_*)\right).
\]
We implement the clamp by $\kappa_c(t)=\relu(t)-\relu(t-c)$ for its own argument $t$ and cap $c$.
The first argument in $\beta$ exceeds the second, so their clamped difference lies between zero and $1/3$.
For $|a_*|\le2/3$ the first argument is at least $1/3$ and the second is at most zero, giving score one.
For $a_*\le-5/6$ both clamps are zero, and for $a_*\ge5/6$ both equal $1/3$.
Either way the score vanishes.

Use exterior scores $G(b)=(\relu(b+2)-\relu(b-1))/3$, which lie in $[0,1]$, vanish for $b\le-2$, and equal one for $b\ge1$.
For each carried coordinate $x_i$ take $b=-100x_i-55$ and $b=100(x_i-C)-55$.
Both scores vanish at the allowed integers.
If neither score equals one, both arguments are less than one.
Solving these two inequalities gives $-56/100<x_i<C+56/100$, so the distance to $[0,C]$ is less than $14/25$.
For each scalar decoder input $\zeta$ with fold $P_s$, take $b=-\zeta-5$ and $b=\zeta-4(s-1)-5$.
Both exterior scores vanish at the centers, and one equals one beyond either exterior plateau.

Writing the real input variables as $z=(x,u,v,w)\in\R^{m+2h+1}$ we set
\[
\Psi(z)=7/2-\sum_{\text{mode tests }a_*}\beta(a_*)-4\sum_{\text{exterior tests }b}G(b).
\]
To see how $w$ selects a mode, suppose the carried codes are integers in $[0,C]$ and all decoder inputs are centers.
Then $w=4j$ for a unique mode $j$, and its four tests are unchanged.
Every other shift has magnitude at least $4K$.
The unshifted code differences have magnitude at most $C$ and the label differences at most $n-1$.
Thus every test of another mode has magnitude at least $4K-(C+n)>5/6$ after the shift and scores zero.

In the base-three example, even for arbitrary $v$, all four tests of mode $j$ have score $\beta(0)=1$.
Since the other scores are nonnegative, $\Psi(z)\le 7/2-4=-1/2$, which suffices for overlap.

A scalar one-hidden-layer function $H(p,z)$ has $H(-1,z)=0$ and $H(2,z)=\Psi(z)$.
Use $(7/2)\kappa_1(p)$ for the constant, then subtract the terms
\[
3\left(\kappa_{1/3}(2a_*+p-1/3)-\kappa_{1/3}(2a_*-4/3)\right)
\]
for modes, and four times
\[
\frac{\relu(b+p)-\relu(b-1)-\relu(p)+2\kappa_1(p)}{3}
\]
for exterior tests.
At $p=-1$, all three kinds of contributions vanish.
At $p=2$, the constant term contributes $7/2$, the mode terms are the scores $\beta(a_*)$, and the exterior terms before weighting are the scores $G(b)$.

For a uniform Lipschitz bound $L$ in $p$, sum over the ReLU units the absolute value of each output weight times the absolute value of the unit's $p$ coefficient.
For each fixed $z$ the function is bounded in $p$, since the clamps are bounded and $\left|\relu(b+p)-\relu(p)\right|\le|b|$.

\emph{Correctness of the tests.}
Suppose there is no clique and fix the carried coordinates arbitrarily, requiring only the decoder targets to differ from $\pm1$.
In the planar construction below, one decoder preimage with $\Psi(z)\le-1/2$ suffices to reach every planar target for these fixed coordinates and decoder outputs.
If a decoder target lies outside $[-1,1]$, any root for it gives an exterior score one.
The same happens if a carried coordinate is at distance at least $14/25$ from $[0,C]$.
Either case allows any decoder roots and gives $\Psi\le-1/2$.

Otherwise round each $x_i$ to a nearest integer in $[0,C]$, at distance at most $14/25$.
Write each rounded integer in base $n$ with exactly $h$ digits, inserting leading zeros if necessary.
Since $C=n^h-1$, this selects one label for every color in every block.
The selected vertices cannot form a clique, so some pair of them is a nonedge.
Take its mode $j$.
For each digit $a$ in the two selected blocks, choose the preimage of its decoder target in $[4a-\eta,4a+\eta]$.
If both endpoints lie in one block, choose any roots for $v$ matching its decoder targets, since mode $j$ tests only the first array of digits.
Choose the preimage of the mode target within $\eta$ of $4j$.

The additional error in either code test is at most $\frac\eta4\sum_{\ell=0}^{h-1}n^\ell+K\eta<1/100$, and the digit tests have error at most $\eta/4+K\eta<1/100$.
Indeed the sum of the powers is $C/(n-1)\le C$, and $\eta(K+C+1)=1/100$.
Even with rounding, the total error is at most $14/25+1/100<2/3$.
Thus the chosen mode has four scores one, giving $\Psi\le-1/2$.

For a clique use its exact codes and decoder targets zero.
All decoder preimages are centers, so the exterior scores vanish.
For each preimage let $j$ be the unique mode with $w=4j$.
By the shift calculation above, only mode $j$ can contribute.
Each of its tests is an integer and a positive score forces it to be zero.
Four positive scores would identify two clique vertices with that mode's nonedge, which is impossible.
The code equalities fix the digits uniquely by base-$n$ expansion, and the last two equalities prescribe the endpoint labels at those digits.
In a single block both endpoints are read from the same expansion.
Thus $\Psi\ge1/2$ for every decoder preimage.

\emph{The planar outputs.}
Use the carrier $A,B_0$ and the tent $\tau$ of \Cref{lem:planar-overlap}.
The last two outputs are
\[
A(p,q),\qquad \lambda B_0(p,q)+\lambda\tau(p)+H(p,z),\qquad \lambda=3L+1.
\]
For each fixed $z$, the function $H(\cdot,z)$ is bounded and $L$-Lipschitz.
Hence \Cref{lem:planar-overlap} gives surjectivity in the plane whenever $\Psi(z)=H(2,z)-H(-1,z)\le0$.
Without a clique, for each choice of carried coordinates and decoder targets away from $\pm1$ we found decoder preimages giving $\Psi(z)\le-1/2$.
Targets with a decoder coordinate equal to $-1$ or $1$ are limits of the targets just covered, so they too belong to the image by the closedness proved in \Cref{lem:smalltargets} (since carrying $x,u,v,w,p$ by signed ReLU pairs realizes this biased map as a one-hidden-layer rational ReLU network of \Cref{def:network}).
At the clique witness and $A=1$, every decoder preimage has a gap between $-\lambda$ and $-\lambda+\Psi(z)$, since $H(-1,z)=0$.
Thus $-\lambda+1/4$ is a missed last coordinate independently of the decoder preimage.

\emph{Bias-free form.}
Carry an extra scalar $t$.
For any scalar one-hidden-layer function $F(\xi)=V\relu(W\xi+b)+c$ on a real vector input $\xi$, with readout row $V$, hidden matrix $W$, biases $b,c$ and $VW=0$, use the bias-free lift
\[
\widehat F(\xi,t)=\tfrac12 V\operatorname{abs}(W\xi+bt)+\left(c+\tfrac12 Vb\right)|t|.
\]
It equals $tF(\xi/t)$ on $t>0$ and $|t|F(-\xi/|t|)$ on $t<0$ by the identity $2\relu(a)=a+|a|$.
For each decoder input $\zeta$, lift the bounded deviation $P_s(\zeta)-\zeta$ and add back $\zeta$.
Boundedness implies $VW=0$ and the lift vanishes at $t=0$, by the \hyperlink{rank-zero-bias}{bias-removal calculation} in \Cref{app:residual-classification}.
The lifted decoder outputs are surjective for every $t$: for fixed $t$, writing $\widehat P_s(\zeta,t)=\zeta+\widehat F_s(\zeta,t)$ where $|\widehat F_s(\zeta,t)|\le |t|\sup|P_s-\mathrm{id}|$ is bounded independently of $\zeta$, we have $\widehat P_s(\zeta,t)\to+\infty$ as $\zeta\to+\infty$ and $\widehat P_s(\zeta,t)\to-\infty$ as $\zeta\to-\infty$, so continuity and the intermediate value theorem give surjectivity onto $\R$.

For the planar perturbation $\lambda\tau+H$, we have bounded $H$ in $p$ only for fixed $z$.
To obtain the scaling formulas at nonzero $t$, we verify $VW=0$ directly.
For each clipped term the two ReLU units have the same input weights and opposite output weights, so their contributions to the matrix product cancel.
In an exterior term the normals of $\relu(b+p)$, $\relu(b-1)$ and $\relu(p)$ cancel with their given signs.
The tent, being bounded, has the same property.
Lift the entire planar perturbation $\lambda\tau+H$ in $\xi=(p,z)$ using the displayed formula to obtain $\widehat{K}(p,z,t)$, giving the bias-free map on $\R^{m+2h+4}$ that sends $(x,u,v,w,p,q,t)$ to $(x,\widehat{P}_n(u,t),\widehat{P}_n(v,t),\widehat{P}_J(w,t),A(p,q),\lambda B_0(p,q)+\widehat{K}(p,z,t),t)$, where $\widehat{P}_s(\zeta,t)$ denotes the lifted decoder map applied coordinatewise.
For $t>0$, positive homogeneity of $(A,B_0)$ and the scaling formulas for $\widehat{P}_s$ and $\widehat{K}$ show that each slice rescales the earlier biased map by $t$, so it is surjective when the graph has no multicolored clique and misses a target when a clique exists.
It therefore remains to verify unconditional coverage on $t<0$ and $t=0$ for every graph.

On the slice $t=-1$, first match the carried coordinates and choose a preimage of each decoder target, using surjectivity of the lifted decoders.
This fixes $z$ before we choose $p,q$.
The added term $K_-(p)=\lambda\tau(-p)+H(-p,-z)$ is now a bounded function of $p$, as required in \Cref{lem:planar-overlap}.
For $Y=A>0$, since $\tau(-2Y)=0$, $\tau(Y)\ge0$, $H(\cdot,-z)$ is $L$-Lipschitz, and $\lambda=3L+1$, the anchor difference in \Cref{lem:planar-overlap} satisfies
\[
K_-(2Y)-K_-(-Y)-\lambda Y = -\lambda Y-\lambda\tau(Y)+H(-2Y,-z)-H(Y,-z) \le -\lambda Y-\lambda\tau(Y)+3LY < 0,
\]
so $K_-(2Y)-K_-(-Y)\le\lambda Y$ and every last-coordinate target is attained.
For $Y\le0$, coverage follows directly from \Cref{lem:planar-overlap}, without comparing anchors.
Positive scaling gives coverage at every negative scale.

Since the scale is carried unchanged, we can approach any target at scale zero by varying only its scale through negative values.
Signed pairs carry the identity, so the full map is a ReLU network with closed image by \Cref{lem:smalltargets}.
Thus every graph gives coverage at scale zero, and combining the positive, negative, and zero scale slices shows that the lifted bias-free map is surjective if and only if the graph has no multicolored clique.

\emph{Properness, rank and size.}
Suppose the full output is zero.
The carried coordinates give $x=0$ and $t=0$.
At this scale the decoder deviations vanish, so the zero decoder outputs imply $u=v=0$ and $w=0$.
Thus $z=0$.
By continuity the perturbation at scale zero is the limit as $\delta>0$ decreases to zero of
\[
\delta\left(\lambda\tau(p/\delta)+H(p/\delta,0)\right).
\]
The parenthesized term is bounded independently of $p/\delta$, so the limit is zero for every $p$.
Now $A=B_0=0$ forces $p=q=0$ by the zero-output calculation in \Cref{lem:planar-overlap}.
By positive homogeneity the positive minimum of the output norm on the unit sphere proves properness.

Reflecting $q$ preserves the map.
The reflection has degree $-1$, so by multiplicativity the map's degree equals its own negative and is zero.

Subtract the identity on the $2h+3$ modified coordinates using signed ReLU pairs.
At the zero slice with all inputs zero except $q=\pm1$, all decoder deviations vanish.
The \hyperlink{rank-planar-values}{planar branch values} $(-1,-1)$ at $q=1$ and $(-1,1)$ at $q=-1$ from the zero-bias construction are unchanged.
At $t=1$, varying each decoder input alone gives differences spanning its own decoder coordinate modulo the planar span, since $P_s(\zeta)-\zeta$ is nonconstant.
Thus the branch matrix has exactly rank $2h+3$.

The construction needs no table of $n^h$ codes.
There are polynomially many modes, and the powers of $n$ have exponents at most $h$, giving polynomial bit lengths and construction time.
Each mode uses four constant-width tests, each exterior test uses constant width, and the decoders use $2h(2n+2)+2J+2$ units before lifting.
Signed pairs for the lifted absolute values cost a constant factor in width, and carrying the linear terms adds $O(d)$ units.
The bound $L$ is a sum of polynomially many products of polynomial-bit rationals, so both it and $\lambda$ have polynomial bit length.
Listing the dense matrices therefore takes polynomial time in the graph length and $mh$.

This proves the first assertion.
For the second, we must realize a prescribed dimension $d\ge10$ and rank $2\le r\le d$ with $k=\Theta(rd)$ colors.
We first construct a map in dimension $d$ with branch rank at most $r$.
Doubling selected carried outputs will then supply any missing rank.

For $5\le r\le d$, choose the block size $h$ so that $2h+3\le r$ and the number of blocks stays proportional to $d$.
Take
\[
h=\min\left(\left\lfloor\frac{r-3}{2}\right\rfloor,\left\lfloor\frac{d-6}{4}\right\rfloor\right),
\qquad m=d-2h-4,\qquad k=mh .
\]
Both arguments of the floors are at least one.
Since $\lfloor x\rfloor\ge x/2$ for $x\ge1$, we have
\[
h\ge \min((r-3)/4,(d-6)/8)\ge r/20 .
\]
Indeed, $r\ge5$ gives $4r\ge15$, i.e., $(r-3)/4\ge r/20$, and $d\ge\max(10,r)$ gives $20(d-6)-8d=12d-120\ge0$, i.e., $(d-6)/8\ge d/20\ge r/20$.
Also $2h+3\le r$, and $h\le (d-6)/4$ gives $m=d-2h-4\ge d/2-1$ while $m\le d$, so $k=mh=\Theta(rd)$ and $k\ge2$.

For $r=2,3,4$, use the fixed-depth reduction of \Cref{app:residual-classification}, which has dimension $k+3$.
Choose $k=d-3$ to give the required dimension, with $k=\Theta(rd)$ since $2\le r\le4$.

In either case, multiply selected carried outputs by two to reach rank $r$.
From initial rank $r_0$, the $d-r_0$ carried coordinates, including scale, suffice since $r-r_0\le d-r_0$.
Write $x\in\R^d$ for the full input, so the original map sends $x$ to $x+g(x)$.
The diagonal output dilation $D$ gives branch $Dg(x)+(D-I)x$.
Signed ReLU pairs implement $(D-I)x$ in the same hidden layer.
Only the originally modified axes and the doubled axes support this branch.

In both constructions the two planar witnesses at $t=0$ have zero carried coordinates, so the dilation leaves their branch values unchanged.
At initial rank two these values span the original modified space.
In the packed construction we also used differences of branch values obtained by varying one decoder input at a time.
The carried coordinates stay fixed in each such difference, so the added term $(D-I)x$ cancels.
Thus in both cases the witnesses still span the original modified space.
On each doubled axis the branch returns the input coordinate, giving one independent direction per axis modulo that space.
The rank is therefore exactly $r$.
Because $D$ is diagonal with positive diagonal entries in $\{1,2\}$, it is a continuous bijection with $|D^{-1}y|\le|y|$ (hence proper), so $D\circ f$ preserves surjectivity and properness, and \Cref{prop:degfacts} gives $\deg(D\circ f)=\deg(D)\deg(f)=\deg(D)\cdot0=0$.
\end{proof}

\end{document}